\ifdefined\pdfoutput\pdfoutput=1\fi
\documentclass[
  aps,
  prd,
  reprint,
  floatfix,
  superscriptaddress,
  nofootinbib
]{revtex4-2}

\usepackage[T1]{fontenc}
\usepackage{amsmath,amssymb,bm,mathrsfs}
\usepackage{booktabs}
\usepackage{graphicx}
\usepackage{xcolor}
\usepackage[colorlinks=true,allcolors=blue]{hyperref}
\usepackage{orcidlink}
\usepackage{tensor}

\def\sB{{\ensuremath{\mathcal{B}}}}
\def\sC{{\ensuremath{\mathcal{C}}}}
\def\sD{{\ensuremath{\mathcal{D}}}}

\def\sG{{\ensuremath{\mathcal{G}}}}
\def\sH{{\ensuremath{\mathcal{H}}}}

\def\sS{{\ensuremath{\mathcal{S}}}}

\def\sU{{\ensuremath{\mathcal{U}}}}
\def\sV{{\ensuremath{\mathcal{V}}}}

\newcommand{\scri}{{\mathscr{I}^{+}}} 
\newcommand{\dd}{\mathrm{d}}

\begin{document}

\title{Scalar and electromagnetic wave binary superradiance via a dynamic boundary excision method on hyperboloidal slices
}

\author{Conner Dailey\, \orcidlink{0000-0003-2488-3461}}
\email{conner.dailey@uni-jena.de}
\affiliation{Theoretisch-Physikalisches Institut,
Friedrich-Schiller-Universit{\"a}t Jena, 07743 Jena, Germany}
\author{An{\i}l Zengino\u{g}lu\,\orcidlink{0000-0001-7896-6268}}
\email{anil@umd.edu}
\affiliation{Institute for Physical Science and Technology, University of
Maryland, College Park, MD 20742, USA}
\author{Sebastiano Bernuzzi\,\orcidlink{0000-0002-2334-0935}}
\email{sebastiano.bernuzzi@uni-jena.de}
\affiliation{Theoretisch-Physikalisches Institut,
Friedrich-Schiller-Universit{\"a}t Jena, 07743 Jena, Germany}

\date{\today}

\begin{abstract}
We numerically investigate scalar and electromagnetic superradiance by two absorbing bodies in prescribed circular motion. These 3D evolutions employ dynamic excision on a regular Cartesian grid in the interior and a cubed-sphere multipatch grid with a hyperboloidal layer in the exterior. Exact relativistic binary scalar and electromagnetic wave tests verify up to about fifth order convergence of the method both in the volume and at $\scri$. We then perform scattering experiments of incident scalar and electromagnetic dipole waves off the absorbing excision surfaces and evolve the resulting radiation to future null infinity ($\scri$). For nonspinning bodies of radius $R_{\rm in}$ orbiting at radius $R_{\rm b}$ and angular rate $\Omega_{\rm b}$ (with ${R_{\rm in}/R_{\rm b}=11/21}$ and orbital speed ${v=1/2}$), an incident ${(\ell,m)=(1,1)}$ dipole wave rotating with the binary is amplified at frequencies in the band ${0<\omega<0.74\,\Omega_{\rm b}}$ and absorbed otherwise, with a peak increase of ${0.11\%}$. An electromagnetic dipole wave instead superradiates mostly in response to spin, contrasting how electromagnetic dipole fields carry angular momentum in the near zone compared to scalars. This work provides the first insight into binary superradiance in the presence of an unbounded domain and demonstrates new high order numerical methods applicable to binary black hole spacetimes.
\end{abstract}


\maketitle

\section{Introduction}
\label{sec:introduction}

Previous studies have shown that an absorbing binary can transfer orbital energy to incident waves.
A binary black hole (BBH) can amplify low-frequency scalar
waves even when its constituents have no spin, and for widely separated scales, the leading order
dipole frequency response is proportional to
$\omega^3(\Omega_{\rm b}-\omega)$, where $\Omega_{\rm b}$ is the orbital
angular frequency \cite{Wong:2019binary}. A related
dissipative model in a 2D reflecting cavity
has shown the growth of modes after repeated
encounters with a binary \cite{Ribeiro:2022binary}. Scattering in an unbounded domain poses a
different question: how much energy does one incident packet gain before
it escapes, and how does that answer depend on the frequency and field type?

Electromagnetic (EM) superradiance was first proposed for a rotating
conductor \cite{Zeldovich:1972}.   The same mechanism applies to rotating
stars, where low-frequency EM waves can be amplified depending on the star's conductivity and spin
\cite{Cardoso:2017stars}.
Experiments have measured negative resistance in a rotating conductor
\cite{Braidotti:2024em} and exponential EM growth when the
conductor is coupled to a low-loss resonator \cite{Cromb:2025bomb}. Sustained growth requires a confined domain and superradiant gain sufficient to overcome
energy losses \cite{Brito:2020superradiance,Berti:2016nrhep}, which results in a superradiant instability. Superradiant scattering, however, involves a finite interaction with the radiation and thus a finite gain in energy. Gravitational superradiant
scattering has also been studied in full general relativity, including
the backreaction of gravitational waves on a spinning black hole
\cite{East:2014superradiance}. 

An astrophysical example of binary superradiance would also need a source for the incident radiation. Currents in an accretion flow or magnetosphere are possible sources, and
force-free simulations show that moving black holes in an external
magnetic field can generate an outgoing Poynting flux
\cite{Palenzuela:2010magnetospheres}.  
Plasma can also confine radiation, which allows repeated amplification, and has been shown to drive an instability around a spinning black hole \cite{Conlon:2018plasma}. Whether such growth occurs depends on the full photon--plasma dynamics and on the density profile, and heating and nonlinear plasma motion can suppress the growth or let the radiation escape \cite{Cannizzaro:2021plasmaI,Cannizzaro:2021plasmaII,Dima:2020plasma,Blas:2020quenching,Cannizzaro:2024plasma}. In each of these settings, the amount of radiation that is amplified before it escapes is set by its scattering off the rotating or orbiting bodies.
Our goal is to isolate the scattering itself with a pair of absorbing bodies in prescribed orbital motion in an unbounded domain. 

We investigate a single encounter in 3D, first for
a scalar field and then for Maxwell radiation.  The model setup includes two spherical absorbing surfaces moving on circular orbits in Minkowski spacetime.  Both the scalar and the EM examples
use an absorbing boundary condition (BC) to model the absorbing binary surfaces. In order to demonstrate a controlled model of rotational
energy extraction, we consider simulations where the absorbing bodies either orbit or stay at rest, and either spin or do not, which supplies a set of motions that separates the contributions
of the orbit and the spin.  The incident wave is an analytic solution that enters only as
boundary data on the bodies, and the outgoing scattered radiation is measured at future
null infinity ($\scri$).

This study is made possible with the use of some recently developed numerical methods. First, the 3D grid consists of a cubed-sphere multipatch domain that covers the wave zone without coordinate singularities \cite{Ronchi:1996,Pazos:2009vb,Pollney:2009yz}, and the evolution equations are discretized with upwind summation by parts (SBP) operators \cite{Mattsson:2017upwind}. Second, the inner Cartesian block contains the orbiting bodies, and their surfaces are embedded on that grid on a given time slice using upwind embedded boundary SBP (EB-SBP) operators \cite{Mattsson:2017embedded,Dailey:2024echoes,Dailey:2026sbp}. Third, those surfaces are allowed to move through the static inner Cartesian grid using a moving boundary cell initialization procedure applicable to any explicit Runge--Kutta (RK) scheme \cite{Gabbard:2024moving}. Finally, $\scri$ fixing and a hyperboloidal layer place future null infinity at a finite
coordinate radius and leave the interior coordinates unchanged
\cite{Zenginoglu:2007jw,Zenginoglu:2010cq}, which previous 3D
test-field evolutions and waveform calculations have demonstrated
\cite{Zenginoglu:2010zm,Bernuzzi:2011aj,Zenginoglu:2026null,Wess:2026finite,Zenginoglu:2026penrose,
Demirboga:2026scalar}. Together, these numerical methods allow for time dependent excision of orbiting binaries with resulting radiation evolved to $\scri$, which makes them well suited for the future application of BBH evolutions.

Our main results are as follows. We first verify the complete discretization against exact solutions for a binary of orbiting scalar charges and for a binary of orbiting electric charges with magnetic dipoles. The error converges both in the volume and at $\scri$, and the highest-order operators reach fifth order convergence in the volume. We then measure the frequency response of the absorbing binary to an incident dipole pulse. For scalar waves, the orbital motion alone produces superradiance, amplifying corotating waves below $0.74\,\Omega_{\rm b}$, with a peak gain of $0.11\%$, and absorbing every resolved counter-rotating wave. Corotating bodies raise the threshold to $1.01\,\Omega_{\rm b}$ and the peak gain to $0.44\%$. Static spinning bodies gain at most $0.0025\%$ on their own because spin alone does not cancel the static monopole absorption, though spin substantially reduces corotating absorption and accounts for most of the gain increase when added to the orbit. For EM dipole waves, the roles of orbit and spin are reversed, as bodies that orbit without spinning absorb at every resolved frequency, while static spinning bodies amplify corotating waves up to $0.96\,\Omega_{\rm b}$ with a peak gain of $0.41\%$. Corotating bodies amplify up to $1.12\,\Omega_{\rm b}$ with a peak gain of $1.07\%$, with a large positive spin--orbit interaction accounting for most of the net corotating gain. This reversal reflects the near-zone angular momentum structure of the scalar and EM dipole fields. To our knowledge, this is the first numerical study of binary superradiant scattering in 3D with an unbounded domain.

Section~\ref{sec:numerics} defines the evolution equations, BCs, SBP discretization, and the moving boundary formulation.
Section~\ref{sec:hyperboloidal} describes the hyperboloidal layer and rescaled evolution equations.
Section~\ref{sec:convergence} establishes the convergence of the complete
discretization on exact orbiting binaries.  Section~\ref{sec:continuum} defines
the absorbing bodies, the incident waves, and the diagnostics.
Section~\ref{sec:results} gives the superradiant scattering results and their accuracy.
Section~\ref{sec:discussion} discusses the conclusions and future work.

\section{Cauchy Evolution and Numerical Methods}
\label{sec:numerics}

This work uses an evolution formulation adapted to SBP finite differencing operators on several curvilinear grid blocks which are coupled using simultaneous approximation terms (SATs). When they are required, spherical excision regions are introduced in the central block and their shape is accurately represented thanks to EB-SBP operators, while their motion is facilitated with a moving boundary method. Each of these methods will be elaborated in the following subsections.

\subsection{Evolution Equations}
\label{sec:evolution}

\subsubsection{Scalar fields}

Consider a scalar field $\psi$ that satisfies the massless Klein--Gordon equation $\nabla^\mu\nabla_\mu\psi=0$, where $\nabla_\mu$ is the covariant derivative with respect to the metric $g_{\mu\nu}$. This equation can be reduced to a first order system with the definition of two auxiliary variables: $\Psi\equiv-n^\mu\partial_\mu\psi$ and ${\psi_i\equiv\partial_i\psi}$, where $n^\mu$ is the timelike future-directed unit normal to the hypersurfaces of constant time with 3-metric $\gamma_{ij}$. Greek indices run over spacetime indices, while Latin indices run over space indices only. If we consider a time independent background metric, we obtain the following system of evolution equations:
\begin{align}
\partial_t \psi&=\beta^i\psi_i -\alpha\Psi\,,\label{Eq.StaticSystem1}\\
\partial_t\psi_i+ \partial_i(\alpha\Psi-\beta^j\psi_j)&=0\,,\label{Eq.StaticSystem2}\\
\partial_t \Psi+\bar\nabla_i(\alpha\psi^i-\beta^i\Psi)&= 0\,,\label{Eq.StaticSystem3}
\end{align}
where $\bar\nabla_if^i=(\sqrt{\gamma})^{-1}\partial_i(\sqrt{\gamma}\,f^i)$ is the vector 3-divergence, $\gamma$ is the determinant of $\gamma_{ij}$, $\alpha$ is the lapse, and $\beta^i$ is the shift.  In this system, Eq.~(\ref{Eq.StaticSystem1}) is just the definition of $\Psi$, Eq.~(\ref{Eq.StaticSystem2}) enforces the commutativity of temporal and spatial partial derivatives, and Eq.~(\ref{Eq.StaticSystem3}) enforces the massless Klein--Gordon equation. The equations are written so that the left-hand side contains the principal part, while the right-hand side contains only source-like terms. This system is symmetric hyperbolic wherever $\partial_t$ is timelike (i.e., ${\beta^i\beta_i<\alpha^2}$), as the stationary Killing energy of Sec.~\ref{sec:sbp} provides a positive-definite symmetrizer for this flux-conservative principal part.

This form of the scalar system covers a very general set of possible coordinate representations. In the case of a Minkowski background spacetime, we have $\alpha=1$, $\beta^i=0$, and $\gamma_{ij}=\delta_{ij}$, resulting in the familiar first order form of the Cartesian flat space wave equation. When the background spacetime is more general, these metric elements will instead take the form of functions of the spatial coordinates. This will be true even in different coordinate representations of flat space, where for example $\gamma_{ij}$ describes a curvilinear coordinate system as will be the case for curvilinear multiblock grids. It will also be true in general for a grid that moves relative to the coordinates that describe the metric $\gamma_{ij}$, where the shift vector becomes the velocity of a grid point relative to the spatial coordinate system. Indeed, Eqs.~(\ref{Eq.StaticSystem1})--(\ref{Eq.StaticSystem3}) hold for any time-dependent lapse and shift provided the spatial volume element is time independent (${\partial_t\sqrt{\gamma}=0}$), which directly covers grids that move relative to the time slice at speed $v_{\rm b}^i(t)$ where one sets ${\beta^i(t)=v_{\rm b}^i(t)}$ in that frame. This is noted to emphasize that this system of equations is applicable to many situations that might be encountered in a grid based wave simulation, including dynamic curvilinear grid layouts on flat or curved background spacetimes. The flux conservative form of the equations will be motivated by SBP energy conservation in later subsections.

\subsubsection{Electrodynamics}

With the formulation of the wave equation above, other systems of wave character follow directly, such as the Maxwell equations of EM. EM waves have two physical radiative degrees of freedom, making them more analogous to gravitational waves. The sourceless Maxwell equations can be expressed in terms of the 4-potential $A_\mu$ with the Faraday tensor $F_{\mu\nu}=2\nabla_{[\mu} A_{\nu]}$:
\begin{align}
    \nabla^\mu F_{\mu\nu}=0\,.
\end{align}
This system does not have the form of a set of wave equations until we enforce a generalized Lorenz gauge
\begin{align}
    \nabla^\mu A_\mu=\sH(x^\alpha,A^\beta)\,,\label{Eq:Lorentz}
\end{align}
for any function $\sH(x^\mu,A^\beta)$. While choosing $\sH=0$ corresponds to the classical Lorenz gauge, any gauge condition can be specified with an appropriate choice of $\sH$ in principle. In order for the equations to have wave character, $\sH$ must be independent of derivatives of $A^\mu$. The equations of motion for $A^\mu$ then become a set of sourced wave equations:
\begin{align}
    \nabla^\mu\nabla_\mu A_\nu=\nabla_\nu \sH +R_{\nu\mu}A^\mu\,,\label{Eq:EMWave}
\end{align}
where the Ricci term comes from commuting the covariant derivatives in ${\nabla^\mu\nabla_\nu A_\mu}$.
This system is directly analogous to the generalized harmonic gauge (GHG) formulation of the Einstein equations, where the gauge freedom is specified via a vector set of functions $\sH^\mu(x^\nu,g_{\alpha\beta})$ through ${\Box_{\rm s}x^\mu=\sH^\mu}$, where $\Box_{\rm s}$ is the wave operator applied to a scalar.

Writing the covariant derivatives out in coordinates, Eq.~(\ref{Eq:EMWave}) becomes
\begin{align}
    \Box_{\rm s}A_\nu=\nabla_\nu \sH+2g^{\alpha\beta}\Gamma\indices{^\lambda_{\beta\nu}}\partial_\alpha A_\lambda+\big(\partial_\nu\Gamma^\lambda\big)A_\lambda\,,\label{Eq:EMScalarForm}
\end{align}
where ${\Gamma^\alpha\equiv g^{\mu\nu}\Gamma\indices{^\alpha_\mu_\nu}}$. We can then define the auxiliary variables ${\Psi_\nu\equiv -n^\mu\partial_\mu A_\nu}$ and ${\psi_{i\nu}\equiv \partial_i A_\nu}$, so that ${\partial_\mu A_\nu=n_\mu\Psi_\nu+\psi_{\mu\nu}}$ with $\psi_{\mu\nu}$ purely spatial in $\mu$, and write a first order evolution system:
\begin{align}
\partial_t A_\mu&=\beta^i\psi_{i\mu} -\alpha\Psi_\mu\,,\label{Eq.EMStaticSystem1}\\
\partial_t\psi_{i\mu}+ \partial_i(\alpha\Psi_\mu-\beta^j\psi_{j\mu})&=0\,,\label{Eq.EMStaticSystem2}\\
\partial_t \Psi_\mu+\bar\nabla_i(\alpha\psi\indices{^i_\mu}-\beta^i\Psi_\mu)&= \alpha\big(\partial_\mu \sH+\mathcal{S}_\mu\big)\,,\label{Eq.EMStaticSystem3}
\end{align}
where
\begin{align}
    \mathcal{S}_\mu\equiv2\big(n^\beta\Gamma\indices{^\lambda_{\beta\mu}}\Psi_\lambda+\gamma^{ij}\Gamma\indices{^\lambda_{j\mu}}\psi_{i\lambda}\big)+\big(\partial_\mu\Gamma^\lambda\big)A_\lambda\,.\label{Eq:EMConnectionSource}
\end{align}
Here, Eq.~\eqref{Eq.EMStaticSystem1} is the definition of $\Psi_\mu$,
Eq.~\eqref{Eq.EMStaticSystem2} commutes temporal and spatial derivatives,
and Eq.~\eqref{Eq.EMStaticSystem3} enforces the Maxwell equations.
The only second derivatives of the metric in $\mathcal{S}_\mu$ appear through $\partial_\mu\Gamma^\lambda$, so on a spacetime background evolved via a GHG, this term remains out of the principal part. Thus, Eqs.~(\ref{Eq.EMStaticSystem1})--(\ref{Eq.EMStaticSystem3}) can be coupled to a GHG evolution and remain symmetric hyperbolic wherever $\partial_t$ is timelike (${\beta^i\beta_i<\alpha^2}$) since second derivatives of the metric can be expressed in source-like terms only. 

Since $A^\mu$ is not physical, observers measure instead the electric and magnetic fields. Given an observer with unit timelike four-velocity $u^\mu$, these fields are defined as
\begin{align}
    E_\mu\equiv F_{\mu\nu}u^\nu\,,\qquad B_\mu\equiv-\frac12\,\varepsilon_{\mu\nu\alpha\beta}\,u^\nu F^{\alpha\beta}\,,\label{Eq:EB-def}
\end{align}
where $\varepsilon_{\mu\nu\alpha\beta}$ is the Levi-Civita tensor with ${\varepsilon_{0123}=\sqrt{-g}}$. Both fields are orthogonal to the observer, ${u^\mu E_\mu=u^\mu B_\mu=0}$, and they determine the Faraday tensor completely,
\begin{align}
    F_{\mu\nu}=2u_{[\mu}E_{\nu]}+\varepsilon_{\mu\nu\alpha\beta}\,u^\alpha B^\beta\,.\label{Eq:F-decomp}
\end{align}
Under a change of observer $u^\mu$, $E_\mu$ and $B_\mu$ mix as they do under a Lorentz boost.

\subsection{Constraint damping}
\label{sec:constraint-damping}

The first order reduction of both the scalar and EM systems promotes the spatial derivatives of the field to independent variables. A solution of Eqs.~(\ref{Eq.StaticSystem1})--(\ref{Eq.StaticSystem3}) is a solution of the Klein--Gordon equation only if it also satisfies the derivative constraints
\begin{align}
    \sC_i\equiv \partial_i\psi-\psi_i=0\,,\label{Eq:DerivConstraint}
\end{align}
where in practice $\partial_i$ is replaced by the discrete derivative operator. At the continuum level these constraints hold for all time if they hold initially, as the scalar evolution equations imply ${\partial_t\sC_i=0}$, which shows that these constraints do not propagate at all and instead accumulate where they are produced. To prevent this, we can add standard constraint damping terms as
\begin{align}
    \partial_t\psi_i&=\cdots+\gamma_2\,\alpha\,\sC_i\,,\label{Eq.StaticSystem2Damped}\\
    \partial_t\Psi&=\cdots-\gamma_2\,\beta^i\sC_i\,.\label{Eq.StaticSystem3Damped}
\end{align}
The added terms vanish when the constraints hold, so every solution of the Klein--Gordon equation is still a solution. The evolution of $\sC_i$ becomes
\begin{align}
    \partial_t\sC_i=-\gamma_2\,\alpha\,\sC_i\,,
\end{align}
and violations decay exponentially at the local rate $\gamma_2\alpha$ for ${\gamma_2>0}$. Since $\sC_i$ contains $\partial_i\psi$, these damping terms belong to the principal part. In terms of ${\tilde\Psi\equiv\Psi-\gamma_2\psi}$, the principal parts of Eqs.~(\ref{Eq.StaticSystem2Damped})--(\ref{Eq.StaticSystem3Damped}) become
\begin{align}
    \partial_t\psi_i+\partial_i(\alpha\tilde\Psi-\beta^j\psi_j)&\simeq0\,,\\
    \partial_t\tilde\Psi+\bar\nabla_i(\alpha\psi^i-\beta^i\tilde\Psi)&\simeq0\,.
\end{align}
Thus the damped system has the same symmetric hyperbolic form. This is the scalar analogue of the constraint damping terms in the first-order GHG system, which makes that system symmetric hyperbolic for any values of the damping parameters \cite{Lindblom:2005qh}. 

The EM system inherits the same reduction with a free index since Eqs.~(\ref{Eq.EMStaticSystem1})--(\ref{Eq.EMStaticSystem3}) carry the derivative constraints ${\sC_{i\mu}\equiv\partial_i A_\mu-\psi_{i\mu}}$. The terms $\gamma_2\alpha\sC_{i\mu}$ and $-\gamma_2\beta^i\sC_{i\mu}$ added to the right hand sides of Eqs.~(\ref{Eq.EMStaticSystem2}) and~(\ref{Eq.EMStaticSystem3}) damp them in exactly the same way and preserve symmetric hyperbolicity for each component.

The EM system however introduces an additional constraint, the gauge constraint ${\sC\equiv\nabla^\mu A_\mu-\sH}$ implied by Eq.~(\ref{Eq:Lorentz}), and the Maxwell equations propagate violations to this constraint as a scalar wave. To see this, we modify the evolution equations as
\begin{align}
    \nabla^\mu\nabla_\mu A_\nu=\nabla_\nu \sH+R_{\nu\mu}A^\mu+\gamma_0\,n_\nu\,\sC\,,\label{Eq:EMDamped}
\end{align}
which agrees with the undamped equation whenever the constraint holds. We find that the gauge constraint satisfies, on any background,
\begin{align}
    \nabla^\mu\nabla_\mu\sC=\gamma_0\nabla^\nu\big(n_\nu\sC\big)\,.\label{Eq:GaugeConstraintDamped}
\end{align}
On a flat Minkowski background, this is the damped wave equation
\begin{align}
    -\partial_t^2\sC+\partial^i\partial_i\sC=\gamma_0\,\partial_t\sC\,.
\end{align}
For ${\gamma_0>0}$ every spatially varying mode is damped. A mode of wavenumber $|k|$ decays at the rate $\gamma_0/2$ when ${|k|>\gamma_0/2}$, and at the slower rate ${\simeq|k|^2/\gamma_0}$ when ${|k|\ll\gamma_0/2}$. With the added damping term, Eq.~(\ref{Eq.EMStaticSystem3}) becomes
\begin{align}
    \partial_t \Psi_\mu=\cdots+\gamma_0\,\alpha\,n_\mu\,\sC\,,\label{Eq.EMStaticSystem3Damped}
\end{align}
where the gauge constraint is an algebraic function of the evolved variables,
\begin{align}
    \sC=n^\mu\Psi_\mu+\gamma^{ij}\psi_{ij}-\Gamma^\mu A_\mu-\sH\,.\label{Eq:GaugeConstraintState}
\end{align}
Since ${n_\mu=-\alpha\,\delta^t_\mu}$, only the equation for $\Psi_t$ is modified by this additional term. This type of gauge constraint damping is again directly analogous to standard damping terms in GHG.

\subsection{Upwind Summation by Parts Operators}\label{sec:sbp}

A popular way to maintain stability in numerical hyperbolic initial boundary value problems (IBVPs) is to use finite differencing operators that satisfy SBP. The SBP property is typically discussed with respect to flat Minkowski space in one dimension, defining a discrete analog of continuous integration by parts. Here, we review the covariant version of SBP introduced in \cite{Dailey:2024echoes} with slightly different notation.

The motivation for the specific form of the evolution equations of Sec.~\ref{sec:evolution} is related to the continuous energy estimate and the SBP property. A time-independent metric has the Killing vector ${\xi^\mu=(\partial_t)^\mu}$ and with it the conserved current ${J^\mu=T^{\mu\nu}\xi_\nu}$. If we define the stationary wave energy and energy density
\begin{align}
    E_s&=\int\rho_{\rm s}\,dV\,,\nonumber\\
    \rho_{\rm s}&=\frac12\big(\alpha(\Psi^2+\psi_i\psi^i)-2\Psi\beta^i\psi_i\big)\,,
\end{align}
where $dV$ is the volume element of the 3-space, this is exactly the Killing energy ${E_s=\int n^\mu J_\mu\,dV}$ carried on a slice. We can integrate and rewrite the local conservation law ${\nabla_\mu J^\mu=0}$ over a spatial domain bounded by a timelike worldtube with outward unit normal $r^\mu$ to see that $E_s$ is locally conserved:
\begin{align}
    \partial_tE_s
    &=\oint\frac{\alpha\,r^\mu T_{\mu\nu}\xi^\nu}{\sqrt{1+(n^\nu r_\nu)^2}}\,dS\nonumber\\
    &=\oint\Big[\rho_s\,v_\perp-(\alpha\Psi-\beta^j\psi_j)\,s_i(\alpha\psi^i-\beta^i\Psi)\Big]\,dS\,,\label{Eq:CoordFlux}
\end{align}
where $s_i$ is the outward spacelike unit normal to the boundary surface $S$, and $v_\perp$ is the coordinate normal velocity of $S$ along $s_i$. The first equality gives the covariant worldtube flux (with $dS$ the spatial area element on the constant-$t$ slice), while the second separates the boundary-motion transport term from the coordinate flux. For a boundary fixed in the spatial coordinates (${v_\perp=0}$, so ${\xi^\mu r_\mu=0}$), the transport term vanishes and Eq.~(\ref{Eq:CoordFlux}) reduces to ${\partial_tE_s=-\oint(\alpha\Psi-\beta^j\psi_j)\,s_i(\alpha\psi^i-\beta^i\Psi)\,dS}$, which holds for any shift $\beta^i$ even when $n^\mu r_\mu\neq0$. We use this stationary-boundary flux for the SBP argument below.

If we define the scalar $\sU\equiv\alpha\Psi-\beta^j\psi_j$ and the vector $\sV^i\equiv\alpha\psi^i-\beta^i\Psi$, we can write an ``integration by parts'' rule  with respect to this conservation law:
\begin{align}
    \int \sU\bar\nabla_i\sV^i\,dV+\int(\partial_i \sU)\sV^i\,dV=\oint \sU s_i \sV^i\,dS\,. \label{Eq:CovScalar}
\end{align}
If we instead define a vector field $F^i\equiv \sU\sV^i$, we see that this is nothing more than the covariant divergence theorem:
\begin{align}
    \int \bar\nabla_iF^i\,dV=\oint s_i F^i\,dS\,. 
\end{align}

Now we consider functions discretely sampled on a grid. A traditional 1D centered SBP derivative operator $D_1$, along with its associated norm operator $H$, satisfy 
\begin{align}
\sU^{\rm T}H D_1\sV + (D_1 \sU)^{\rm T}H \sV=\sU^{\rm T}B\sV\,,\label{Eq.reg_SBP}
\end{align}
where $B$ is the boundary matrix,
for any two functions $\sU$ and $\sV$ sampled on a 1D grid. In dimensions greater than one, $\sV$ will take the role of a vector valued function. With a few alterations, an SBP property directly mimicking Eq.~(\ref{Eq:CovScalar}) in 3D can be written as
\begin{align}
\sU^\mathrm{T}W\sD_a \sV^a + (D_a \sU)^\mathrm{T}W \sV^a  = \sU^\mathrm{T} S_a \sV^a\,.\label{Eq.SBP}
\end{align}
Here, the indices $a$ label the logical coordinates of the block, the operator $\sD_a \equiv \sG^{-1}D_a\sG$ 
approximates the 3-divergence, the operator $D_a$ approximates the gradient, and ${W\equiv H\sG}$ is the covariant norm operator that approximates 3-volume integration, where $\sG$ is a diagonal matrix with the values of $\sqrt{\gamma}$ injected along that diagonal. Finally, ${S_a\equiv B \sS_a}$ is the boundary operator that approximates covariant surface integrals, where $\sS_a$ are diagonal matrices with the values of $s_a\sqrt{\sigma}$ injected along those diagonals, and $\sigma$ is the determinant of the metric on the 2-surface of the boundary. This is not the only way to formulate a covariant SBP energy estimate as one might include an arbitrary positive definite symmetrizer for example. 

In this work, we use a slightly more general SBP framework, that of upwind SBP. Within a single block, the numerical solution is advanced using upwind SBP operators \cite{Mattsson:2017upwind}. For 1D on an equispaced grid, the construction specifies two matrices $Q^\pm$ to satisfy $Q^+=-(Q^-)^T$ and then two separate derivative operators are defined
\begin{align}
D^\pm=H^{-1}\left(Q^\pm + \tfrac{1}{2}B\right)\,,
\end{align}
where $B=\mathrm{diag}(-1,0,\dots,0,1)$. An SBP rule is then satisfied by construction
\begin{align}
\sU^{\rm T}H D^\pm \sV + (D^\mp \sU)^{\rm T}H \sV=\sU^{\rm T}B\sV\,,\label{Eq.dual_SBP}
\end{align}
for any grid functions $(\sU,\sV)$. Thus, the triplet $(Q^\pm,H)$ also satisfies a discrete analogue of integration by parts, and this is known as a \emph{dual pairing} SBP scheme \cite{DualPairSBP}. This triplet has some useful properties, namely that  
\begin{align}
D_1 &\equiv \tfrac{1}{2}(D^++D^-)\,,\\ H^{-1}S_1 &= \tfrac{1}{2}(D^+-D^-)\,,
\end{align}
where $D_1$ is always a traditional centered SBP operator. If the matrix $S_1$ is additionally negative semi-definite, the triplet $(Q^\pm,H)$ is known as an \emph{upwind} SBP scheme \cite{Mattsson:2017upwind}. This added property produces a centered SBP and numerical dissipation pair $(D_1, H^{-1}S_1)$, which is very useful as a separate numerical dissipation operator need not be constructed after the fact. The $D^\pm$ operators can be applied asymmetrically in a first order hyperbolic system, which has been shown to greatly improve the spectral properties on the grid compared to centered schemes, see for example  \cite{DualPairingWithDispersionPreserve,DispersionRelationPreservingSBP}. This scheme type ensures that the dispersion relation of wave equations is preserved much more accurately compared to traditional centered schemes. A multidimensional problem is then defined via tensor products, effectively treating a 3D domain as a collection of 1D problems. To define the asymmetric dissipative scheme of \cite{Dailey:2026sbp}, one sets the divergence as $\sD_a \rightarrow \sG^{-1}D^+_a\sG$, the gradient as $D_a\rightarrow D^-_a$, and adds unit strength dissipation on the whole state vector with $H^{-1}S_1$.

\subsection{Embedded boundary summation by parts operators}\label{sec:embedded-operators}

\begin{figure}[t]
  \centering
  \includegraphics[width=0.9\columnwidth]{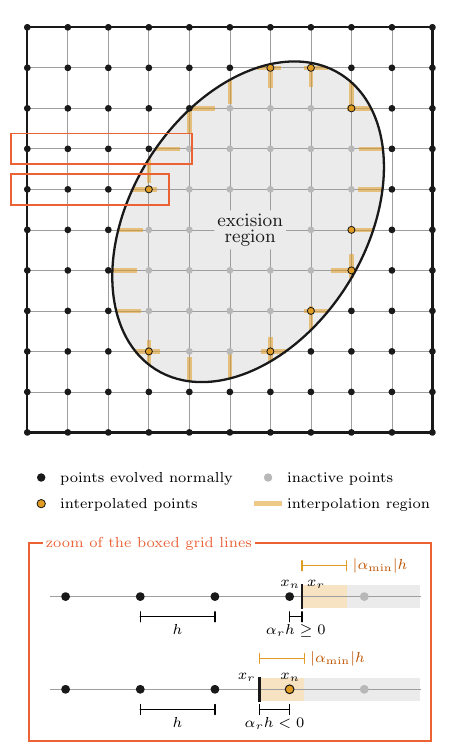}
  \caption{Schematic of the EB-SBP method on a 2D slice with an elliptical embedded boundary. Every grid line that meets the
  ellipse is cut there and each segment carries its own active range of stencil grids which includes the nearest point inside the boundary when its offset satisfies ${\alpha_{\min}\le\alpha_r<0}$ and otherwise the nearest point outside. Every offset lies in the defined window $[\alpha_{\min},\alpha_{\max})$ of unit width.  Endpoints inside the boundary lie in the interpolation region, a depth $|\alpha_{\min}|h$ along its grid line. They are part of active stencils in the computational domain, and rather than using Cartesian EB-SBP right-hand sides they obtain their data by interpolation from a boundary-fitted shell grid (see Fig.~\ref{fig:moving-boundary-rk}) so as to avoid the trapped point problem, while points deeper inside are inactive. The red inset zooms in on two boxed grid lines: one whose endpoint $x_n$ lies outside the boundary ($\alpha_r\ge0$), and one whose endpoint lies inside it ($\alpha_r<0$).}
  \label{fig:embedded-boundary}
\end{figure}

The upwind SBP operators defined previously assume that the boundary of the domain ends on a grid point. This is true for a multiblock grid, but is not true if an excision region is desired on the inner Cartesian block. A multiblock method can also be used to achieve a spherical excision boundary (see for example \cite{Pazos:2009vb,Schnetter_2006}), but grid cells will become clustered near the excision boundary, reducing the largest stable time step. This is also not easily accomplished if one desires a moving excision boundary, which typically requires the use of a dual-frame evolution scheme \cite{Scheel_2006}. To circumvent these problems, we use the EB-SBP operators developed in \cite{Dailey:2026sbp}, where the last grid cell of the domain need not coincide with the physical boundary position, allowing for an arbitrarily shaped boundary to be embedded on a regular grid. 

The construction of EB-SBP operators in 1D defines an
equidistant grid line of $n$ points with ${x_k=x_1+(k-1)h}$ with $1\leq k\leq n$ for first grid point $x_1$. The left and right boundary positions are allowed to sit slightly off of the grid lattice
\begin{equation}
 x_l=x_1-\alpha_lh\,,\qquad
 x_r=x_n+\alpha_rh\,.
 \label{eq:embedded-offsets}
\end{equation}
The parameters $\alpha_{l,r}$ measure the signed distance of the boundary \emph{away}
from the first or last active point in units of $h$.  A positive $\alpha_{l,r}$
places the boundary position outside the grid and the closure extrapolates, while a negative $\alpha_{l,r}$ places it between the last two active points and the closure
interpolates (see Fig.~\ref{fig:embedded-boundary}).  Values of the solution at $x_{l,r}$ come from interpolation/extrapolation vectors $e_{l,r}$ of accuracy order $b$, defined on the monomial grid samples $X_q$ with components $x^q/q!$ by
\begin{equation}
 e_l^TX_q=\frac{x_l^q}{q!},\quad
 e_r^TX_q=\frac{x_r^q}{q!},
 \quad q\in[0,b].
 \label{eq:embedded-closure-vectors}
\end{equation} 
The boundary operator is defined via $e_{l,r}$ such that the boundary flux enters/exits through the physical boundary position
\begin{equation}
 B_\alpha=-e_le_l^T+e_re_r^T\,.
 \label{eq:embedded-boundary-operator}
\end{equation}
As for the boundary-conforming upwind operators, the EB-SBP method enforces
${Q^+_{\alpha}=-(Q^-_{\alpha})^T}$ with an associated diagonal norm $H_\alpha$, these matrices now depending explicitly on $\alpha_{l,r}$. The remaining free parameters are fixed by the accuracy conditions
\begin{equation}
 \left(Q_\alpha^\pm+\tfrac12B_\alpha\right)X_q-H_\alpha X_{q-1}=0,
 \qquad q\in[0,b]\,.
 \label{eq:embedded-accuracy}
\end{equation}
When these conditions do not determine the operator uniquely, the
residual error is minimized over ${b<q\leq2b-1}$
\cite{Dailey:2026sbp}.  An operator of interior order $p$ and
boundary order $b$ is labeled $D^\pm_{p-b}$ and this work utilizes $D^\pm_{5-2}$,
$D^\pm_{7-3}$, and $D^\pm_{9-4}$. Each operator comes with a design offset range ${\alpha_{\rm min}\leq\alpha_{l,r}<\alpha_{\rm max}}$: $[-1/2,1/2)$ for $D^\pm_{5-2}$, $[-3/5,2/5)$ for $D^\pm_{7-3}$, and $[-2/3,1/3)$ for $D^\pm_{9-4}$.

These 1D operators are generalized to multidimensional simulations via tensor products. In higher dimensions, three geometric pathologies can limit the method \cite{Mattsson:2017embedded}. A \emph{trapped point} occurs where a nearly tangent grid line leaves a point with too few active neighbors. A \emph{slender geometry} occurs where one point belongs to several stencil lines. A \emph{narrow domain} occurs where opposing boundaries leave no room for an interior stencil. The geometry of this work is chosen so that none of these three complications arise. The excision regions are convex, so every active point lies on a grid-line segment that has enough points at some minimum resolution, and we design the numerical methods such that trapped points do not occur inside the embedded surface.

Although the 1D EB-SBP scheme admits an energy estimate and thus provable stability, no such estimate is available in two or three dimensions in the presence of embedded boundaries \cite{Mattsson:2017embedded,Dailey:2026sbp}. In \cite{Mattsson:2017embedded}, a rigorous stability analysis in 2D indicated the need for increased numerical dissipation near embedded boundaries. For the scalar wave system Eqs.~(\ref{Eq.StaticSystem1})--(\ref{Eq.StaticSystem3}), the multidimensional EB-SBP discretization has a large family of eigenvalues near zero, and for several of the operators used here some of them have positive real parts, resulting in an unstable scheme without constraint damping. Derivative constraint damping shifts this family into the negative spectrum and results in a stable scheme \cite{Dailey:2026sbp}.

\subsection{Boundary Conditions}\label{sec:bcs}

\subsubsection{Scalar Fields}\label{sec:scalar-bc}

The standard method of applying BCs to systems of hyperbolic IBVPs is the method of characteristics. The characteristic modes and speeds are defined based on the eigenvectors and eigenvalues of the principal part of the system \cite{Alcubierre:1138167}.  The modes can be referred to via a basis adapted to the surface on which the BCs are imposed. In general the boundary surface is time-dependent and its history is a timelike worldtube $\sB$, defined as the zero set of a spacetime function $\varphi(x^\mu)$, with unit normal and induced metric
\begin{align}
    r_\mu=-\frac{\nabla_\mu\varphi}{\sqrt{\nabla^\alpha\varphi\nabla_\alpha\varphi}}\,,\qquad h_{\mu\nu}=g_{\mu\nu}-r_\mu r_\nu\,.\label{Eq:WT-normal}
\end{align}
Here $\varphi$ is positive inside the computational domain so that $r^\mu$ is outward pointing. The construction requires the worldtube be timelike (i.e., ${\nabla^\alpha\varphi\nabla_\alpha\varphi>0}$), and thus automatically breaks down when BCs need not be applied, as no incoming characteristics exist on a non-timelike boundary.  As $r^\mu$ is not in general purely spatial, a surface that moves within the 3-space has ${n^\mu r_\mu\neq0}$, and only a surface at rest with respect to the slicing reduces $r^\mu$ to the spatial normal $s^\mu\propto\gamma^{\mu\nu}r_\nu$ used in the familiar treatment.

For the timelike part of the basis, one must choose a timelike vector field $\xi^\mu$ orthogonal to $r^\mu$ and thus tangent to the worldtube. It is the velocity field of the observers with respect to which the BCs are stated, and these observers are carried by the surface. With ${|\xi|^2=-\xi^\mu\xi_\mu}$, the unit vector
\begin{align}
    u^\mu=\frac{\xi^\mu}{|\xi|}\label{Eq:WT-u}
\end{align}
is the four-velocity of these observers. We can then build two null vectors and the 2-metric from $u^\mu$ and $r^\mu$:
\begin{align}
    &\ell^\mu=\frac{u^\mu+r^\mu}{\sqrt{2}}\,,\qquad
    k^\mu=\frac{u^\mu-r^\mu}{\sqrt{2}}\,,\label{Eq:WT-null}\\&
    \sigma_{\mu\nu}=g_{\mu\nu}+2\ell_{(\mu}k_{\nu)}\,,\label{Eq:WT-basis}
\end{align}
satisfying ${\ell^\mu k_\mu=-1}$. The characteristic modes are then the plain directional derivatives along this basis, which we obtain from the single decomposition ${\partial_\alpha\psi=\Psi n_\alpha+\psi_\alpha}$, where $\psi_\alpha$ is the purely spatial covector whose components are $\psi_i$:
\begin{align}
U^+ &\equiv k^\alpha\partial_\alpha \psi=\big(k^\alpha n_\alpha\big)\Psi+k^\alpha\psi_\alpha\,,\label{Eq:Char-Up}\\
U^- &\equiv \ell^\alpha\partial_\alpha \psi=\big(\ell^\alpha n_\alpha\big)\Psi+\ell^\alpha\psi_\alpha\,,\label{Eq:Char-Um}\\
U^\perp_{\mu} &\equiv\sigma\indices{_\mu^\nu}\partial_\nu \psi=\sigma\indices{_\mu^\beta}\big(\Psi n_\beta+\psi_\beta\big)\,.\label{Eq:Char-Uperp}
\end{align}

The characteristics $U^\pm$ are null, with speeds $\pm1$ measured
in an orthonormal frame at the boundary, while the tangential modes are static ($c_\perp=0$). With this choice of basis, $U^-$ is always the incoming mode requiring BCs when the boundary is timelike. Thus we assign it the physical incoming degrees of freedom and replace it with the physical BCs (i.e. ${U^-\rightarrow U^{-\rm BC}}$).  The target boundary value of the state vector is reconstructed by inverting ${\partial_\alpha\psi=-U^+\ell_\alpha-U^-k_\alpha+U^\perp_\alpha}$,
\begin{align}
\Psi^{\rm BC}&=\big(n^\alpha\ell_\alpha\big)U^++\big(n^\alpha k_\alpha\big)U^{-\rm BC}-n^\alpha U^\perp_\alpha\,,\label{Eq:Recon-Psi}\\
\psi^{\rm BC}_{i}&=\gamma\indices{_i^\alpha}\big[U^\perp_\alpha-\ell_\alpha U^+-k_{\alpha}U^{-\rm BC}\big]\,.\label{Eq:Recon-psi}
\end{align}

When $\xi^\mu$ is also a Killing vector, the conservation law ${\nabla_\mu J^\mu=0}$ for ${J^\mu=T^{\mu\nu}\xi_\nu}$ implies the energy on a slice changes only through the flux density of $J^\mu$ across the worldtube, ${r^\mu T_{\mu\nu}\xi^\nu}$. Rewriting the flux density in terms of the characteristics produces
\begin{align}
    r^\mu T_{\mu\nu}\xi^\nu=\frac{|\xi|}{2}\Big[\big(U^-\big)^2-\big(U^+\big)^2\Big]\,.\label{Eq:Static-Flux}
\end{align}
While the flux takes this form for any $\xi^\mu$ tangent to the worldtube, the conservation law only holds when $\xi^\mu$ is also a Killing vector. The Killing vector $\partial_t$ can only be used as $\xi^\mu$ when the boundary is fixed relative to the slice, so that $\xi^\mu r_\mu=0$ holds. The form of the flux suggests the one-parameter family of BCs
\begin{align}
    U^{-\rm BC} &= -\kappa\,U^+\,.\label{Eq:Static-BCa}
\end{align}
Substituting this BC into the flux gives
\begin{align}
    r^\mu T_{\mu\nu}\xi^\nu=-\frac{|\xi|}{2}\big(1-\kappa^2\big)\big(U^+\big)^2\,,\label{Eq:Static-BCFlux}
\end{align}
so the single coefficient $\kappa$ dictates the energy flux measured by the observers $u^\mu$. While $\kappa$ does not necessarily need to be a constant, the values $\kappa=\pm1$ make the radiative flux vanish, $|\kappa|<1$ is dissipative, and $|\kappa|>1$ injects energy. The choice $\kappa=0$ sets ${U^{-\rm BC}=0}$ and is the purely outgoing, or transparent, condition.

For a worldtube at rest, Eq.~(\ref{Eq:Static-BCa}) recovers some classical BCs. Setting $\kappa=+1$ gives ${\partial_t \psi=0}$, the classic Dirichlet condition. Setting instead $\kappa=-1$ gives ${r^i\psi_i=0}$, the classic Neumann condition. In general, this motivates the terms Dirichlet type (${\kappa=+1}$) and Neumann type (${\kappa=-1}$) for the two possible conservative/reflective BCs.

\subsubsection{Electrodynamics}

An analysis of the characteristic matrices of the EM system yields identical structure as the scalar wave case, and the same worldtube adapted null basis can be applied to the decomposition ${\partial_\alpha A_\mu=\Psi_\mu n_\alpha+\psi_{\alpha\mu}}$, now with a free index $\mu$ carried throughout:
\begin{align}
U^+_{\mu} &\equiv k^\alpha\partial_\alpha A_{\mu}=\big(k^\alpha n_\alpha\big)\Psi_\mu+k^\alpha\psi_{\alpha\mu}\,,\label{Eq:EM-Char-Up}\\
U^-_{\mu} &\equiv \ell^\alpha\partial_\alpha A_{\mu}=\big(\ell^\alpha n_\alpha\big)\Psi_\mu+\ell^\alpha\psi_{\alpha\mu}\,,\label{Eq:EM-Char-Um}\\
U^\perp_{\alpha\mu} &\equiv\sigma\indices{_\alpha^\beta}\partial_\beta A_{\mu}=\sigma\indices{_\alpha^\beta}\big(\Psi_\mu n_\beta+\psi_{\beta\mu}\big)\,.\label{Eq:EM-Char-Uperp}
\end{align}
There are four incoming wave components $U^-_\mu$ to prescribe on a timelike boundary, each with their own interpretation.

By introducing the gauge constraint $\sC$, we force one of the incoming modes to be associated with its violations. Expressed in terms of the characteristics, the definition of $\sC$ reads
\begin{align}
    \sC=-k^\mu U^-_\mu-\ell^\mu U^+_\mu+\sigma^{\mu\nu}U^\perp_{\mu\nu}-\Gamma^\mu A_\mu-\sH\,,\label{Eq:ConstraintExpansion}
\end{align}
so one of the components of $U^-_\mu$ controls the value of the gauge constraint on the boundary
\begin{align}
    k^\mu U^-_\mu=\sigma^{\mu\nu}U^\perp_{\mu\nu}-\ell^\mu U^+_\mu-\Gamma^\mu A_\mu-\sH-\sC^{\rm BC}\,,\label{Eq:ConstraintBC}
\end{align}
for an arbitrary function $\sC^{\rm BC}$. The natural choice is to make the boundary constraint preserving by setting $\sC^{\rm BC}=0$, which acts to prevent constraint violations from entering through the boundary. 

The $\ell^\mu$ component of the incoming modes in the EM system is associated with the incoming gauge freedom. This is because the Faraday tensor $F_{\mu\nu}$ is antisymmetric and thus physically insensitive to symmetric parts of $\partial_\mu A_\nu$, and thus the symmetric component $\ell^\mu\ell^\nu\partial_\mu A_\nu$. We can associate some of the symmetric parts of the incoming and outgoing modes as
\begin{align}
    \ell^\mu U^{-\rm BC}_\mu=-\kappa_g\,k^\mu U^+_\mu\,,\label{Eq:GaugeBC}
\end{align}
for some ``gauge reflection coefficient'' $\kappa_g$. The value of this coefficient will be motivated by an energy estimate argument at the end of this section. Conditions on $k^\mu U^-_\mu$ and $\ell^\mu U^-_\mu$
account for two incoming components and the remaining two are tangential,
$\sigma\indices{_\mu^\nu} U^-_\nu$.

Similar to the scalar field case, we can prescribe BCs that control the physical flux of EM waves. The radiative degrees of freedom live in the 2-plane that is tangent to the worldtube and orthogonal to $u^\mu$. The 2-metric is the projector onto that plane, ${\sigma_{\mu\nu}=g_{\mu\nu}+u_\mu u_\nu-r_\mu r_\nu}$, and its area form is ${\varepsilon_{\mu\nu}\equiv\varepsilon_{\mu\nu\alpha\beta}\,u^\alpha r^\beta}$. The two radiative degrees of freedom are carried by the combinations
\begin{align}
    W^\pm_\mu\equiv\sigma\indices{_\mu^\nu}E_\nu\pm\varepsilon\indices{_\mu^\nu}B_\nu\,,
\end{align}
with $E_\mu$ and $B_\mu$ measured by the observers $u^\mu$, which separate the two null directions cleanly,
\begin{align}
    W^+_\mu&=\sqrt{2}\big(k^\nu U^\perp_{\mu\nu}-\sigma\indices{_\mu^\nu}U^+_\nu\big)\,,\label{Eq:EM-Wplus}\\
    W^-_\mu&=\sqrt{2}\big(\ell^\nu U^\perp_{\mu\nu}-\sigma\indices{_\mu^\nu}U^-_\nu\big)\,.\label{Eq:EM-Wminus}
\end{align}
In terms of these variables the boundary flux density $r^\mu T_{\mu\nu}\xi^\nu$ is a difference of squares,
\begin{align}
    r^\mu T_{\mu\nu}\xi^\nu&=\frac{|\xi|}{16\pi}\big(W^{-\mu}W^-_\mu-W^{+\mu}W^+_\mu\big)\,,\label{Eq:EM-FluxChar}
\end{align}
the EM counterpart of Eq.~(\ref{Eq:Static-Flux}). Both radiative BCs can then be imposed as the single linear relation
\begin{align}
    W^-_\mu=M\indices{_\mu^\nu}W^+_\nu\,,\label{Eq:EM-Reflection}
\end{align}
for a reflection tensor $M_{\mu\nu}$ that maps the tangent plane into itself. The energy flux then becomes
\begin{align}
    \frac{|\xi|}{16\pi}W^{+\mu}\big(M\indices{_\alpha_\mu}M\indices{^\alpha_\nu}-\sigma_{\mu\nu}\big)W^{+\nu}\,,
\end{align}
which is completely determined by $M_{\mu\nu}$. A two-parameter family specifies the amplitude and polarization of
the reflected waves:
\begin{align}
    M_{\mu\nu}(\theta)=\kappa\,[\cos(\theta)\,\sigma_{\mu\nu}-\sin(\theta)\,\varepsilon_{\mu\nu}]\,,\label{Eq:EM-BCFamily}
\end{align}
with ${\kappa\in[0,1]}$. This encodes the two degrees of freedom in $M_{\mu\nu}$ as a scale and a rotation angle. The physical flux reduces to 
\begin{align}
    r^\mu T_{\mu\nu}\xi^\nu&=-\frac{|\xi|}{16\pi}\big(1-\kappa^2\big)W^{+\mu}W^+_\mu\,,
\end{align}
so $\kappa$ controls the energy flux exactly as it does for the scalar field, while $\theta$ rotates the polarization of a reflected wave and does not affect the flux.  Because $\varepsilon\indices{_\mu^\nu}$ exchanges the roles of $E_\mu$ and $B_\mu$ in $W^\pm_\mu$, $\theta$ can also be thought of as a duality rotation between the electric and magnetic fields.  The duality rotation by an angle $\vartheta$, ${E_\mu\to E_\mu\cos\vartheta+B_\mu\sin\vartheta}$ and ${B_\mu\to B_\mu\cos\vartheta-E_\mu\sin\vartheta}$, maps ${\kappa W^\pm_\mu\to M\indices{_\mu^\nu}(\pm\vartheta)W^\pm_\nu}$, and therefore maps the member $(\kappa,\theta)$ of Eq.~(\ref{Eq:EM-BCFamily}) to $(\kappa,\theta-2\vartheta)$.  The incoming characteristics that carry this two parameter family can then be written as
\begin{align}
    \sigma\indices{_\mu^\nu}U^{-\rm BC}_\nu=\ell^\nu U^\perp_{\mu\nu}-M\indices{_\mu^\nu}\big(k^\alpha U^\perp_{\nu\alpha}-\sigma\indices{_\nu^\alpha}U^+_\alpha\big)\,,\label{Eq:EM-BCSolved}
\end{align}
which together with Eqs.~(\ref{Eq:ConstraintBC}) and~(\ref{Eq:GaugeBC}) supplies all four components of $U^-_\mu$.

Some familiar BCs are members of this two parameter family. A perfect conductor, ${\sigma\indices{_\mu^\nu}E_\nu=0}$, is ${(\kappa,\theta)=(1,\pi)}$ and its magnetic counterpart ${\sigma\indices{_\mu^\nu}B_\nu=0}$ is ${(\kappa,\theta)=(1,0)}$. A generic impedance boundary of strength ${Z\geq0}$ has ${\kappa=|1-Z|/(1+Z)}$ with ${\theta=\pi}$ for ${Z\leq1}$ and ${\theta=0}$ for ${Z>1}$, and the transparent, purely outgoing condition (${Z=1}$) is ${\kappa=0}$, which sets ${W^-_\mu=0}$.  The two conductors are exchanged by the duality rotation with ${\vartheta=\pi/2}$, which shifts $\theta$ by $\pi$, and ${\kappa=0}$ is the only member that the duality rotation leaves unchanged.

Since all components of $\partial_\mu A_\nu$ are evolved, the IBVP system is richer than what can be physically measured. To motivate BCs on the non-physical degrees of freedom, we can analyze the energy estimate that comes from the symmetric hyperbolicity, which contains every component of $U^-_\mu$ for an appropriate positive definite symmetrizer $m^{\mu\nu}$. The energy estimate's flux density across the worldtube is
\begin{align}
    \mathfrak{F}\equiv\frac{|\xi|}{2}\,m^{\mu\nu}\Big[U^-_\mu U^-_\nu-U^+_\mu U^+_\nu\Big]\,.\label{Eq:SHFlux}
\end{align}
For the observer-adapted positive-definite symmetrizer ${m^{\mu\nu}=g^{\mu\nu}+2u^\mu u^\nu=\ell^\mu\ell^\nu+k^\mu k^\nu+\sigma^{\mu\nu}}$ (which reduces to $\delta^{\mu\nu}$ in an orthonormal rest frame of $u^\mu$), the gauge contribution to Eq.~(\ref{Eq:SHFlux}) is
\begin{align}
    -\frac{|\xi|}{2}\big(1-\kappa_g^2\big)\big(k^\mu U^+_\mu\big)^2\,,
\end{align}
which is nonpositive only for ${|\kappa_g|\leq1}$ as $|\kappa_g|>1$ injects ``gauge energy'' through the boundary. Within ${|\kappa_g|\leq1}$, the value ${\kappa_g=0}$ admits no incoming gauge wave, so gauge content generated in the interior leaves through the boundary and does not return, and $A_\mu$ stays as small as the gauge source $\sH$ allows. The choice ${\kappa_g=\pm1}$ reflects the gauge modes instead and leaves dynamic gauge modes in the domain, and since the reflected content cannot affect any physical field, any choice of $\kappa_g$ is physically equivalent, and ${\kappa_g=0}$ is the natural choice only because it keeps the gauge sector small. 

The constraint component $k^\mu U^-_\mu$ is not controlled by this estimate. Instead, the choice of $\sC^{\rm BC}$ bounds the energy estimate of $\sC$ itself. By Eq.~(\ref{Eq:GaugeConstraintDamped}) the constraint obeys a scalar wave equation, and ${\sC^{\rm BC}=0}$ is a homogeneous Dirichlet condition for it on the worldtube, which conserves the constraint energy exactly as a Dirichlet-type BC does for a scalar field.

\subsubsection{Imposing boundary conditions with simultaneous approximation terms}
\label{sec:sat}

The BCs above are imposed weakly, through SATs added to the semi-discrete evolution equations at the boundary points \cite{Carpenter:1999sat}. With the state vector ${U=(\psi,\psi_i,\Psi)}$, each boundary point evolves as
\begin{align}
    \partial_t U=L(U)+\nu\,\big(U^{\rm BC}-U\big)\,,\label{Eq:SAT}
\end{align}
where $L$ is the discretized right hand side of Eqs.~(\ref{Eq.StaticSystem1})--(\ref{Eq.StaticSystem3}) and $U^{\rm BC}$ is the target boundary state. The target is built by computing the outgoing and tangential characteristics $U^+$ and $U^\perp_\mu$ from the point's own state, replacing only the incoming characteristic by its prescribed value $U^{-\rm BC}$, and reconstructing $(\Psi^{\rm BC},\psi_i^{\rm BC})$ with Eqs.~(\ref{Eq:Recon-Psi}) and~(\ref{Eq:Recon-psi}). Since $U^{\rm BC}$ and $U$ share their outgoing and tangential characteristics, the SAT term effectively acts on the incoming characteristic alone, relaxing $U^-$ toward $U^{-\rm BC}$ at the rate $\nu$. The same holds for the EM system component by component: Eqs.~(\ref{Eq:ConstraintBC})--(\ref{Eq:EM-BCSolved}) supply all four $U^{-\rm BC}_\mu$, which mix the components, while the reconstruction of each $(\Psi_\mu,\psi_{i\mu})$ is similar to that of the scalar field.

The penalty strength follows from the SBP energy estimate. On a block boundary it is
\begin{align}
    \nu=\frac{\tau_{\rm SAT}\,|\nabla\zeta|}{H_{11}}\,,\label{Eq:SAT-rate}
\end{align}
where $H_{11}$ is the boundary entry of the SBP norm, and $|\nabla\zeta|$ is the magnitude of the gradient of the logical coordinate normal to the boundary, whose direction also supplies the unit normal $s_i$. The discretization is SBP stable whenever ${\tau_{\rm SAT}\geq1/2}$ for a unit incoming speed, and we use ${\tau_{\rm SAT}=1}$. 

On an embedded boundary, the boundary does not necessarily lie on a grid point. Its state is instead the interpolated/extrapolated value ${U_{l,r}\equiv e_{l,r}^TU}$, and the characteristics and the target state $U^{\rm BC}_{l,r}$ are built from $U_{l,r}$. The penalty is applied onto the grid line through the same ${e_{l,r}}$ operators,
\begin{align}
    \partial_t U=L(U)+\tau_{\rm SAT}\,H_\alpha^{-1}e_{l,r}\big(U^{\rm BC}_{l,r}-e_{l,r}^TU\big)\,,\label{Eq:SAT-embedded}
\end{align}
so the SAT is applied to several points at which the components of $e_{l,r}$ are nonzero \cite{Mattsson:2017embedded,Dailey:2026sbp}. 

Derivative constraint damping alters the characteristic fields. The terms of Eqs.~(\ref{Eq.StaticSystem2Damped})--(\ref{Eq.StaticSystem3Damped}) leave the characteristic speeds unchanged but shift the left eigenvectors \cite{Lindblom:2005qh}, so that $\Psi$ enters the characteristic variables of the first-order system through the combination ${\tilde\Psi\equiv\Psi-\gamma_2\psi}$ (and ${\tilde\Psi_\mu\equiv\Psi_\mu-\gamma_2 A_\mu}$ for EM). At block interfaces and exact-data boundaries, the SAT replaces the incoming shifted characteristic with the neighbor or exact value (evaluated with $\gamma_2$ at the updated point) and reconstructs ${\Psi^{\rm BC}=\tilde\Psi^{\rm BC}+\gamma_2\psi}$ from the updated point's own $\psi$, which couples $\psi$ across the interface while leaving $\psi$ itself unpenalized. Physical BCs such as Eqs.~(\ref{Eq:Static-BCa}),~(\ref{Eq:ConstraintBC}),~(\ref{Eq:GaugeBC}), and~(\ref{Eq:EM-BCSolved}), by contrast, constrain the unshifted physical derivatives $U^\pm$ and $W^\pm_\mu$ (equivalently, shifting both the target and interior incoming characteristics by the same local $\gamma_2\psi$ cancels identically in ${\tilde U^{-\rm BC}-\tilde U^-=U^{-\rm BC}-U^-}$ and in the reconstructed boundary state).

\subsection{Moving boundary method}\label{sec:moving-boundary}

\begin{figure}[t]
  \centering
  
  \includegraphics[width=\columnwidth]{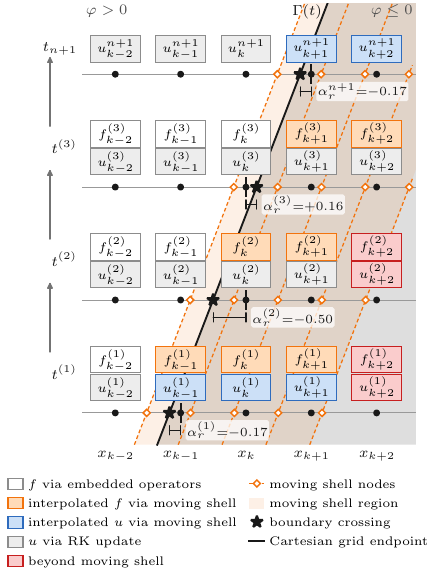}
  \caption{Schematic of an RK step on a Cartesian grid line next to a moving boundary shell.  Each row is an RK stage,
  evaluated at its own stage time $t^{(i)}$, and the excision surface $\Gamma$ moves
  throughout the whole time step.  At every stage, points with $\varphi>0$ obtain $f$ numerically via the EB-SBP operators, while points with
  $\varphi\le0$ that the shell covers calculate $f$ interpolated and frame transformed from the shell.  The state $u$ of the shell covered
  points is interpolated from the moving shell only at the start of the time step.  A point beyond the shell's inner edge, here $x_{k+2}$ at the first two stages, is inactive and not evolved until the shell's inner edge passes it.  The columns at $x_{k-1}$ and $x_k$, uncovered by $\Gamma$ after one and two stages, indicate points for which the interpolation scheme was required to give a whole stage history, while the column at $x_{k+1}$ ended up being overwritten by the beginning step interpolation and its interpolated history was not needed, which in general cannot be known ahead of time. The position of the boundary at $t^{(i)}$ informs the stencil offset $\alpha_r$ and the Cartesian grid endpoint is the nearest inside point where ${\alpha_r\ge\alpha_{\min}}$ and otherwise the nearest outside point.}
  \label{fig:moving-boundary-rk}
\end{figure}

The EB-SBP method was originally designed for static domains on regular Cartesian grids. In order to move an excision region around on that grid, we require a moving boundary method. The difficulty with a time dependent boundary is that a generic time integration method requires a consistent time history for all grid points and this will not always be the case as points transition from the inside of the excision region to outside (i.e., inactive to active). This is known as the ``freshly cleared cell'' problem, and our moving boundary method is based on those presented in \cite{Gabbard:2024moving}. 

The moving boundary method we present here is applicable to any explicit RK scheme expressed in the modified Shu--Osher form. This form expresses the state vector at time $t_n$ as $u^n$, the next time step at ${t_{n+1}=t_n+\Delta t}$ as $u^{n+1}$, and the intermediate stage values as $u^{(i)}$. The algorithm proceeds as
\begin{align}
 u^{(0)}&=u^n\,,\nonumber\\
 u^{(i)}&=d_i\,u^{(0)}+\sum_{j=1}^{i-1}a_{ij}\,u^{(j)}
   +\Delta t\sum_{j=1}^{i-1}b_{ij}\,f^{(j)}\,,\nonumber\\
 u^{n+1}&=u^{(s+1)}\,,
 \label{eq:shu-osher}
\end{align}
where $f^{(i)}=f\big(u^{(i)},t^{(i)}\big)$ is the approximation to the right hand side of the evolution equations at stage time ${t^{(i)}=t_n+c_i\,\Delta t}$, with ${d_1=1}$ and ${c_1=0}$ so that the first stage is ${u^{(1)}=u^n}$, as it must be for an explicit scheme. The coefficient set ${(a_{ij},b_{ij},c_i,d_i)}$ then defines the RK scheme, and any RK method can be cast into this form via its Butcher tableau \cite{Gabbard:2024moving}.

Within the inner Cartesian block of the domain, a time dependent level set $\varphi(x^i,t)$ is maintained as samples on the grid and the function $\varphi(x^i,t)$ vanishes exactly on the excision surface. The active computational domain and the excision surface at time $t$ are defined as
\begin{align}
 \mathcal M(t)&=\{x^i:\varphi(x^i,t)>0\}\,,\nonumber\\
 \Gamma(t)&=\{x^i:\varphi(x^i,t)=0\}\,.
 \label{eq:excision-level-set}
\end{align}
To facilitate the IBVP evolution, the boundary surface must first be located from the samples of $\varphi$. The EB-SBP closure requires, on every grid line that meets $\Gamma(t)$, the offset $\alpha_{l,r}$ of Eq.~(\ref{eq:embedded-offsets}). In this work, that line crossing is located via a root finding algorithm that matches the boundary accuracy order $b$ of the EB-SBP operator being used. Starting from an active point within the operator's boundary width of the surface, we walk along each of the six axis directions until $\varphi$ changes sign between consecutive samples, $\varphi_k>0\geq\varphi_{k+1}$. Then, a degree-$b$ Lagrange interpolant is fitted to $\varphi_{k+1}$ and the $b$ active points behind it,
\begin{equation}
 P(\alpha_0)=\sum_{m=0}^{b}\varphi_{k+1-m}\prod_{\substack{j=0\\ j\neq m}}^{b}\frac{j+\alpha_0}{j-m}\,.
 \label{eq:crossing-interpolant}
\end{equation}
The polynomial $P(\alpha_0)=0$ is then solved on the bracket $\alpha_0\in[-1,0]$, and the last active grid cell along that line is chosen to keep the resulting $\alpha_{l,r}\in[\alpha_{\rm min},\alpha_{\rm max})$. The sign change in $\varphi$ guarantees that the bracket contains a root, and for a sufficiently resolved surface it contains exactly one. Since the interpolant is exact for polynomials of degree $b$, the crossing is located to an accuracy of $\mathcal O(h^{b+1})$. The samples of $\varphi$ are updated at every RK stage to facilitate the motion of the boundary, and thus this $\varphi=0$ search must be repeated for every grid point near the boundary at every stage time $t^{(i)}$.

The time history of a generic time integration scheme is cut off whenever a single grid sample of $\varphi$ changes sign during the time span of the algorithm stages. When a grid point that the boundary surface approaches is covered by the excision region during some stage and becomes inactive at time $t_{n+1}$, no special treatment is needed as no integration step need be completed in this case. However, a point the surface leaves behind becomes active with no initial stage history, which is the freshly cleared cell problem. To treat this issue, a band of inactive points within the excision surface is maintained as an extension of the solution at each stage, carrying both a consistent $u^{(i)}$ and $f^{(i)}$. This way any point crossing into $\mathcal M(t)$ is already equipped with a consistent time history from interpolations performed in its past. The method that supplies the extension of $u^{(i)}$ and $f^{(i)}$ distinguishes the following two excision modes.

\paragraph*{Excision Mode 1: prescribed interior.}
The solution on the inside of the boundary is prescribed during the whole evolution. The incoming characteristics and the state $u^{(i)}$ inside the surface are then evaluated from this prescribed solution. This is the excision mode used for the convergence tests of \cite{Dailey:2026sbp}, but will not be used in this work. Every time $u^{(i)}$ or $f^{(i)}$ may be needed inside the boundary, it is obtained via analytical derivatives of this prescribed solution. This mode is useful for worldtube excision, a process where an analytic solution is coupled to the surrounding numerical domain \cite{Wittek_2023}.

\begin{figure*}[t]
  \includegraphics[width=\textwidth]{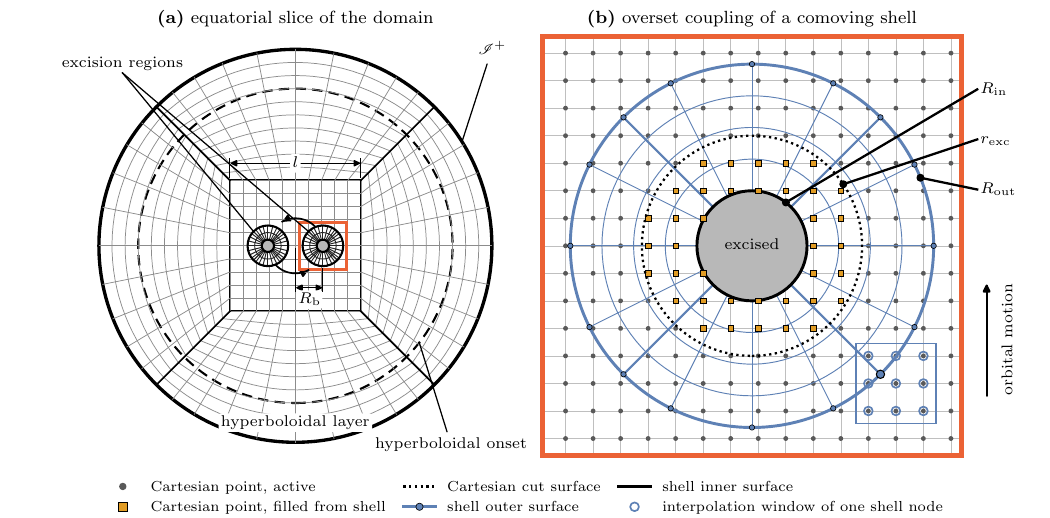}
  \caption{Schematic of the binary grid layout in the equatorial plane. (a) The Cartesian block
  is surrounded by cubed-sphere patches, which share its
  boundary points and extend with a uniform radial map to $\scri$ (bold
  circle) with the hyperboloidal layer beginning at
  the dashed onset.  Each excision region is wrapped by its own moving multipatch shell,
  and the arrows mark the orbit of radius $R_{\rm b}$ inside the Cartesian block of side length $l$.  (b) A zoom from the left panel indicating the overset coupling of one comoving shell.  The shell's
  inner surface of radius $R_{\rm in}$ carries the physical BC, while the Cartesian cut
  surface of radius $r_{\rm exc}$ lies within the shell from which interpolated incoming interface data is obtained. The
  nodes on the shell's outer surface of radius $R_{\rm out}$ obtain interpolated incoming interface data instead from the Cartesian grid. The open circles mark the degree-$b$ interpolation window of one of these outer-surface nodes, which extends away from the body along each axis so that it reads only active Cartesian points.}
  \label{fig:shell_schematic}
\end{figure*}

\paragraph*{Excision Mode 2: body-fitted shell.}
To facilitate a situation where the solution on the inside is not known, a small boundary-fitted shell is introduced to provide the missing values of $u^{(i)}$ and $f^{(i)}$ inside the boundary via interpolation. Each excised region is surrounded by its own small multipatch shell that rigidly translates with its body's center $z_A^i(t)$ via ${\xi^i=x^i-z_A^i(t)}$ (without rotating the shell coordinates) and is evolved with upwind SBP operators. Because the translation is rigid, the constant-$t$ slices, flat spatial metric, and shell Jacobians remain time independent, while the body's velocity enters the flux-conservative system of Eqs.~(\ref{Eq.StaticSystem1})--(\ref{Eq.StaticSystem3}) and~(\ref{Eq.EMStaticSystem1})--(\ref{Eq.EMStaticSystem3}) as a spatially uniform, time-dependent shift ${\beta^i(t)=v_{\rm b}^i(t)=\dot z_A^i(t)}$ (with derivative constraint damping $+\gamma_2\sC_i$ applied to $\partial_t\psi_i$ only, keeping $\partial_t\Psi$ in pure flux-divergence form). All evolved fields on the moving shell are stored in inertial Cartesian components, so state interpolation between the shell and the static Cartesian grid requires no tensor rotation or boost. The moving shell is slightly overset on the active Cartesian grid as seen in Fig.~\ref{fig:shell_schematic}. The embedded cut surface of radius $r_{\rm exc}$ lies strictly inside the moving shell, ${R_{\rm in}<r_{\rm exc}<R_{\rm out}}$. Three interpolation transfers are made, all by local tensor-product Lagrange interpolation, evaluated at every RK stage at the current positions of the target points that require interface boundary data. (i) At each crossing of a Cartesian grid line with the embedded cut surface at radius $r_{\rm exc}$, the needed interface boundary data is obtained via a degree $b$ interpolation from the moving shell's state. From it the incoming characteristic ${U^-}$ along that line is formed, and the Cartesian EB-SBP closure penalizes against it through the SAT term in Eq.~(\ref{Eq:SAT-embedded}). (ii) At each node of the moving shell's outer surface of radius $R_{\rm out}$, the incoming Cartesian state is formed via another degree $b$ interpolation at the shell node's current position, and the shell's outer radial SAT penalizes its incoming characteristic against that state. (iii) The inactive Cartesian points within the region $R_{\rm in}<r<r_{\rm exc}$ receive $u^{(i)}$ and $f^{(i)}$ interpolated at degree $b$ when they are needed to facilitate the required time history for potentially freshly cleared Cartesian points, as shown in Fig.~\ref{fig:moving-boundary-rk}. Because the state fill at a fixed Cartesian point $x^i$ is the time-dependent interpolation ${u_{\rm fill}(t,x)=\mathcal I[u_{\rm shell}(t)](x-z_A(t))}$, the corresponding rate fill transforms from the comoving shell frame to the static Cartesian frame must be frame transformed,
\begin{equation}
  \partial_t u_{\rm fill}\big|_x=\mathcal I[\partial_t u_{\rm shell}](\xi)-v_{\rm b}^j\,\partial_j\mathcal I[u_{\rm shell}](\xi)\,,
  \label{eq:rate-frame-transform}
\end{equation}
where $\partial_j\mathcal I[u_{\rm shell}]$ differentiates the same degree-$b$ Lagrange interpolant used for the state fill so that the interpolated state and rate histories remain consistent across RK stages.

The process of Fig.~\ref{fig:moving-boundary-rk} is distinct from the method in \cite{Gabbard:2024moving} since the state $u^{(i)}$ is not read off or interpolated during the intermediate stages, and is instead updated via the normal RK algorithm given the interpolated and frame transformed $f^{(i)}$ at a given stage. This can only be done this way because we specialize to explicit RK methods. If a diagonally implicit RK method is desired, the full method of \cite{Gabbard:2024moving} must be utilized. It is also important to note that an RK algorithm's stage times $t^{(i)}$ need not be monotonically increasing from the time steps $t_n$ to $t_n+\Delta t$ nor are they restricted to lie between those time steps either. Thus the stages of a generic RK algorithm in the modified Shu--Osher form may move into the past or future in arbitrary order, which can lead to points being uncovered and covered again during the time step in a more complicated fashion than is indicated in Fig.~\ref{fig:moving-boundary-rk}. Because of this, a generic RK time step has a stage time span ${\Delta T=\Delta t(c_{\max}-c_{\min})}$ where ${c_{\min}=\min(0,\min_i c_i)}$ and ${c_{\max}=\max(1,\max_i c_i)}$. A point active at any stage must carry a consistent history at all other stages, so the maintained interpolation band must cover the maximum motion possible during the entire stage time span. If a band $w$ cells within $r_{\rm exc}$ is maintained via the moving shell interpolation scheme, we require
\begin{equation}
  |v_{\rm b}|\,\Delta T\leq (w-|\alpha_{\min}|)h\,,
\end{equation}
with $|v_{\rm b}|$ the magnitude of the prescribed surface velocity $v^i_{\rm b}$. This is a restriction of the same kind as the boundary Courant--Friedrichs--Lewy (CFL) condition of \cite{Gabbard:2024moving}, with $\Delta T$ accounting for the stage times. 

The time step size is also restricted by the CFL condition for hyperbolic problems. If $\lambda^{(a)}$ is the largest absolute characteristic speed along logical direction $a$ scaled relative to the Cartesian grid spacing $h$ (so that $\lambda^{(a)}/h$ is the inverse cell-crossing time along logical axis $a$, accounting for finer local spacing on curvilinear patches such as the moving shells), the time step size is bounded by
\begin{equation}
 \Delta t \leq \mathrm{CFL}\,
 \frac{h}{\displaystyle\max
  \sum_a\lambda^{(a)}}.
 \label{eq:cfl}
\end{equation}
The boundary CFL restriction does not tend to set the time step for the domains considered here, as the CFL stability requirement based on characteristic speeds tends to be more strict. 

The time integration methods we use are the explicit methods presented in \cite{ParsaniOptimizedRK} in the low-storage $3S^*$ form. These methods are already in the modified Shu--Osher form and are optimized for large stability regions. The algorithms used in this work are the $\rm{RK}(5,3)$, $\rm{RK}(18,4)$, and $\rm{RK}(20,5)$ methods, named so to indicate the stage count then accuracy order respectively.

\section{Evolution in a Hyperboloidal Layer}\label{sec:hyperboloidal}

A common problem in binary dynamics, especially in numerical relativity, is that the radiation produced by the binary is effectively measured infinitely far away from the sources, and thus an accurate simulation of that radiation must evolve all the way to null infinity ($\scri$). A hyperboloidal compactification aims to bring $\scri$ to a finite coordinate radius so that the computational domain covers the whole unbounded physical domain. The numerically evolved radiation then leaves the Cauchy grid without an artificial outer boundary and can be measured directly at $\scri$. The hyperboloidal layer must do this without changing the Cauchy near zone containing the binary, and thus must have an onset sufficiently far away from the excision dynamics. We first write the layer as a stationary 3+1 background (Sec.~\ref{sec:hyperboloidal-3p1}), so that it enters the evolution only through a lapse, a shift and a 3-metric. We then give the modified scalar system (Sec.~\ref{sec:hyperboloidal-scalar}) and a 4-potential based EM system (Sec.~\ref{sec:maxwell-layer}).

\subsection{A hyperboloidal layer as a stationary 3+1 background}
\label{sec:hyperboloidal-3p1}

We follow the established framework for stationary hyperboloidal layers \cite{Zenginoglu:2007jw,Zenginoglu:2010cq}, which has been applied previously to 3D test fields and waveform extraction \cite{Zenginoglu:2010zm,Bernuzzi:2011aj}. The metric is the Minkowski metric $\eta_{\mu\nu}$ in inertial coordinates $(t,x^i)$, and $r$ is the Cauchy radius. The compact coordinates are $(\tau,X^i)$, with compact radius $\rho^2=X^iX_i$ and radial unit vector $\hat\rho^i=X^i/\rho$. The hyperboloidal layer is the shell ${\rho_0\leq\rho\leq\rho^+}$ of compact radius, where $\rho_0$ is its onset and $\scri$ lies at $\rho^+$. We write $\Delta=\rho^+-\rho_0$ for its width. The spatial compactification and $\tau$ are chosen together, so that they reduce to the Cauchy coordinates for $\rho\leq\rho_0$ and preserve outgoing retarded time throughout the hyperboloidal layer:
\begin{align}
    \Omega(\rho)&=1-\exp\!\left(1-\frac{\Delta}{\rho-\rho_0}\right)\,,\nonumber\\
    r&=\frac{\rho}{\Omega}\,,\qquad t=\tau+r-\rho\,.\label{eq:layer-map}
\end{align}
Since $1-\Omega=\exp\!\left(1-\Delta/(\rho-\rho_0)\right)$ vanishes together with all of its derivatives as $\rho\rightarrow\rho_0^+$, the layer coordinates match the Cauchy coordinates ($\Omega=1$, $r=\rho$ and $t=\tau$) at $\rho=\rho_0$ to all derivative orders, while $\Omega=0$ and $r=\infty$ at $\rho=\rho^+$. This transformation is outgoing characteristic preserving
\begin{align}
    t-r=\tau-\rho\,,\label{eq:characteristic-preserving}
\end{align}
so outgoing retarded time keeps its coordinate expression and outgoing radial characteristics keep unit characteristic speed \cite{Zenginoglu:2010cq}.

\begin{figure}[t]
 \centering
 \includegraphics[width=\columnwidth]{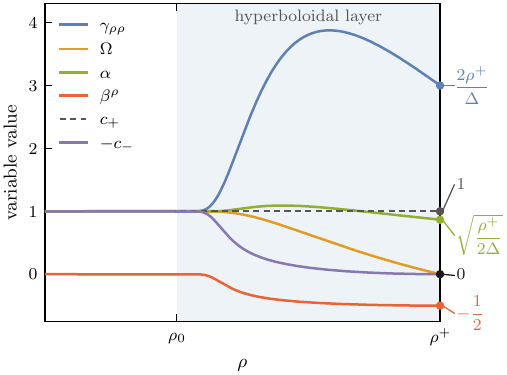}
 \caption{The values of various metric functions and characteristic speeds throughout the hyperboloidal layer. Included are the radial metric $\gamma_{\rho\rho}$, the compactification factor $\Omega$, the lapse $\alpha$, the radial shift
 ${\beta^\rho=\hat\rho_i\beta^i}$, and the radial characteristic speeds $c_\pm$. The
 limiting values at $\scri$, Eq.~(\ref{eq:scri-coefficient-limits}), are given on the
 right. The layer shown has $\rho_0/\Delta=1/2$ for illustration.} 
 \label{fig:layer-profile}
\end{figure}

The evolution is done with respect to the conformal metric, and a scalar field must be rescaled to remain regular at $\scri$,
\begin{align}
    g_{\mu\nu}=\Omega^2\eta_{\mu\nu}\,,\qquad \phi=\Omega^{-1}\psi\,.\label{Eq:Hyp3p1Conformal}
\end{align}
The conformal metric can be expressed as
\begin{align}
    ds^2={}&-\Omega^2d\tau^2-2\big(\mathcal L-\Omega^2\big)\,d\tau\,d\rho+\big(2\mathcal L-\Omega^2\big)\,d\rho^2\nonumber\\
    &+\big(\delta_{ij}-\hat\rho_i\hat\rho_j\big)\,dX^idX^j\,,\label{eq:maxwell-conformal-metric}
\end{align}
where ${d\rho=\hat\rho_i\,dX^i}$ and $\mathcal L\equiv\Omega-\rho\,\partial_\rho\Omega$. The angular part is that of flat space in the Cartesian coordinates $X^i$, so the 3-metric differs from $\delta_{ij}$ only radially, and the 3+1 quantities can be expressed as
\begin{align}
    \gamma_{ij}&=\delta_{ij}+(\gamma_{\rho\rho}-1)\,\hat\rho_i\hat\rho_j\,,\qquad
    \gamma_{\rho\rho}=2\mathcal L-\Omega^2\,,\label{Eq:Hyp3p1General}\\
    \gamma^{ij}&=\delta^{ij}+\big(\gamma_{\rho\rho}^{-1}-1\big)\hat\rho^i\hat\rho^j\,,\qquad
    \sqrt\gamma=\sqrt{\gamma_{\rho\rho}}\,,\nonumber\\
    \alpha&=\frac{\mathcal L}{\sqrt{\gamma_{\rho\rho}}}\,,\qquad
    \beta^i=-\frac{\mathcal L-\Omega^2}{\gamma_{\rho\rho}}\,\hat\rho^i\,.\label{Eq:Hyp3p1CharPres}
\end{align}
At the onset $\rho=\rho_0$, these match the Minkowski values ${\alpha=1}$, ${\beta^i=0}$, ${\gamma_{ij}=\delta_{ij}}$. At $\scri$ they remain finite and the slice remains spacelike. The relevant limiting values as ${\rho\rightarrow\rho^+}$ are
\begin{align}
    \big(\Omega,\,\partial_\rho\Omega,\,\partial_\rho^2\Omega,\,\mathcal L\big)\big|_{\scri}&=\left(0,\,-\frac1\Delta,\,\frac1{\Delta^2},\,\frac{\rho^+}\Delta\right)\,,\nonumber\\
    \big(\alpha,\,\beta^i,\,\gamma_{\rho\rho}\big)\big|_{\scri}&=\left(\sqrt{\frac{\rho^+}{2\Delta}},\,-\frac12\hat\rho^i,\,\frac{2\rho^+}{\Delta}\right)\,.\label{eq:scri-coefficient-limits}
\end{align}
What degenerates at $\scri$ is the Killing vector $\xi^\mu=(\partial_\tau)^\mu$ rather than the slice. Since ${g_{\tau\tau}=-\Omega^2}$, $(\partial_\tau)^\mu$ is timelike in the hyperboloidal layer and null on $\scri$. The radial coordinate speeds of a field obeying the wave equation on $g_{\mu\nu}$ are
\begin{align}
    c_+=1\,,\qquad c_-=-\frac{\Omega^2}{\gamma_{\rho\rho}}\,.\label{eq:layer-speeds}
\end{align}
Thus $c_-\to0$ at $\scri$ and $c_+=1$ everywhere by construction. Since $\scri$ is a pure outflow boundary, no boundary data is needed there. The compactification factor $\Omega$, the radial 3+1 quantities, and the radial speeds throughout a hyperboloidal layer are indicated in Fig.~\ref{fig:layer-profile} with their finite limits at $\scri$.

\subsection{Scalar field}
\label{sec:hyperboloidal-scalar}

Because the conformal wave operator ${\Box-\tfrac16R}$ is conformally covariant in four dimensions and $R[\eta]=0$, the wave equation $\Box_\eta\psi=0$ on Minkowski spacetime is equivalent to 
\begin{align}
    \Box_g\phi=\tfrac16R[g]\,\phi\,.\label{Eq:Hyp3p1ConformalWave}
\end{align}
With $t\to\tau$ and $(\psi,\psi_i,\Psi)\to(\phi,\phi_i,\Phi)$, Eqs.~(\ref{Eq.StaticSystem1})--(\ref{Eq.StaticSystem3}) apply verbatim to the rescaled variables ${\phi_i\equiv\partial_i\phi}$ and ${\Phi\equiv-n^\mu\partial_\mu\phi}$, defined with respect to $g$, with the curvature term of Eq.~(\ref{Eq:Hyp3p1ConformalWave}) and tapered derivative constraint damping as the only additions:
\begin{align}
\partial_\tau \phi&=\beta^i\phi_i -\alpha\Phi\,,\nonumber\\
\partial_\tau\phi_i+ \partial_i(\alpha\Phi-\beta^j\phi_j)&=\gamma_2\,\frac{\Omega^2}{\gamma_{\rho\rho}}\,\sC_i\,,\nonumber\\
\partial_\tau \Phi+\bar\nabla_i(\alpha\phi^i-\beta^i\Phi)&= V\phi\,,\label{Eq:Hyp3p1System}
\end{align}
where ${\sC_i=\partial_i\phi-\phi_i}$, and
\begin{align}
    V=-\frac{\alpha}{\Omega^3}\Box_\eta\Omega
    =-\frac{\Omega\,\big(2\mathcal L\,\partial_\rho\Omega+\rho\,\Omega\,\partial_\rho^2\Omega\big)}{\rho\,\mathcal L^2\sqrt{\gamma_{\rho\rho}}}\,.\label{Eq:Hyp3p1Potential}
\end{align}
The potential $V$ vanishes at the onset, where all derivatives of $\Omega$ vanish, and at $\scri$, where $\Omega=0$. In the layer we taper the derivative constraint damping by ${\Omega^2/\gamma_{\rho\rho}=-c_-}$ and omit the $-\gamma_2\beta^i\sC_i$ term in the $\Phi$ equation. The damping rate then matches $\gamma_2$ continuously at the onset ${\rho=\rho_0}$, preserves the constraint damping evolution ${\partial_\tau\sC_i=-\gamma_2(\Omega^2/\gamma_{\rho\rho})\sC_i}$, and vanishes smoothly at $\scri$ at the same rate as $c_-$ so that the zero-speed constraint eigenvector remains finite there while keeping the $\Phi$ equation in pure flux-divergence form. At the onset $(\phi,\phi_i,\Phi)=(\psi,\psi_i,\Psi)$, so the Cauchy state passes through $\rho=\rho_0$ unchanged.

The energy estimate of Sec.~\ref{sec:sbp}, written in the rescaled variables and extended by the potential,
\begin{align}
    E_s=\frac12\int\Big[\alpha\big(\Phi^2+\gamma^{ij}\phi_i\phi_j\big)-2\Phi\beta^i\phi_i+V\phi^2\Big]\,dV\,,\label{Eq:Hyp3p1Energy}
\end{align}
is exactly conserved up to its boundary flux when $\gamma_2=0$. The scalar and vector of Eq.~(\ref{Eq:CovScalar}) in the rescaled variables are ${\mathcal U\equiv\alpha\Phi-\beta^j\phi_j}$ and ${\mathcal V^i\equiv\alpha\phi^i-\beta^i\Phi}$, and Eqs.~(\ref{Eq:Hyp3p1System}) give
\begin{align}
    \partial_\tau E_s=-\oint_{\scri}\mathcal U\,\hat\rho_i\mathcal V^i\sqrt\gamma\,dS=-\oint_{\scri}(\partial_\tau\phi)^2\,dS\,.\label{Eq:Hyp3p1Flux}
\end{align}
In these variables, $\rho^+\,\partial_\tau\phi$ is the news function and the energy decreases by exactly the radiated power. This energy estimate is only positive definite when $V$ is nonnegative, and that is guaranteed as long as $\rho_0>0$ and $\Delta>0$. The boundary term has a definite sign because $\scri$ is a pure outflow boundary and thus requires no boundary data. The scalar energy $E_s$ is positive in the layer and only semi-definite on $\scri$, as expressing $E_s$ in terms of the characteristic modes reveals it is independent of the incoming characteristic. The SBP energy argument transfers to the semi-discrete grid unchanged. On each block let $E_h$ be Eq.~(\ref{Eq:Hyp3p1Energy}) with the integral replaced by the norm $W=H\sG$, including the Jacobian of the cubed-sphere map. The curvilinear SBP property Eq.~(\ref{Eq.SBP}) then ensures that
\begin{align}
    \frac{dE_h}{d\tau}=-\sum_{\rm blocks}\mathcal U^{\rm T}S_i\mathcal V^i+\text{(SAT terms)}\,.
\end{align}
The SBP energy argument, just like the continuous energy argument, does not bound the incoming characteristic at $\scri$. 

\subsection{Electromagnetic field}
\label{sec:maxwell-layer}

For a Maxwell 4-potential, the hyperboloidal layer admits a choice that the scalar does not, as the four indices in $A_\mu$ can be expressed in any coordinate system. The two possible choices for our setup are the Minkowski coordinate indices $\mu\in(t,x^i)$ and the hyperboloidal coordinate indices $\mu\in(\tau,X^i)$. The Cauchy region evolves the same Minkowski-spacetime 4-potential either way, so the choice only changes the hyperboloidal layer's evolution. We use the Cauchy components and describe them below, while the hyperboloidal component version is presented in Appendix~\ref{app:em-layer-hyperboloidal}.

When expressed in terms of the Cauchy components, all four components of the 4-potential act like scalar fields. The components must then be rescaled to become finite at $\scri$ like Eq.~(\ref{Eq:Hyp3p1Conformal}),
\begin{align}
    \phi_\mu=\Omega^{-1}A_\mu\,,\label{Eq:Hyp3p1InertialRescale}
\end{align}
which results in the evolution system
\begin{align}
\partial_\tau \phi_\mu&=\beta^i\phi_{i\mu} -\alpha\Phi_\mu\,,\nonumber\\
\partial_\tau\phi_{i\mu}+ \partial_i(\alpha\Phi_\mu-\beta^j\phi_{j\mu})&=\gamma_2\,\frac{\Omega^2}{\gamma_{\rho\rho}}\,\sC_{i\mu}\,,\nonumber\\
\partial_\tau \Phi_\mu+\bar\nabla_i(\alpha\phi\indices{^i_\mu}-\beta^i\Phi_\mu)&= V\phi_\mu+\frac{\alpha}{\Omega^3}\,\partial_\mu \sH+\gamma_0\frac{\alpha}{\Omega}\,\xi_\mu\,\sC\,,\label{Eq:Hyp3p1InertialSystem}
\end{align}
with ${\phi_{i\mu}\equiv\partial_i\phi_\mu}$, ${\sC_{i\mu}=\partial_i\phi_\mu-\phi_{i\mu}}$, and ${\sC=\partial^\mu A_\mu-\sH}$ the gauge constraint with respect to $\eta_{\mu\nu}$, which vanishes like $\Omega$ at $\scri$, so we scale damping terms by a minimal exponent of $\Omega$ that keeps them finite. A source $\mathcal Q_\mu$ of the wave equation enters as $\alpha\,\Omega^{-3}\mathcal Q_\mu$ in the rescaled system and only stays finite if ${\mathcal Q_\mu=O(\Omega^3)}$. The gauge term is such a source, so a gauge source function is admissible in this formulation only if ${\partial_\mu\sH=O(\Omega^3)}$, so the gauge must reduce to Lorenz gauge sufficiently quickly. The gauge damping acts along the Killing vector ${\xi^\mu=-\delta\indices{^t_\mu}}$ of the stationary layer geometry, rather than along the hyperboloidal slice normal $n_\mu$, because a Killing vector is divergence-free and avoids a zeroth-order mean-curvature term of indefinite sign in the subsidiary equation for $\sC$, while remaining nonzero at $\scri$(see Appendix~\ref{app:em-layer-hyperboloidal}). The regular form of the gauge constraint and the radiated flux in these variables are given in Appendix~\ref{app:em-layer}.

The Cauchy-component formulation keeps the flat connection source, $\mathcal S_\mu=0$, at the price of the required variable rescaling to keep the fields regular at $\scri$ and $\Omega$-weighted gauge constraint damping. It is the analogue of a dual-foliation construction, which keeps the Cauchy components and changes only the slicing. This is the formulation that we use to perform our EM evolutions.

\section{Convergence of the moving-shell discretization}
\label{sec:convergence}

Before performing physics simulations, we establish the
accuracy of the complete discretization on an exact solution that is well-defined
everywhere, $\scri$ included.  These convergence tests use two excision regions on a circular orbit, each wrapped by a comoving boundary-fitted shell where an exact solution is injected at the physical boundary via an exact BC. The radiation is carried out by the cubed-sphere domain to $\scri$. Every field the scheme
produces can then be compared with the exact one, both in the volume and at $\scri$.

\subsection{Exact orbiting binaries}
\label{sec:charge-dipole-binary}

\begin{figure*}[t]
 \centering
 \includegraphics[width=\textwidth]{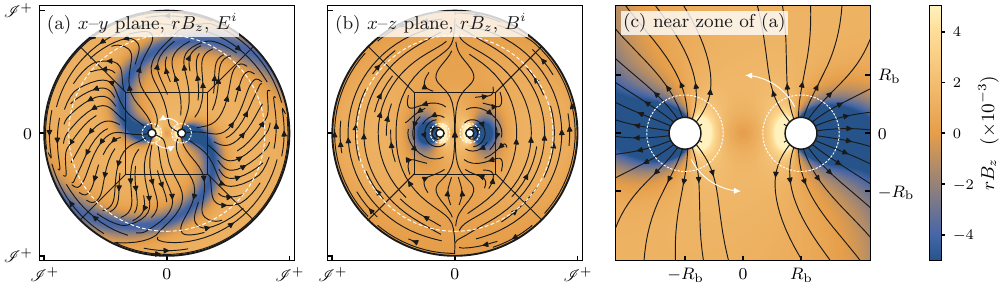}
 \caption{The field solution of the charge and dipole binary one orbit after $\tau=0$ ($q=1$, $m=1$,
 $R_{\rm b}=18.2$, $v=1/2$). Positions are in the compact
 coordinate $X^i=\rho\,n^i$ so that the first two panels reach $\scri$ at the outer radius and the fields are
 scaled by the physical radius $r$ so that they stay finite there.  Color indicates
 $rB_z$ on one linear scale whose limits are
 its largest magnitude outside $\rho=60$ in the orbital plane.  (a)~The orbital
 plane $z=0$ with field lines of $E^i$.  By the reflection symmetry of the
 source, $E^i$ lies in this plane and $B^i$ is normal to it.  (b)~The plane through both excision regions and the orbital axis, with the in-plane projection of $B^i$. (c)~The excision regions again in the orbital plane, zoomed in from the configuration of panel (a).  White dashed circles near the excision regions indicate the onset of the comoving boundary-fitted shells and white arrows show the direction of the orbit.  Black lines mark block and patch seams while dashed white circles in the outer regions mark the onset of the hyperboloidal layer.}
 \label{fig:em-binary-schematic}
\end{figure*}

The scalar test field is the exact solution of two equal scalar charges $q$
on circular worldlines of orbital radius $R_{\rm b}$
and angular frequency $\Omega_{\rm b}$. For a single charge, its worldline is $z^i(t)$ and the solution is the Li\'enard--Wiechert field
\begin{equation}
 \psi= \frac{q}{R\big(1-\hat R_{i}v^i\big)}\Bigg|_{t^{\rm ret}}\,,
 \label{eq:scalar-binary}
\end{equation}
with $R^i=x^i-z^i(t^{\rm ret})$, $R=|R^i|$, $\hat R^i=R^i/R$. The charge's velocity is given by $v^i=\dot z^i$ and every source quantity is evaluated at the retarded time, with a binary of charges being a simple linear superposition opposite each other at distance $2R_{\rm b}$. The retarded time $t^{\rm ret}(t,x^i)$ is given implicitly by
\begin{equation}
 t-t^{\rm ret}=\big|x^i-z^i(t^{\rm ret})\big|\,,\qquad t^{\rm ret}<t\,.
 \label{eq:retarded-time}
\end{equation}
This solution satisfies the flat wave equation everywhere outside the two worldlines and thus everywhere outside the excision regions that excise the singular charges. This solution acts as a scalar analogue of an equal-mass nonspinning BBH.  In the hyperboloidal layer the rescaled field
$\phi=\Omega^{-1}\psi$ and its first derivatives are available from the exact solution up to and including $\scri$ (see App.~\ref{app:exact-scri}).

The EM test field is the exact solution of two equal point
sources on the same orbiting worldlines, each carrying a charge $q$ and a magnetic dipole moment ${m^i=m\,e_z^i}$, normal to the orbital plane in its own rest frame.  This solution acts as the EM analogue of an equal-mass BBH with
equal orbitally aligned spins. A point source with four-velocity ${u^\mu=\gamma(1,v^i)}$, where ${\gamma=(1-v_iv^i)^{-1/2}}$ is the Lorentz factor, and rest-frame dipole
tensor ${M^{\mu\nu}=-\epsilon^{\mu\nu\rho\sigma}u_\rho m_\sigma}$ has the
Lorenz-gauge potential
\begin{equation}
 A^\mu=\frac{q\,u^\mu}{\gamma R\,(1-\hat R_iv^i)}+\partial_\nu\!\left(\frac{M^{\mu\nu}}{\gamma R\,(1-\hat R_iv^i)}\right)\,.
 \label{eq:charge-dipole-potential}
\end{equation}
For motion in the orbital plane, Fermi--Walker transport keeps $m^i$ fixed and the moving dipole carries the electric dipole $p^i=\gamma\,\epsilon^{ijk}v_jm_k$, with
$\epsilon^{ijk}$ the Levi-Civita symbol. 
In the Gaussian units used throughout this manuscript, the charge part of $A^t$ is identical to the scalar field binary solution, Eq.~(\ref{eq:scalar-binary}). The charge term satisfies $\partial_\mu A^\mu=0$ by conservation of charge and
the magnetic dipole term satisfies it by the antisymmetry of $M^{\mu\nu}$, so this field solves
the Maxwell equations with ${\sH=0}$ and the gauge constraint
$\sC$ vanishes identically.  Equal
charges with aligned dipoles have no net electric dipole, so the leading
radiation is quadrupolar at $\scri$.

\subsection{Configuration}
\label{sec:convergence-configuration}

The scalar binary of charges is chosen with equal positive scalar charges $q=1$ in an analogy to equal mass BBHs. Each EM source carries the same electric charge ${q=1}$ and also a magnetic dipole moment ${m=1}$, in an analogy to an equal mass BBH with equal orbitally aligned spins. The BBH analogy rests on the weak-field limit of general relativity, where the Coulomb field of the charge plays the role of the Newtonian potential of the mass, and the magnetic dipole plays the role of the spin \cite{Misner:1973prb}. Far from a body of mass $M$ and angular momentum $J^i$, the metric perturbation has the monopole ${h_{tt}=2M/r}$ and the dipole ${h_{ti}=-2\epsilon_{ijk}J^jx^k/r^3}$. These have the same form as the Coulomb potential $q/r$ and the vector potential ${\epsilon_{ijk}m^jx^k/r^3}$ of the magnetic dipole, so the ratio $m/q$ corresponds to the spin parameter ${a=J/M}$, and our choice ${m/q=1}$ corresponds to ${a=M}$. 

The worldlines of the charges are set to orbit at radius $R_{\rm b}=18.2$ with speed $v=R_{\rm b}\Omega_{\rm b}=0.5$,
so the orbital period is $2\pi/\Omega_{\rm b}\simeq230$. The orbital speed is deliberately chosen to be relativistic so that the convergence tests are a stringent test of the moving boundary methods, rather than being a more realistic Keplerian orbit. The excision regions are spheres of radius ${R_{\rm in}=5}$ as physical boundaries of the domain that excise the singular part of the solution. They orbit inside the central Cartesian block of side length $l=100$, containing $n^3$ grid points with spacing $h=l/(n-1)$. The cubed-sphere domain outside of this central block extends outward to radius $r=3l/2=150$ in the Cauchy coordinates and each outer block also contains $n^3$ points which results in a radial map with the same spacing $h$ throughout.  The hyperboloidal layer has onset $\rho_0=120$ and
$\scri$ is placed at $\rho^+=150$. The inner physical surface of the shell takes the incoming BCs which enforce the exact solution via the incoming characteristics.

The Cartesian cut surface is a sphere of radius $r_{\rm exc}$ inside the shell. The cut surface is held at a fixed physical radius ${r_{\rm exc}\simeq9.28}$ on every resolution, and the shell's outer radius approaches it as the resolution increases,
\begin{equation}
 R_{\rm out}=r_{\rm exc}+4h\,.
 \label{eq:collar-radius}
\end{equation}
The moving body-fitted shell is refined with the Cartesian grid. Its radial and angular spacing is set to ${\sim h/2}$ on $R_{\rm in}$. We present eight refinement resolutions of  ${n=113}$, $125$, $135$, $147$, $157$, $169$, $179$ and $189$, which span a total factor of $1.68$ in $h$.

The constraint damping is concentrated around the excision regions and follows a Gaussian profile in the distance $r_A$ from the center of each excision region $A$, which peaks on the sphere ${r_A=R_{\rm d}}$,
\begin{equation}
 \gamma_2(x^i)=\bar\gamma_2\Big[1+(\Upsilon-1)\sum_A e^{-(r_A-R_{\rm d})^2/\sigma_{\rm d}^2}\Big]\,,
 \label{eq:damping-ring}
\end{equation}
with amplitude multiplier ${\Upsilon=5}$, width ${\sigma_{\rm d}=4}$ and radius ${R_{\rm d}=R_{\rm in}+1.2}$.  This is essentially how constraint damping is handled in BBH simulations with SpEC, where the damping parameters are a far-field floor plus a Gaussian about each black hole \cite{Buchman:2012dw}. The profile falls to the uniform value $\bar\gamma_2$ well before the cubed-sphere faces and the hyperboloidal layer. In these tests we set ${\bar\gamma_2=0.1}$. The EM tests use no gauge damping, ${\gamma_0=0}$, as the gauge constraint is well controlled without it.

We integrate to $\tau=458$, which covers two complete orbital periods.  An error produced in the Cauchy region reaches $\scri$ after $\tau\simeq120$, so
$\scri$ carries Cauchy generated error for most of the simulation time.  The Cartesian grid
is symmetric under quarter turns and thus two orbits contain eight repeating cycles.  Each operator is paired with an RK scheme matching the expected convergence order of $b+1$ with CFL in Eq.~\eqref{eq:cfl}: $D^\pm_{5-2}$ with RK(5,3) at ${\mathrm{CFL}=1.6}$, $D^\pm_{7-3}$ with RK(18,4) at ${\mathrm{CFL}=3.2}$, and $D^\pm_{9-4}$ with RK(20,5) at ${\mathrm{CFL}=2.4}$. The denominator of Eq.~\eqref{eq:cfl} is set by the comoving shells for this particular configuration, where ${\max\sum_a\lambda^{(a)}\simeq6.9}$ because the moving shell's radial spacing is about half of $h$. The initial data are set to the analytical binary solution, except that the derivative variables $\psi_i$ (and $\psi_{i\mu}$) are replaced by the discrete
gradient of the exact field that the right-hand side uses, which ensures the derivative
constraints vanish at $\tau=0$. Throughout the integration, the exact incoming characteristic $U^-$ (or $U^-_\mu$) is injected at the physical boundary $R_{\rm in}$ via the analytical binary solution there.

\subsection{Error measures}
\label{sec:convergence-measures}

To measure the convergence and errors in our numerical scheme, we define several error measures. Let $u_k$ range over the components of the evolved potential, $\phi$ for the scalar tests and the four components of $\phi_\mu$ for the EM tests (which coincide with $\psi$ and $A_\mu$, respectively, in the Cauchy region). Let $u^h_k$ be the numerical solution at grid spacing $h$ and $u_k$ the exact solution evaluated at the same grid points. The relative volume error is the relative discrete $L_2$ norm
\begin{equation}
 \epsilon(\tau)=\left(
 \frac{\sum_k
 \big\|u^h_k(\tau)-u_k(\tau)\big\|_H^2}
 {\sum_k
 \big\|u_k(\tau)\big\|_H^2}\right)^{1/2},
 \label{eq:volume-error}
\end{equation}
where ${\|v\|_H^2=v^{\rm T}Hv}$ is the SBP norm, including the metric determinant on the curvilinear patches, summed over the active points of the relevant parts of the domain. We consider three different measures targeting different parts of the domain. First, $\epsilon_{\rm tot}$ is the error over all grids in the domain, giving an overall sense of the volume error. Next, $\epsilon_{\rm in}$ is the error of just the inner block and the two moving shells, isolating the errors in the moving embedded boundary scheme. Finally, $\epsilon_{\scri}$ is the error on just the outer shell of the domain sitting at $\scri$, comparing the regularized field of the hyperboloidal layer.

For two resolutions $h_1>h_2$, the convergence order of a given error measure $\epsilon$ at time $\tau$ is
\begin{equation}
\hat p(\tau)=\frac{\ln\big(\epsilon_1(\tau)/\epsilon_2(\tau)\big)}{\ln(h_1/h_2)}\,.
 \label{eq:convergence-order}
\end{equation}
As 3D runs are computationally expensive, our range in $n$ is not particularly wide, so we use eight total resolutions to measure the convergence order to reduce numerical scatter. For more than two resolutions, the convergence order is the least-squares slope of $\ln\epsilon$ against $\ln h$ at each $\tau$, which reduces to Eq.~\eqref{eq:convergence-order} for two resolutions. For operators of boundary accuracy order $b$, the expected SBP convergence order is $b+1$. 

\subsection{Scalar binary convergence}
\label{sec:convergence-scalar}

\begin{figure*}[t]
 \centering
 \includegraphics[width=\textwidth]{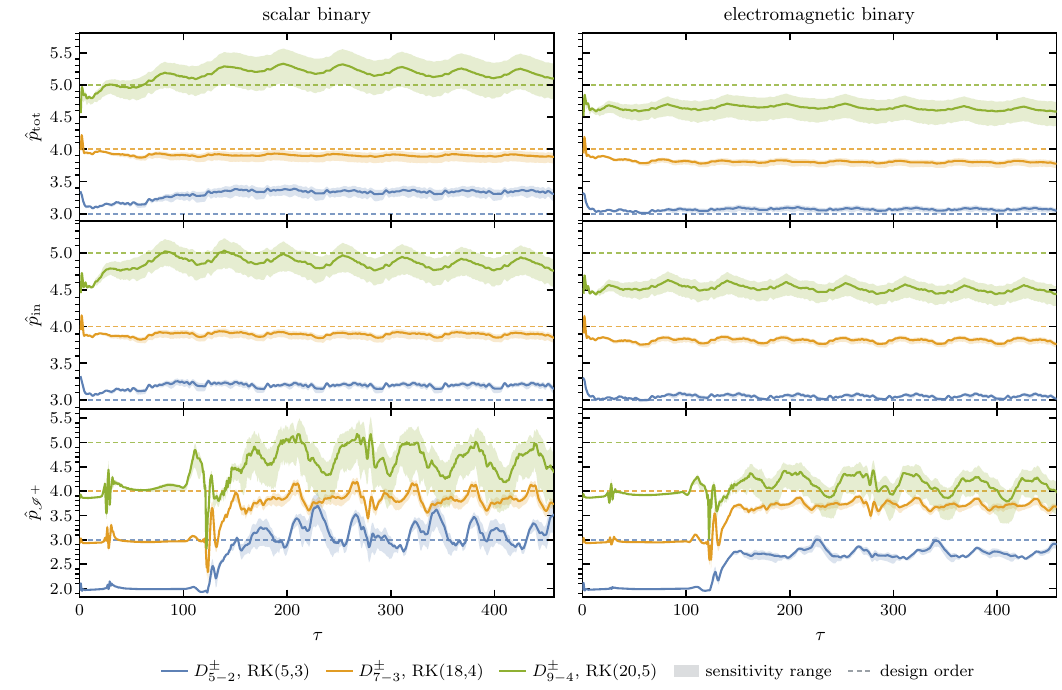}
 \caption{Convergence order against time, the least-squares slope of the corresponding error $\ln\epsilon$ against $\ln h$ over a set of eight resolutions at each $\tau$. The rows give the measured convergence orders $\hat p_{\rm tot}$, $\hat p_{\rm in}$ and $\hat p_{\scri}$, based on the total error, $\epsilon_{\rm tot}$ (top), the error of all grids within just the inner cube, $\epsilon_{\rm in}$ (middle), and the error only at $\scri$, $\epsilon_{\scri}$ (bottom).  Each panel shows the results for the three indicated SBP operator and RK pairs.  The solid curves are the least-squares fits over eight resolutions and the shaded sensitivity range around each curve spans the worst case range that leaves out one resolution in the fit. The dashed lines indicate the expected SBP convergence order of the pair of the same color.}
 \label{fig:convergence-rates}
\end{figure*}

\begin{figure*}[t]
 \centering
 \includegraphics[width=\textwidth]{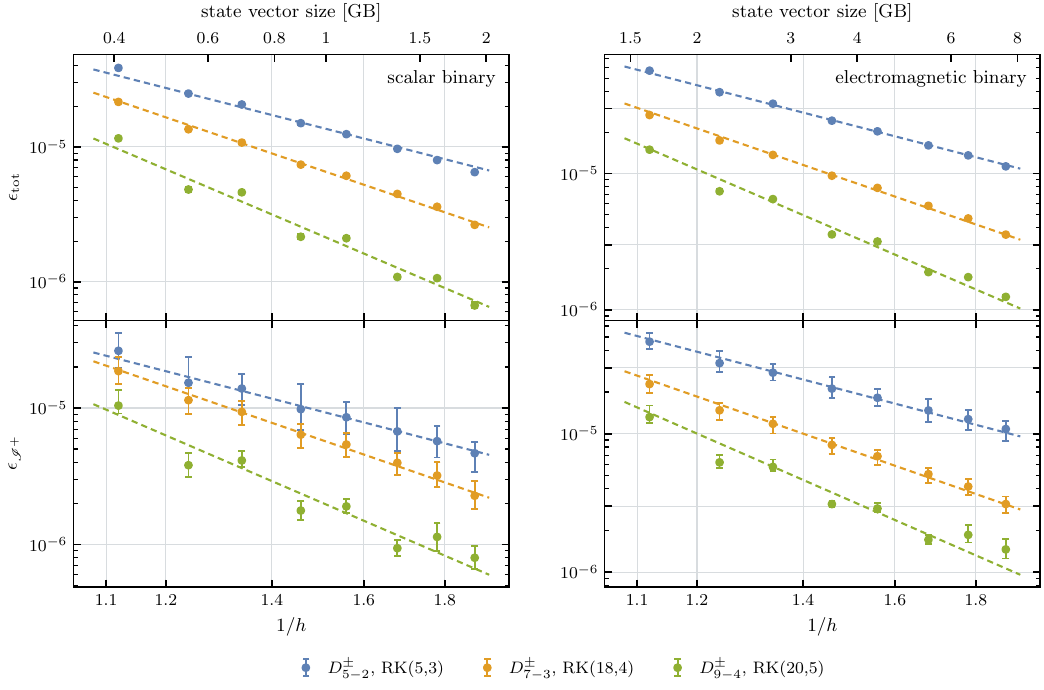}
 \caption{The average of the error over the time span of the last orbit, ${230\lesssim\tau\lesssim460}$ as a function of $1/h$ for each operator indicated on the bottom and the resulting state vector size in memory indicated on the top. The top row shows the total relative error and the bottom row shows the relative error only at $\scri$. The bars span the minimum and maximum of the error over the last orbit, and for $\epsilon_{\rm tot}$ they are mostly smaller than the markers.  Dashed lines have a slope corresponding to the design order of each operator.}
 \label{fig:convergence-loglog}
\end{figure*}

We present the time dependent convergence results for the scalar binary evolutions in the left column of Fig.~\ref{fig:convergence-rates}. Presented there is the least-squares fit to all eight resolutions, together with the sensitivity range, the worst case range of the fits that leave out one resolution. For the $D^\pm_{5-2}$ operator, the convergence orders based on
$\epsilon_{\rm tot}$ and $\epsilon_{\rm in}$ exceed the SBP design order of $3$ for all time.  After ${\tau=150}$, $\hat p_{\rm tot}$ has a median of $3.35$, slightly above the design order. At $\scri$ the convergence order sits at $2$ until ${\tau\simeq120}$.  Up to
that time the $\scri$ surface carries only the error of the initial data, and
$2$ is the order of the boundary closure of the operator $D^\pm_{5-2}$.  Once the error generated at the excision regions arrives at $\scri$, the order rises to the design order of $3$ and
oscillates about it with a median of $3.13$. Fitted to the errors averaged over the last orbit, the least-squares orders over all eight resolutions are $3.34$
for $\epsilon_{\rm tot}$ and $3.14$ for $\epsilon_{\scri}$
(Fig.~\ref{fig:convergence-loglog}).

For the $D^\pm_{7-3}$ operator, the measured convergence orders behave in a similar way. After ${\tau=150}$ the order of $\epsilon_{\rm tot}$ has a median of $3.90$. At $\scri$ the order is about $3$ before the error from the excision regions arrives, and its median afterward is $3.83$. Fitted to the errors averaged over the last orbit, the least-squares convergence orders are $3.90$ for $\epsilon_{\rm tot}$ and $3.85$ for $\epsilon_{\scri}$.

For the $D^\pm_{9-4}$ operator, after ${\tau=150}$ the order of $\epsilon_{\rm tot}$ has a median of $5.21$ and that of $\epsilon_{\rm in}$ a median of $4.87$. At $\scri$ the order is about $4$ before the error from the excision regions arrives, and its median afterward is $4.71$. Fitted to the errors averaged over the last orbit, the least-squares orders over all eight resolutions are $5.19$ for $\epsilon_{\rm tot}$ and $4.67$ for $\epsilon_{\scri}$.

\subsection{Charge and dipole binary}
\label{sec:convergence-em}

We present the time dependent convergence results for the EM binary evolutions in the right column of Fig.~\ref{fig:convergence-rates}. For the $D^\pm_{5-2}$ operator, the convergence orders of
$\epsilon_{\rm tot}$ and $\epsilon_{\rm in}$ settle within the first $10$
units of $\tau$ and then stay flat for both orbits, with medians of $3.07$
and $3.05$ after ${\tau=150}$.  At $\scri$
the order is again $2$ until the error generated at the excision regions
arrives at ${\tau\simeq120}$, and then stays close to $2.7$. Fitted to the errors averaged over the last orbit, the least-squares convergence orders are $3.07$ for
$\epsilon_{\rm tot}$ and $2.74$ for $\epsilon_{\scri}$.

For the $D^\pm_{7-3}$ operator, the convergence orders of $\epsilon_{\rm tot}$ and $\epsilon_{\rm in}$ also settle within the first
$10$ units of $\tau$ and stay flat for both orbits, with medians of $3.80$ and $3.82$ after ${\tau=150}$. At $\scri$
the order is about $3$, until the error generated at the excision regions
arrives, and its median afterward is $3.72$. Fitted to the errors averaged over the last orbit, the least-squares
orders are $3.80$ for $\epsilon_{\rm tot}$ and $3.72$ for $\epsilon_{\scri}$.

For the $D^\pm_{9-4}$ operator, the convergence orders of $\epsilon_{\rm tot}$ and $\epsilon_{\rm in}$ settle just as quickly, with
medians of $4.64$ and $4.51$ after ${\tau=150}$. At $\scri$ the order is close to the boundary order of $4$ before the error from the excision regions
arrives, and afterward it rises slightly, oscillating with the orbital phase between about $3.8$ and $4.4$ around
a median of $4.19$. Fitted to the errors averaged over the last orbit, the least-squares orders are $4.63$ for
$\epsilon_{\rm tot}$ and $4.13$ for $\epsilon_{\scri}$. 

For $D^\pm_{5-2}$ the EM order of $\epsilon_{\rm tot}$ reaches the design convergence order, but for $D^\pm_{7-3}$ and $D^\pm_{9-4}$ it falls short, while the scalar orders on the same grids nearly reach or exceed
the design order. The scalar and EM tests share exactly the same numerical methods except for the evolution equations and BCs, however the reference solution differs in the field near the excision regions, since each EM body also carries a magnetic dipole. The magnetic dipole field
falls off one power of $r$ faster than the Coulomb field of the charge, so it varies more steeply near the embedded
surface. The EB-SBP excision surface at ${r_{\rm exc}\simeq9.28}$ lies deep in the near zone of these sources, where the
field varies on the length scale $r_{\rm exc}$ itself rather than on the scale of the wavelength of the radiation, making the error of the cut closures not yet in its asymptotic regime, and the measured orders lie below $b+1$. 

\subsection{Computational cost}
\label{sec:cost}

\begin{figure*}[t]
 \centering
 \includegraphics[width=\textwidth]{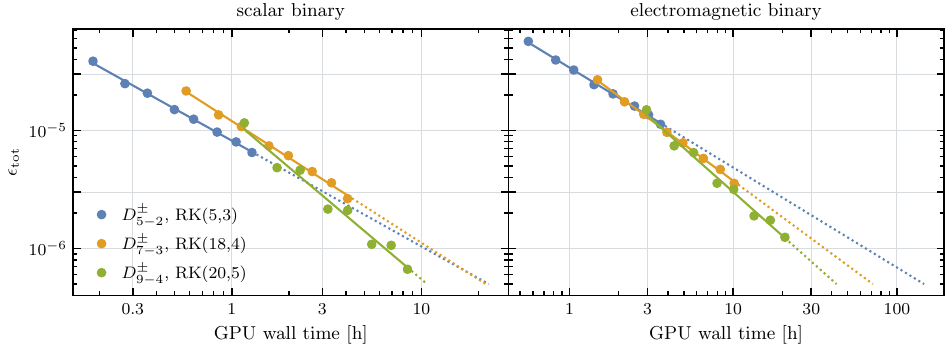}
 \caption{Computational time comparison of the three operator and RK pairs. The total relative error $\epsilon_{\rm tot}$ averaged over the last orbit is shown against the graphics processing unit (GPU) wall time of the total evolution on one Nvidia 80GB A100.  Solid lines are least-squares fits and dotted lines extend these fits down to ${\epsilon_{\rm tot}=5\times10^{-7}}$.}
 \label{fig:cost}
\end{figure*}

The total computational cost of a simulation is related to the total memory required to hold all of the relevant quantities needed to perform the evolution as well as the wall clock time it takes for the evolution to complete. 

As the memory cost of a simulation is a fixed multiple of the size of one state vector, we measure the memory cost by the size of one state vector on the whole grid. For the scalar field this is five 64-bit floating point numbers per grid point and for the EM field it is four times as large. Since the memory cost is related only to $h$, the top axis of Fig.~\ref{fig:convergence-loglog} indicates this cost while the bottom axis indicates $1/h$. Thus, for a fixed available memory, one always favors the higher order operators as a lower error can be achieved.

We also compare the operators by the GPU wall time for the total evolution to complete on one Nvidia 80GB A100 GPU. Fig.~\ref{fig:cost} shows $\epsilon_{\rm tot}$ averaged over the last orbit against the GPU wall time. The wall time grows as $n^4$, so an operator that converges at order $\hat p$ follows a line of slope $-\hat p/4$ in Fig.~\ref{fig:cost}. For scalar waves at a total error tolerance target of about $\epsilon_{\rm tot}=10^{-5}$, all three operators need about one hour of GPU time for the scalar binary evolution. To reach the lower error tolerance of ${\epsilon_{\rm tot}=5\times 10^{-7}}$ however, higher order operators become the faster option, with $D^\pm_{9-4}$ needing about $10$ hours, roughly half of the time that the extended fits give for $D^\pm_{5-2}$ and $D^\pm_{7-3}$. The EM binary is more computationally expensive as its state vector is four times larger. At an error tolerance of ${\epsilon_{\rm tot}\simeq10^{-5}}$, all three operators need about $4$ hours of GPU time to complete. At a lower tolerance of ${\epsilon_{\rm tot}=5 \times10^{-7}}$, the extended fits show $D^\pm_{9-4}$ requires $43$ hours, $D^\pm_{7-3}$ requires $71$ hours, and $D^\pm_{5-2}$ requires $146$ hours. At such low error tolerances, the higher-order operators are the cheaper choice in terms of memory as well as in GPU wall time.

\section{Scattering by orbiting absorbers: Problem formulation}
\label{sec:continuum}

This section aims to measure the superradiance of waves interacting with an absorbing binary.
It defines the bodies and their BCs, the symmetry that organizes the scattered
spectrum, the incident waves, and the diagnostics that turn one pair of evolutions into the
binary's complete frequency response.

\subsection{Absorbing bodies}
\label{sec:absorbing-bodies}

The physical boundaries of the excision regions are modeled as absorbing bodies, in contrast with
the exact solution imposed there in the convergence study. Each surface absorbs every wave that reaches it via the resulting flux as measured by a chosen set of observers moving with the body. This is imposed through the characteristic basis of Sec.~\ref{sec:bcs}, where the choice of the timelike vector $\xi^\mu$ defines the observers $u^\mu$ of Eq.~(\ref{Eq:WT-u}).  The vector field $\xi^\mu$ is the velocity field of the
body material, which is tangent to the worldtube, so the null vectors $\ell^\mu$ and $k^\mu$ of Eq.~(\ref{Eq:WT-null}) are the
directions of a wave entering and leaving the body in its own rest frame.

To separate the effects of the orbit and of the spin, we consider four different motions of observers and bodies. The bodies either orbit or
stay at rest at their initial positions, ${z^i_A=\pm R_{\rm b}\,e^i_x}$, and the observers either spin about the center of the body at the orbital rate or do not.  The four
velocity fields, each tangent to the body surfaces, are
\begin{align}
 \xi^\mu_{\rm co}\,\partial_\mu&=\partial_t+\Omega_{\rm b}\,\partial_\phi\,,
 \label{eq:xi-corotating}\\
 \xi^\mu_{\rm orb}\,\partial_\mu&=\partial_t+\dot z^i_A\,\partial_i\,,
 \label{eq:xi-nonspinning}\\
 \xi^\mu_{\rm sp}\,\partial_\mu&=\partial_t+\Omega_{\rm b}\,\partial_{\phi_A}\,,
 \label{eq:xi-spinning}\\
 \xi^\mu_{\rm st}\,\partial_\mu&=\partial_t\,,
 \label{eq:xi-static}
\end{align}
where $\phi_A$ is the azimuth about the center of body $A$.  The corotating
field $\xi^\mu_{\rm co}$ moves each body around the orbit and spins it once
per orbit about the center of the body, making the binary tidally locked and helically symmetric.  The field $\xi^\mu_{\rm co}$ is the
helical Killing vector of the binary, and is timelike
only inside the light cylinder, ${|\Omega_{\rm b}|(R_{\rm b}+R_{\rm in})<1}$.
The nonspinning field $\xi^\mu_{\rm orb}$ carries each body with the velocity
of its center and no spin.  It differs between the bodies, is not a Killing
vector, and is timelike for any subluminal orbit.  The static spinning field
$\xi^\mu_{\rm sp}$ keeps each body in place and spins it at the same orbital
rate.  The static field $\xi^\mu_{\rm st}$ has the same bodies without any motion, acting as a control. Since each moving absorber is defined as a coordinate sphere ${|x^i-z_A^i(t)|=R_{\rm in}}$ in the inertial lab frame, a body moving at relativistic orbital speed is Lorentz-elongated along its direction of motion in its instantaneous rest frame and therefore has a larger proper surface area than the static spheres. For the corotating binary, the local surface speed reaches ${|\Omega_{\rm b}|(R_{\rm b}+R_{\rm in})}$ at the outer edge of each sphere. This relativistic proper-geometry difference enters comparisons between the moving and static configurations.

For the scalar field, the absorbing surface is the ${\kappa=0}$ member of
Eq.~(\ref{Eq:Static-BCa}),
\begin{equation}
 U^{-\rm BC}=\ell^\mu\partial_\mu\psi=0\,.
 \label{eq:absorbing-scalar}
\end{equation}
The scalar flux for the given observer class is then
\begin{equation}
 r^\mu T_{\mu\nu}\xi^\nu=-\frac{|\xi|}{2}\big(U^+\big)^2\leq0
 \label{eq:absorbing-scalar-flux}
\end{equation}
at every point of the surface. Since $r^\mu$ points into the body, the flux each observer measures on the surface is locally directed into the body.

For the EM field, the absorbing surface is the ${\kappa=0}$
member of Eq.~(\ref{Eq:EM-Reflection}), together with the constraint-preserving
BC of Eq.~(\ref{Eq:ConstraintBC}) with ${\sC^{\rm BC}=0}$ and the gauge
BC of Eq.~(\ref{Eq:GaugeBC}) with ${\kappa_g=0}$,
\begin{align}
 k^\mu U^{-\rm BC}_\mu&=\sigma^{\mu\nu}U^\perp_{\mu\nu}-\ell^\mu U^+_\mu-\Gamma^\mu A_\mu-\sH\,,\\
 \ell^\mu U^{-\rm BC}_\mu&=0\,,\\
  \sigma\indices{_\mu^\nu}U^{-\rm BC}_\nu&=\ell^\nu U^\perp_{\mu\nu}\,,
 \label{eq:absorbing-em}
\end{align}
which fix all four components of $U^-_\mu$.  The last condition is ${W^-_\mu=0}$, the tangential combination
${\sigma\indices{_\mu^\nu}E_\nu-\varepsilon\indices{_\mu^\nu}B_\nu}$ measured by the body's observers vanishes. The EM flux for a given observer class is then
\begin{equation}
 r^\mu T_{\mu\nu}\xi^\nu=-\frac{|\xi|}{16\pi}\,
 W^{+\mu}W^+_\mu\leq0\,,
 \label{eq:absorbing-em-flux}
\end{equation}
at every point of the surface, so each observer again measures a flux directed into the body. This absorbing BC is invariant under the duality rotation
${E_\mu\to B_\mu}$, ${B_\mu\to-E_\mu}$, which maps $W^\pm_\mu$ to
$\mp\varepsilon\indices{_\mu^\nu}W^\pm_\nu$ and therefore scatters incident waves of electric and magnetic parity identically. 

These classes of scalar and EM absorbing BCs and the resulting flux hold for any choice of
$\xi^\mu$, but they integrate to a conservation law only when $\xi^\mu$ is a Killing
vector.  For the corotating bodies, ${J^\mu=T^{\mu\nu}(\xi_{{\rm co}})_\nu}$ is
conserved, and its conserved helical charge ${H=E-\Omega_{\rm b}J_z}$ can only decrease
through the absorbing bodies.  For the nonspinning bodies there
is no such charge, and the energy and angular momentum the field exchanges with
them can still be measured as the fluxes of
$T^{\mu\nu}(\partial_t)_\nu$ and $T^{\mu\nu}(\partial_\phi)_\nu$ through
the boundary surfaces, but neither the sign nor the frequency at which it may change sign is fixed in advance.  For the static spinning bodies, the vector field $\xi^\mu_{\rm sp}$ on both worldtubes does not form a Killing vector, and thus no single charge is
bounded. As they are two instances of a single rotating absorber, they
may still superradiate \cite{Zeldovich:1972}, and since their configuration does not depend on time, they conserve frequency.  For the static bodies ${\xi^\mu_{\rm st}=(\partial_t)^\mu}$ is a Killing vector of the background spacetime with no angular momentum of any kind, so the energy of the field can only decrease at every frequency.

\subsection{Configurations of the binary}
\label{sec:helical}

The relevant description of a wave is given by a sum over its components ${\exp(-i\omega t+im\phi)}$, where $\phi$ is the azimuthal angle
about the orbital axis.  The integer $m$ counts how many times a given mode
repeats around that axis, and $\omega$ is the angular frequency.  At fixed
$t$ the wave crests lie at ${m\phi-\omega t=}$~const, so a mode is periodic about
the axis with angular velocity ${\omega/m}$.  For a real field, the pairs
$(\omega,m)$ and $(-\omega,-m)$ describe the same physical wave mode.
 
A frame that rotates with the binary has angle
${\phi_{\rm rot}=\phi-\Omega_{\rm b}t}$.  In that frame the bodies are at
rest and a scattered wave must have the same frequency as the wave that produced it.  Seen in the rotating frame, the component ${\exp(-i\omega t+im\phi)}$ has helical frequency
\begin{equation}
 \sigma=\omega-m\Omega_{\rm b}\,,
 \label{eq:helical-frequency}
\end{equation}
thus $\sigma$ is conserved by the scattering. Since the orbital configuration is unchanged under rotation through $\pi$ about the orbital axis, the scattered $m'$ must
have the same parity as the incident $m$.  Thus, an incident component
$(\omega,m)$ can only produce outgoing components $(\omega',m')$ with
\begin{equation}
 \omega'-m'\Omega_{\rm b}=\omega-m\Omega_{\rm b},
 \quad m'-m=2k,\quad k\in\mathbb Z.
 \label{eq:sideband-rule}
\end{equation}
As a result, for a given $\omega$ the possible outgoing waves form a set of frequency bands, ${\omega'=\omega+2k\Omega_{\rm b}}$ with ${m'=m+2k}$. The unchanged band ${k=0}$ has the same incident frequency and azimuthal
number, and we call the lines ${k\neq0}$ sidebands. The relation Eq.~\eqref{eq:sideband-rule} comes only from the symmetry and the linearity of the problem and it holds for absorbing and reflecting bodies alike. 

A Killing symmetry implies a conserved quantity via Noether's theorem. For
the helical symmetry this quantity is the helical charge
${H=E-\Omega_{\rm b}J_z}$. Then, for an absorbing BC on corotating bodies, the bodies can only
remove helical charge from the incident field.
Because each value of $\sigma$ scatters independently, the statement holds
separately for each $\sigma$, and since the outgoing wave mode
$(\omega',m')$ carries angular momentum and energy in the ratio
${J_z/E=m'/\omega'}$, we have
\begin{equation}
 \frac{H}{E}=1-\frac{m'\Omega_{\rm b}}{\omega'}=\frac{\sigma}{\omega'}\,.
\end{equation}
If $e_{\rm in}$ is the incident energy at frequency
${\omega=\sigma+m\Omega_{\rm b}}$, and $e_{m'}$ is the energy radiated in
each band ${\omega'=\sigma+m'\Omega_{\rm b}}$, the
outgoing helical charge cannot exceed the
incoming one:
\begin{equation}
 \sigma\sum_{m'}\frac{e_{m'}}{\omega'}\leq\sigma\,\frac{e_{\rm in}}{\omega}\,.
 \label{eq:helical-class-balance}
\end{equation}
Suppose that the bodies scattered all the energy back into the
incident band, ${\omega'=\omega}$, as an axisymmetric rotating absorber does.
Then Eq.~\eqref{eq:helical-class-balance} reads
${\sigma e_{\rm out}\leq\sigma e_{\rm in}}$. For ${\sigma>0}$,
the outgoing energy can only be smaller than the incoming one and the outgoing wave
loses energy. For ${\sigma<0}$, the inequality reverses and the
outgoing energy can only be larger. This is the classic superradiance result, waves in the superradiant band 
\begin{equation}
 0<\omega<m\Omega_{\rm b}\,,
 \label{eq:superradiant-band}
\end{equation}
gain energy sourced from the rotation of the bodies \cite{Zeldovich:1972}. In reality, a binary does not scatter only into the band ${\omega'=\omega}$, making the superradiant threshold a measured value. Rewriting Eq.~\eqref{eq:helical-class-balance} with ${e_{\rm tot}=\sum_{m'}e_{m'}}$ for an ${m=1}$ incident wave gives
\begin{equation}
 \frac{\sigma}{\omega}\!\left[(e_{\rm tot}-e_{\rm in})-\sum_{m'\neq 1}\!\left(1-\frac{\omega}{\omega'}\right)e_{m'}\right]\leq 0\,.
 \label{eq:helical-sideband-bound}
\end{equation}
For incident frequencies below $2\Omega_{\rm b}$, every weight ${1-\omega/\omega'}$ in the sideband sum is positive. The allowed sidebands are ${m'=1+2k}$ with ${k\neq0}$. Those with ${k\geq1}$ lie above the incident frequency, and those with ${k\leq-1}$ lie at negative frequency, so the ratio $\omega/\omega'$ is either between zero and one or negative. The sideband sum is therefore a nonnegative, weighted measure of the energy scattered out of the incident band. Below the binary frequency, where $\sigma$ is negative, Eq.~\eqref{eq:helical-sideband-bound} requires the net energy gain ${e_{\rm tot}-e_{\rm in}}$ to be at least this weighted sideband energy. The binary therefore amplifies the corotating wave (${Z_{\rm co}\geq0}$) at every frequency between zero and $\Omega_{\rm b}$. Above the binary frequency, where $\sigma$ is positive, the inequality reverses and only limits the net gain to the weighted sideband energy. Sideband scattering therefore permits a positive energy gain above $\Omega_{\rm b}$, and the corotating threshold $\omega_{\rm th}$ can only lie at or above $\Omega_{\rm b}$.

By choosing $\xi^\mu_{\rm orb}$, the bodies orbit without spin and their velocity
field is not a symmetry direction of the problem.
The absorption at each point of their surfaces, in their own frame, then
implies no conserved charge for the energy and angular momentum
that they exchange with the field. An effective field theory (EFT) treatment of a slowly
moving and nonspinning binary predicts that a
massless $(\ell,m)=(1,1)$ wave has the frequency dependence
\begin{equation}
 Z_{\rm EFT}^{(1,1)}\propto\omega^3(\Omega_{\rm b}-\omega)\,,
 \label{eq:eft-dipole-shape}
\end{equation}
with superradiant threshold ${\omega=\Omega_{\rm b}}$ at leading order \cite{Wong:2019binary}. The corotating bodies differ from the nonspinning bodies only in the velocity field that enters their BCs, $\xi^\mu_{\rm co}$ instead of $\xi^\mu_{\rm orb}$, so the difference between the two is only related to the spin.

The two non-orbiting configurations remove the contribution of the orbit and isolate the effect to spin alone. Since the nonspinning static binary does not depend on time, there exists a conservation law for the energy itself and
the flux law of Eq.~\eqref{eq:absorbing-scalar-flux} with
${\xi^\mu_{\rm st}=(\partial_t)^\mu}$ states that the bodies can only remove energy, and the numerical results must show energy loss at every frequency. This makes the static configuration the control for the three spinning and/or orbiting configurations.

\subsection{Incident waves}
\label{sec:incident}

In order to properly measure the superradiant threshold, the incident wave on the binary must contain frequencies from well below $\Omega_{\rm b}$ to about
$2\Omega_{\rm b}$. The required envelope size for the incident pulse is then too large to be placed on the grid as initial data. The hyperboloidal slicing also prevents the pulse from being injected via BCs. Instead, the incident pulse is not numerically evolved at all and instead injected via a scattering formulation.  The scalar and EM wave systems are linear, so the total field is the sum of the known incident part and the
unknown scattered part,
\begin{equation}
 \psi=\psi^{\rm inc}+\psi^{\rm s}\,.
 \label{eq:scattered-split}
\end{equation}
The incident part is an exact solution of the free wave equation, written in closed form and finite everywhere including the
origin.  It is evaluated from its exact formula wherever it is needed and is
never stored on the grid, so it does not need to fit in the computational domain.  The scattering formulation numerically evolves only the scattered part which satisfies the same wave system as the total field by linearity. The only place where $\psi^{\rm inc}$ couples to $\psi^{\rm s}$ is in the BC on the bodies. Far from the bodies the scattered field is purely outgoing, and it reaches $\scri$ through the hyperboloidal layer like any other radiation.

For the scalar incident wave, a spherically symmetric wave finite at the origin has the form
\begin{equation}
 \psi^{\rm inc}=\frac{1}{r}\big[F(v)-F(u)\big]\,,
 \label{eq:spherical-wave}
\end{equation}
with advanced and retarded times ${v=t+r}$ and ${u=t-r}$ respectively.  Its derivative
along Cartesian directions gives the corresponding dipole wave,
\begin{align}
 \psi^{\rm inc}_{11}&=\operatorname{Re}\!\big[Y_{11}(\theta,\phi)\,R_1(t,r)\big],
 \nonumber\\
 R_1&=\frac{F'(u)+F'(v)}{r}+\frac{F(u)-F(v)}{r^2}\,,
 \label{eq:regular-dipole}
\end{align}
where primes denote derivatives with respect to the argument and $Y_{11}$ is the $(\ell,m)=(1,1)$ spherical harmonic. The incoming part passes the binary, interacts, and leaves as the outgoing part. The energy that the incident wave carries is given by
\begin{equation}
 E_{\rm in}=\frac12\int|F''(v)|^2\,\dd v\,.
 \label{eq:incident-energy-dipole}
\end{equation}
In terms of the Fourier transform, 
the energy per unit frequency is proportional to
${\omega^4|\tilde F(\omega)|^2=\omega^2|\tilde{F'}(\omega)|^2}$.

Every BC considered in this work is linear, setting the incoming
characteristic part of the total state $U^-$ as a linear function of outgoing and tangential modes and spacetime,
${U^{-\rm BC}= f(U^+,U^\perp_\mu,x^\mu)}$.  Since the BC involves the total field, the incident terms can be moved to the right-hand
side, resulting in a BC for the scattered field alone,
\begin{equation}
 U^{-\rm BC}_{\rm s}=\ell^\mu\partial_\mu\psi^{\rm s}=f[(U^+_{\rm s}),(U^\perp_{\rm s})_\mu,x^\mu]-\ell^\mu\partial_\mu\psi^{\rm inc}\,,
 \label{eq:scattered-bc}
\end{equation}
where all terms involving $\psi^{\rm inc}$ simply act as known functions of spacetime. For the class of absorbing scalar BCs, setting ${\kappa=0}$ on the total field requires
\begin{equation}
 U_{\rm s}^{-\rm BC}=-\ell^\mu\partial_\mu\psi^{\rm inc}\,.
 \label{eq:scattered-absorbing-scalar}
\end{equation}
This is the same type of BC that the
convergence tests impose on the inner surfaces from the exact binary
solution in the previous section.

The EM incident waves are built from a Hertz potential with the same kind of incident profile. An EM dipole comes in two parities, an electric and a magnetic type.  With the complex polarization vector
${p^i=(e_x^i+i\,e_y^i)/\sqrt2}$, the 4-potentials of the two parities take the form 
\begin{align}
 (A^t_{E},A^i_{E})&=\big(-p^j\partial_j\psi^{\rm inc},\,p^i\partial_t\psi^{\rm inc}\big)\,,\nonumber\\(A^t_{B},A^i_{B})&=\big(0,\,\epsilon^{ijk}p_{k}\,\partial_j\psi^{\rm inc}\big)\,,
 \label{eq:hertz-dipoles}
\end{align}
where $\psi^{\rm inc}$ is the same spherically symmetric solution of Eq.~\eqref{eq:spherical-wave}, allowing for an arbitrary linear combination of electric or magnetic field based incident dipoles. Both potentials satisfy the Lorenz condition
${\partial_\mu A^\mu=0}$, so with the gauge source ${\sH=0}$ they solve
the evolved EM system.

The absorbing BC of Eq.~\eqref{eq:absorbing-em} has three parts, and each takes the form of Eq.~\eqref{eq:scattered-bc}. The physical part of the BC is an analog of the absorbing scalar BC:
\begin{align}
 (W^-_{\rm s})_\mu=-(W^-_{\rm inc})_{\mu}
\end{align}
on the scattered field. The constraint-preserving part enforces $\sC_{\rm s}^{\rm BC}=0$ because the incident potential already satisfies the gauge constraint. The gauge part is chosen with $\kappa_g=0$ on the total field,
\begin{align}
 \ell^\mu (U^-_{\rm s})_\mu=-\ell^\mu (U^-_{\rm inc})_\mu\,,
\end{align}
making the gauge degrees of freedom on the total field also ``absorbing''.

The incident radiation profile is chosen as a dipole pulse with an envelope covering $F'(v)$, as this is the radiative part of an incoming dipole. Its envelope is a polynomial pulse of finite duration with an optional carrier frequency $\omega_0$,
\begin{equation}
 F'(v)=\frac{A}{\sigma_0^{2q}}\big[\sigma_0^2-(v-v_0)^2\big]^q e^{-i\omega_0(v-v_0)}\,,
 \label{eq:polynomial-pulse}
\end{equation}
where $v_0$ is the pulse center and $\sigma_0$ is the width. It is defined for ${|v-v_0|<\sigma_0}$ and set to zero otherwise, with ${F(v)=\int_{-\infty}^vF'\,dv}$.  This profile has ${q-1}$ continuous derivatives, and since the
evolution scheme requires derivatives up to $F'''$, the choice ${q=10}$ keeps the pulse
smooth enough that the incident data never limit the fifth-order
accuracy of $D^\pm_{9-4}$. The Fourier transform of
Eq.~\eqref{eq:polynomial-pulse} is
\begin{align}
 \tilde{F'}(\omega)&=A\sigma_0\sqrt\pi\,q!\left(\frac{2}{(\omega-\omega_0)\sigma_0}\right)^{q+1/2}\nonumber\\
 &\quad\times J_{q+1/2}\big[(\omega-\omega_0)\sigma_0\big]\,e^{i\omega v_0}\,.
 \label{eq:polynomial-pulse-spectrum}
\end{align}
The total duration of the pulse $2\sigma_0$ then sets the spectral width. For a pulse with no carrier frequency (${\omega_0=0}$), the incident profile $F'(v)$ is real, and its Fourier transform is symmetric in $\omega$.  A real pulse can be sent in with two different orientations with an additional phase $\varphi_0$ in
${\operatorname{Re}[e^{i\varphi_0}Y_{11}R_1]}$. The choice ${\varphi_0=0}$ gives a dipole oriented along the $x$ axis and ${\varphi_0=\pi/2}$ a dipole oriented along the
$y$ axis.

\subsection{Diagnostics}
\label{sec:diagnostics}

Far from a source, a radiating field falls off as $1/r$, and for a scalar field
${r\psi|_{\scri}}$ is the waveform that a distant observer
would measure.  For the EM field the waveform is the part of
${rA_\mu|_\scri}$ tangent to the sphere. Splitting those two components via the
complex null vector ${m^\mu=(\hat\theta^\mu+i\hat\phi^\mu)/\sqrt2}$ gives the spherical harmonics of spin weights $\pm1$ \cite{Newman:1966ub}.  Both
scalar and EM fields are thus described by the outgoing radiation fields $\mathcal F_s$ of spin weight $s$,
\begin{equation}
 \begin{aligned}
  \mathcal F_0&=r\psi|_\scri\,,\\
  \mathcal F_{+1}&=\frac{r\,m^\mu A_\mu}{\sqrt{4\pi}}\Big|_\scri\,,\quad
  \mathcal F_{-1}=\frac{r\,(m^\mu)^*A_\mu}{\sqrt{4\pi}}\Big|_\scri\,,
 \end{aligned}
 \label{eq:radiation-fields}
\end{equation}
as the scalar field
has ${s=0}$ only and the EM field ${s=\pm1}$ only.  The time
derivative ${\mathcal N_s=\partial_\tau\mathcal F_s}$ is the news function, and the
total energy flux through $\scri$ is 
\begin{align}
  \partial_\tau E_\scri\equiv\sum_s\oint|\mathcal N_s|^2\,\dd\Omega\,,
\end{align}
and $\partial_\tau E^{\rm s}_\scri$ is that of the scattered field alone.  For
the EM field, this results in the Poynting flux.  The hyperboloidal layer allows for
the evaluation of both $\mathcal F_s$ and $\mathcal N_s$ directly on $\scri$
from the evolved variables.  We split each $\mathcal F_s$ into angular modes
with the spin-weighted spherical harmonics ${}_sY_{\ell m}$
\cite{Goldberg:1966uu},
\begin{equation}
 \mathcal F_{s\ell m}=\int\big({}_sY_{\ell m}\big)^*\mathcal F_s\,\dd\Omega\,,
 \qquad \ell\geq|s|\,,
 \label{eq:scri-modes-main}
\end{equation}
and into frequencies with the Fourier transform
${\tilde{\mathcal F}_{s\ell m}(\omega)=\int e^{i\omega\tau}\mathcal F_{s\ell m}\,\dd\tau}$.
The radiated energy and angular momentum can then be expressed in terms of sums over modes and
integrals over frequency,
\begin{align}
 E_{\scri}&=\frac1{2\pi}\sum_{s\ell m}\int\omega^2|\tilde{\mathcal F}_{s\ell m}|^2\,\dd\omega\,,\\
 J_{\scri}&=\frac1{2\pi}\sum_{s\ell m}\int m\,\omega\,|\tilde{\mathcal F}_{s\ell m}|^2\,\dd\omega\,.
 \label{eq:scri-spectral-fluxes}
\end{align}
The sum over $s$ has the single term ${s=0}$ for the scalar field and the two
terms ${s=\pm1}$ for the EM field. 

The total radiation field is constructed as
${\mathcal F=\mathcal F^{\,\rm s}+\mathcal F^{\,\rm inc}}$, where
${\mathcal F^{\,\rm inc}=\operatorname{Re}[Y_{11}F'(u)]}$ is the radiation from the incident mode that reaches $\scri$ for the scalar field. For the EM field, $\mathcal F^{\,\rm inc}_{\pm1}$ are the spin-weighted projections. For either parity they contain only ${\ell=1}$ modes with ${|m|=1}$. The
incident wave reaches $\scri$ unchanged, so it carries out exactly the energy it brought in ($E_{\rm in}$). The difference in energy measured at $\scri$ is the radiated energy of the total field minus $E_{\rm in}$.  Expanding
${|\mathcal F^{\,\rm s}+\mathcal F^{\,\rm inc}|^2}$ gives
\begin{equation}
 \Delta E_\scri=\frac1{2\pi}\sum_{s \ell m}\int\omega^2\Big(
 2\operatorname{Re}\big[\big(\tilde{\mathcal F}^{\,\rm inc}_{s \ell m}\big)^*
 \tilde{\mathcal F}^{\,\rm s}_{s \ell m}\big]
 +\big|\tilde{\mathcal F}^{\,\rm s}_{s \ell m}\big|^2\Big)\dd\omega\,.
 \label{eq:scattered-gain}
\end{equation}
Since all incident factors are exact, the only numerical error in this formula comes from the scattered field. 

A superradiance measurement aims to demonstrate that although interacting bodies may be absorbing on their surfaces with respect to a choice of observers, part of the angular momentum of the bodies stimulates the production of waves in the superradiance band. A positive frequency corresponds to waves that rotate with the bodies, while negative frequencies counter-rotate, so the superradiance band is purely positive and under some threshold. A real evolved field cannot distinguish between positive and negative frequencies, as the Fourier transform of a real field is symmetric in frequency. Thus, to distinguish the sign of the frequency, we study the evolution of a complex incident field. Since the equations are real and linear, the response to a complex wave can be assembled from two real evolutions.  Let
${\psi_{\,\mathbb C}^{\rm inc}=Y_{11}R_1}$ be the complex incident wave.  The real incident
wave ${\operatorname{Re}[e^{i\varphi_0}\psi_{\,\mathbb C}^{\rm inc}]}$ produces the real
scattered field ${\operatorname{Re}[e^{i\varphi_0}\psi_{\,\mathbb C}^{\rm s}]}$, where
$\psi_{\,\mathbb C}^{\rm s}$ is the scattered field in response to $\psi_{\,\mathbb C}^{\rm inc}$ alone.
The evolution with initial data at phases ${\varphi_0=(0,\pi/2)}$ can be assembled into a single complex scattered solution:
\begin{equation}
 \psi_{\,\mathbb C}^{\rm s}=\psi^{\rm s}_{\varphi=0}-i\,\psi^{\rm s}_{\varphi=\pi/2}\,.
 \label{eq:complex-response}
\end{equation}
For $\omega_0=0$, the resulting initial complex pulse of the two evolutions contains $x$- and $y$-oriented dipoles. The complex incident wave has the single azimuthal number ${m=1}$ at every frequency, positive and negative, so the ambiguity caused by the symmetric frequencies of a real pulse no longer arises. Each outgoing mode
$(\omega',m')$ of the complex response comes from exactly one incident
frequency, ${\omega=\omega'-(m'-1)\Omega_{\rm b}}$.  With the complex total
radiation field ${\mathcal F^{\,\mathbb C}=r(\psi_{\,\mathbb C}^{\rm inc}+\psi_{\,\mathbb C}^{\rm s})}|_\scri$ , and the complex total incident radiation field ${\mathcal F^{\,\mathbb C,\rm inc}=Y_{11}F'(u)}$ for the scalar field (and its ${s=\pm1}$ projections for the EM field), the frequency response is given by the scattered energy relative to the incident energy:
\begin{equation}
 Z(\omega)=\frac{\sum_{s\ell'm'}(\omega')^2\big|\tilde{\mathcal F}^{\,\mathbb C}_{s\ell'm'}(\omega')\big|^2}
 {\sum_s\,\omega^2\big|\tilde{\mathcal F}^{\,\mathbb C,\rm inc}_{s11}(\omega)\big|^2}-1\,,
 \label{eq:response}
\end{equation}
where $\omega'=\omega+(m'-1)\Omega_{\rm b}$, and the sums over $s$ run over the relevant spin weight values. A positive $Z(\omega)$ is thus a relative gain in energy and a negative $Z(\omega)$ a relative loss at a given frequency.

A change in energy can also be measured
where it is produced, on the absorbing bodies themselves.  The energy that the bodies give to the field is the flux of the field's energy current through their surfaces
integrated over time,
\begin{equation}
 W_E=\sum_A\int\dd t\oint_{\partial\sB_A(t)}\frac{r^\mu T_{\mu\nu}(\partial_t)^\nu}{\sqrt{1+(n^\nu r_\nu)^2}}\,\dd S\,,
 \label{eq:surface-work}
\end{equation}
and is positive when the bodies feed energy into the field. The surface integral is approximated with the SBP quadrature of each moving shell's inner surface. The corresponding flux of angular momentum  measured on the body surfaces is $W_J$.  For the corotating bodies, we must have ${W_E-\Omega_{\rm b}W_J\leq0}$ due to helical symmetry.  The energy due to the incident wave ($W^{\rm inc}_E$) is the energy flux of a free wave inside each
body, so $W^{\rm inc}_E$ vanishes once the pulse has passed. 

The net energy change of the whole pulse, measured at $\scri$ and on the bodies themselves, is
\begin{equation}
 \bar Z_\scri=\frac{\Delta E_\scri}{E_{\rm in}}\,,\quad
 \bar Z_{\rm bodies}=\frac{W_E-W^{\rm inc}_E}{E_{\rm in}}\,.
 \label{eq:gain-measures}
\end{equation}
Averaged over the two orientations of the incident dipole, $\bar Z_\scri$ is the mean of $Z(\omega)$ weighted by the incident spectrum, while $\bar Z_{\rm bodies}$ is the average injected from the bodies. Energy conservation relates these two measures, so they can be related to residual energy in the computational domain. Let $E_\Sigma$ be the energy of the total field on the last time slice of the simulation and $E^{\rm inc}_\Sigma$ that of the
incident wave alone on the same slice. We can then write
${\delta E_\Sigma=E_\Sigma-E^{\rm inc}_\Sigma}$ for the energy that the
scattering leaves on the grid at the final time and write
\begin{equation}
 \bar Z_\scri=\bar Z_{\rm bodies}-\frac{\delta E_\Sigma}{E_{\rm in}}
 +\frac{\mathcal R_E}{E_{\rm in}}\,.
 \label{eq:gain-closure}
\end{equation}
Here, $\mathcal R_E$ is the residual of
the discrete energy balance, which vanishes in the continuum. The two energy change measures $\bar Z_\scri$ and
$\bar Z_{\rm bodies}$ are computed from different data, so their agreement is an
independent check of the measured energy change.

Numerically, these diagnostics are approximated on the discrete grid. The news function is projected onto spin weighted spherical harmonics with ${\ell\leq\ell_{\max}=8}$ using the SBP quadrature of the outer cubed-sphere patches on the $\scri$ surface. Each mode is transformed by direct summation, ${\tilde{\mathcal F}_{s\ell m}(\omega)\simeq\Delta\tau\sum_j e^{i\omega\tau_j}\mathcal F_{s\ell m}(\tau_j)}$ sampled at ${\Delta\tau\approx1}$. The simulation is run long enough such that the scattered field has largely left the domain. Time integrals required for $W_E$ use fourth-order composite interpolatory quadrature on the uniform time samples.

\begin{figure}[t]
  \centering
  \includegraphics[width=\columnwidth]{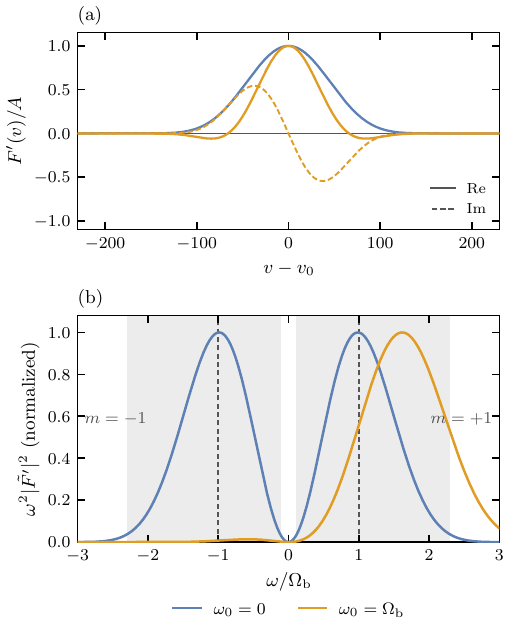}
  \caption{The incident pulse profiles with and without a carrier frequency.
  (a) The polynomial envelope profile $F'(v)$. When there is a nonzero carrier frequency ${\omega_0}$, the profile has real and imaginary parts. 
  (b) The energy spectra in frequency space ${\omega^2|\tilde{F'}(\omega)|^2}$, each normalized to its maximum.
  Positive frequencies are the component that
  rotates with the binary (${m=+1}$) and negative frequencies the component
  that rotates against it (${m=-1}$).  The carrier-free pulse
  is symmetric in frequency and peaks at ${|\omega|\simeq\Omega_{\rm b}}$.  The carrier pulse (${\omega_0=\Omega_{\rm b}}$) mainly contributes to 
  higher frequencies.}
  \label{fig:incident-spectra}
\end{figure}

\begin{figure*}[t]
  \centering
  \includegraphics[width=\textwidth]{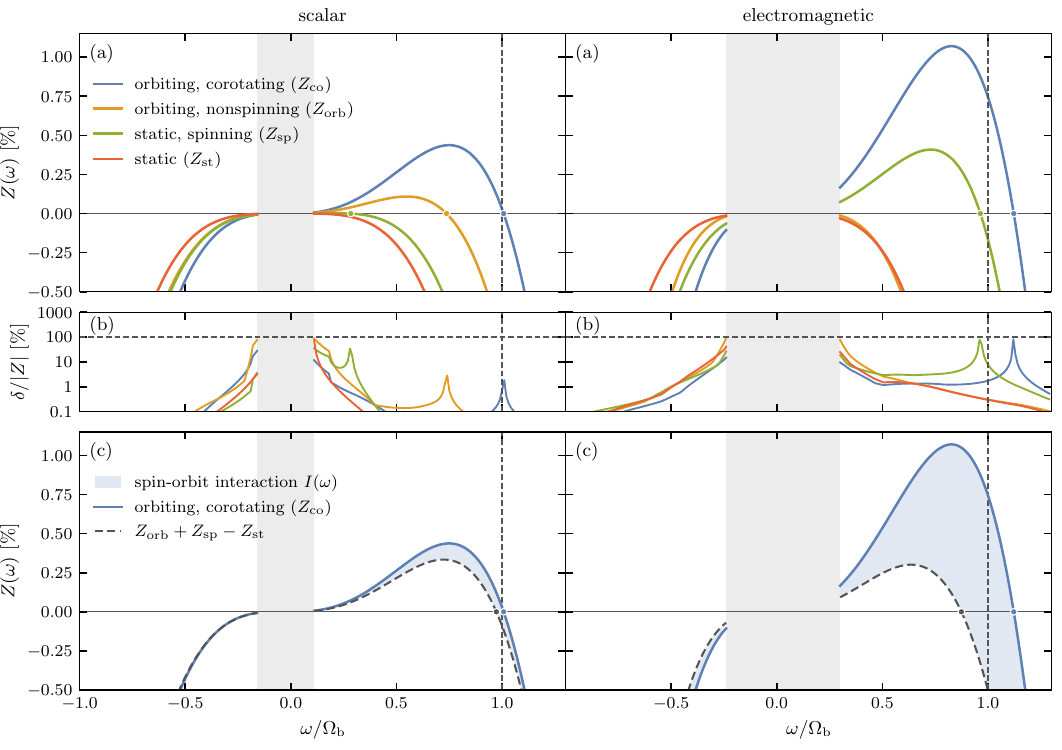}
  \caption{(a) The frequency response $Z(\omega)$ of the absorbing binary for the scalar field (left) and the EM field (right), for the corotating ($Z_{\rm co}$),
  nonspinning orbiting ($Z_{\rm orb}$), static spinning ($Z_{\rm sp}$), and static ($Z_{\rm st}$) configurations.  Positive $\omega$ is a wave rotating with the binary and negative $\omega$ a wave rotating against it. While the scalar case is sensitive to both the orbit and the spin of the bodies, the EM dipole shows net gain only when spin is present, strongly enhanced by the spin--orbit interaction. (b) The relative error $\delta/|Z|$ of each curve in panel (a) in percent of $|Z|$, where $\delta$ is the total measured error. (c) The interaction of orbit and spin.  The solid curve is $Z_{\rm co}$ and the dashed curve is the additive
  response ${Z_{\rm orb}+Z_{\rm sp}-Z_{\rm st}}$, which is the expected response if orbit and spin acted independently and the shaded gap between them indicates the spin-orbit interaction $I(\omega)$.  The grey bands are where the
  response of the nonspinning orbiting bodies does not exceed its error bar.}
  \label{fig:response}
\end{figure*}

\section{Scattering by orbiting absorbers: Results}
\label{sec:results}

\subsection{Setup}
\begin{table*}[t]
  \caption{Summary of the scattering simulation results.
  Each row indicates results at the indicated configuration.  $\bar Z_\scri$ is the net energy change of the pulse at $\scri$ averaged over the $x$- and $y$-oriented incident dipoles, and $\mathcal R_E/E_{\rm in}$ is the residual
  of the energy, which is always small and
  negative and indicates a numerical loss of energy. The superradiant threshold is the frequency at which $Z(\omega)$ changes sign for
  ${\omega>0}$, and the peak gain is the largest $Z(\omega)$ measured.  Static bodies have no gain band as they are guaranteed to always lose energy. } 
  \label{tab:scattering-summary}
  \begin{ruledtabular}
  \begin{tabular}{llcccc}
    Field & Configuration & $\bar Z_\scri$ [\%]
      & $\mathcal R_E/E_{\rm in}$ [\%] & Threshold $\omega/\Omega_{\rm b}$
      & Peak gain [\%] at $\omega/\Omega_{\rm b}$ \\
    \hline
    Scalar & orbiting, corotating & $-4.9230$ & $-1.0\times10^{-4}$ & $1.007$ & $0.437$ at $0.75$ \\
    Scalar & orbiting, nonspinning & $-4.7466$ & $-1.0\times10^{-4}$ & $0.737$ & $0.109$ at $0.55$ \\
    Scalar & static, spinning & $-5.8026$ & $-5.1\times10^{-5}$ & $0.284$ & $0.0025$ at $0.21$ \\
    Scalar & static & $-5.8000$ & $-5.2\times10^{-5}$ & --- & --- \\
    Scalar & orbiting, nonspinning, ${\omega_0=\Omega_{\rm b}}$ & $-12.0817$ & $-1.6\times10^{-4}$ & $0.737$ & $0.109$ at $0.55$ \\
    EM, electric & orbiting, corotating & $-9.7139$ & $-2.3\times10^{-3}$ & $1.122$ & $1.071$ at $0.83$ \\
    EM, electric & orbiting, nonspinning & $-11.2018$ & $-2.6\times10^{-3}$ & --- & --- \\
    EM, magnetic & orbiting, nonspinning & $-11.1999$ & $-1.5\times10^{-3}$ & --- & --- \\
    EM, electric & static, spinning & $-7.5231$ & $-1.7\times10^{-3}$ & $0.964$ & $0.409$ at $0.73$ \\
    EM, electric & static & $-8.4249$ & $-1.8\times10^{-3}$ & --- & --- \\
  \end{tabular}
  \end{ruledtabular}
\end{table*}

\begin{figure*}[t]
  \centering
  \includegraphics[width=\textwidth]{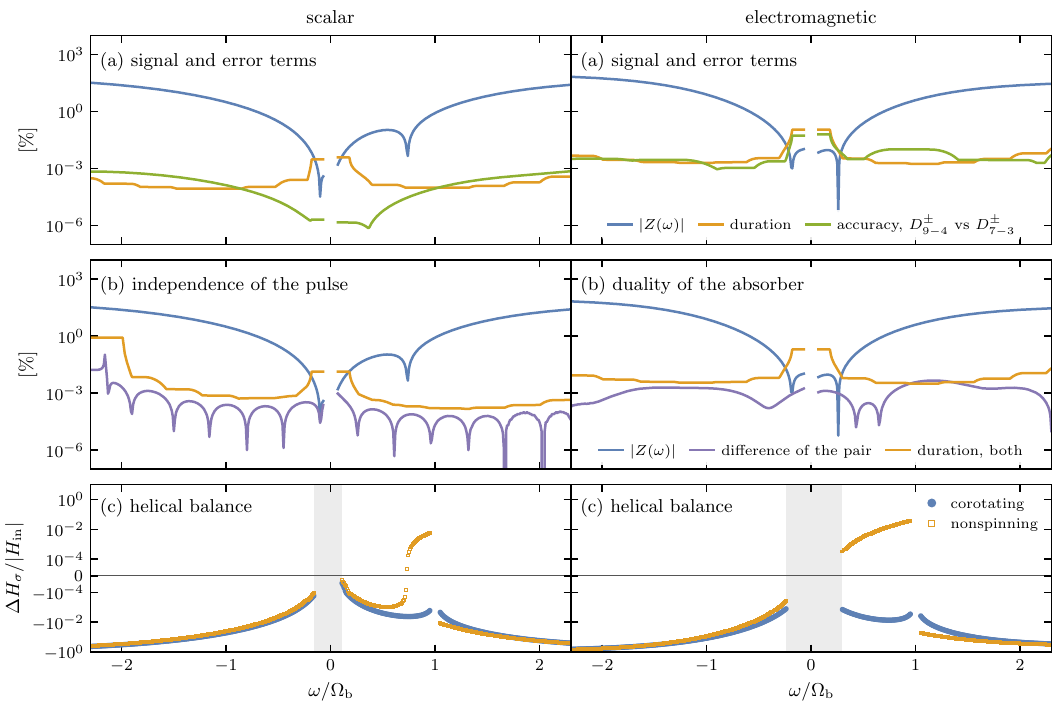}
  \caption{Accuracy of the measured frequency response for the scalar (left) and
  EM (right) fields.  (a) $|Z(\omega)|$ against the two dominant terms of its
  error bar, the finite duration term and the accuracy term. (b) A consistency check of each
  field, which must vanish within the error tolerance.  For the
  scalar field it is the difference between
  $Z(\omega)$ measured from incident pulses of differing carrier frequencies
  (${\omega_0=0}$ and ${\omega_0=\Omega_{\rm b}}$). For the EM field it is the difference between the electric- and
  magnetic-parity responses of the ${\kappa=0}$ absorber, which must vanish due to duality symmetry. (c) The helical
  balance of Eq.~\eqref{eq:helical-class-balance} per helical class, the
  change in helical charge normalized by the incident helical charge of the
  class, which must be negative at every frequency for the corotating bodies. Points are omitted  inside the grey bands, where the frequency response does
  not exceed its error bar.}
  \label{fig:accuracy}
\end{figure*}

All scattering simulations use the same Cartesian block, cubed-sphere domain and hyperboloidal layer as the convergence study, but with larger bodies on a wider orbit to optimize the expected superradiance signal reached at $\scri$. We use ${R_{\rm b}=21}$, ${v=1/2}$,
${\Omega_{\rm b}=1/42}$, and a body radius of ${R_{\rm in}=11}$, chosen to optimize the radiated power at $\scri$ in the presence of numerical geometry constraints.  Every configuration is done as a pair of simulations and combined into a complex solution for a complete measurement of the frequency response. The most accurate methods demonstrated in the convergence section are used, the $D^\pm_{9-4}$ spatial operators with $\mathrm{RK}(20,5)$ for time stepping at ${\mathrm{CFL}=2.4}$ on a common grid using ${n=131}$ points. We use $17$ radial and $20$ angular nodes per block for each moving boundary-fitted shell, with Cartesian cut radius ${r_{\rm exc}=R_{\rm in}+3.43h\simeq13.64}$ and outer shell radius ${R_{\rm out}=r_{\rm exc}+4h\simeq16.72}$ at ${n=131}$. The damping profile of Eq.~\eqref{eq:damping-ring} has parameters set as in the convergence study. The EM simulations are set with no gauge-constraint damping ${\gamma_0=0}$, as the gauge constraint tends to be well controlled without it. 

For the incident pulse, we use ${\sigma_0=200}$ and ${q=10}$. The pulse center ${v_0=231}$ is chosen so that at ${\tau=0}$, the leading edge of the incoming pulse has not yet reached the bodies. The chosen incident pulse profiles are shown in Fig.~\ref{fig:incident-spectra} along with their spectra.  Of the resulting incident energy, $22.7\%$ lies in the band ${0<\omega<\Omega_{\rm b}}$, $26.0\%$ in ${\Omega_{\rm b}<\omega<2\Omega_{\rm b}}$, and the spectral density peaks at ${|\omega|\simeq\Omega_{\rm b}}$.  Where the incident energy is tiny, small errors in the outgoing energy make the frequency response unreliable, so our results are only given where they are significant relative to the measured errors.

A separate scalar pulse, this time with nonzero carrier frequency
${\omega_0=\Omega_{\rm b}}$, shifts the incident energy to higher
frequencies. It has instead $11.7\%$ of its energy lying below $\Omega_{\rm b}$, $61\%$ in ${\Omega_{\rm b}<\omega<2\Omega_{\rm b}}$, and $0.77\%$ at negative frequency.
The frequency response of the bodies should not depend on which
pulse carried that frequency in, and a result to the contrary would expose an error in the method. We show the agreement of the measured frequency response to this incident pulse as a check on the numerical methods.

The duration of a scattering simulation is set by the
duration of the pulse and by the time the scattered wave needs to reach
$\scri$.  The outgoing half of the incident
wave has left the bodies by ${\tau\simeq460}$, the scattered wave it produces
has reached $\scri$ by ${\tau\simeq580}$, and the simulations end at ${\tau=750}$,
which also lets the slower late radiation of the EM field reach $\scri$.
Any radiation that reaches $\scri$ after the simulation ends is
missed, which results in a duration error and we measure it from the decay of the radiation reaching $\scri$ over $\tau$.

\subsection{Scalar frequency response}
\label{sec:scalar-response}
\begin{figure*}[t]
  \centering
  \includegraphics[width=\textwidth]{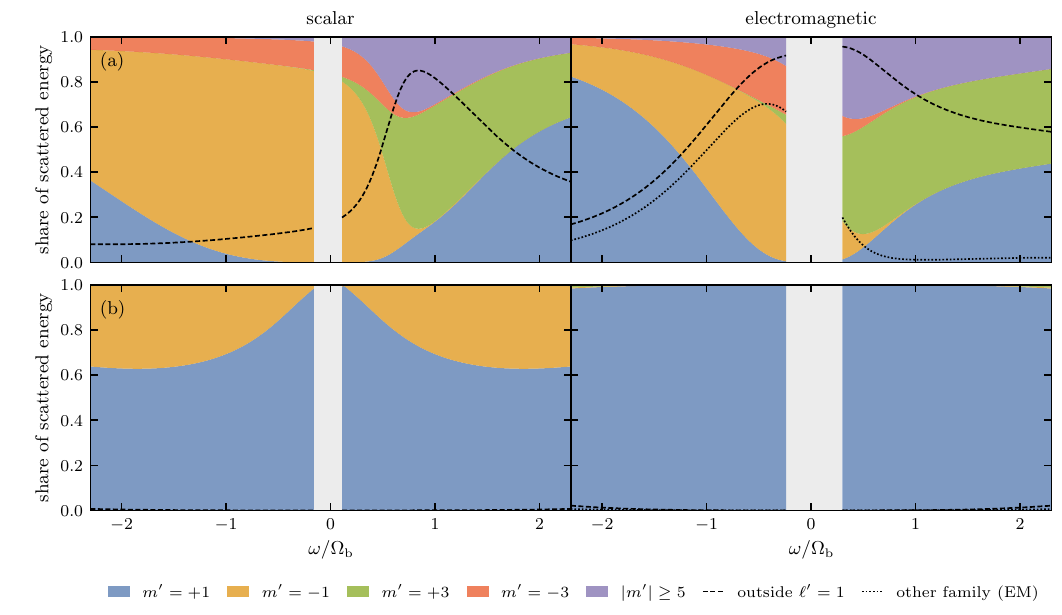}
  \caption{Fractions of the total scattered energy per azimuthal mode number $m'$ as a
  function of the frequency, for the scalar (left) and EM (right)
  field.  (a) The orbiting nonspinning bodies, whose motion moves energy into
  the sidebands ${m'\neq m}$.  (b) The static bodies, which conserve frequency
  and mix $m'$ only through their shape.  The dashed curve is the share
  outside ${\ell'=1}$, and for the EM field the dotted curve is
  the share radiated in the family (electric or magnetic) other than the
  incident one.  The grey bands are where the response of the nonspinning
  bodies does not exceed its error bar.}
  \label{fig:sidebands}
\end{figure*}

We consider four types of simulations differing only in the motion of the absorbers. The first is that of corotating orbiting bodies, the rigid rotation of two absorbing spheres.  They must satisfy
Eq.~\eqref{eq:helical-class-balance} in every helical class as this configuration is helically symmetric and admits an exact conservation law due to the helical Killing vector. The second is that of nonspinning orbiting
bodies, which gives the response of the orbit alone. The third is that of non-orbiting spinning bodies, which gives the response of the spin alone. Finally, a set of completely static bodies is a control that must absorb at every frequency due to an exact energy conservation law from the static Killing vector $\partial_t$. The carrier pulse is evolved on the orbiting nonspinning bodies to demonstrate agreement of the measured
frequency response to a different incident spectrum.  The left column of Fig.~\ref{fig:response}(a)
shows the four measured scalar frequency responses and the error as a function of frequency and
Table~\ref{tab:scattering-summary} collects the net energy changes, thresholds, and peak gains of every evolution.

The nonspinning orbiting bodies amplify corotating waves under a threshold of
${0.737\,\Omega_{\rm b}}$ and absorb at every other resolved frequency. Across the gain band the nonspinning bodies' response is close to
the EFT motivated frequency dependence of Eq.~\eqref{eq:eft-dipole-shape} with the
threshold free. A fit of a model ${Z(\omega)=a\,\omega^3(\omega_{\rm th}-\omega)}$ gives
${\omega_{\rm th}=0.734\,\Omega_{\rm b}}$ and deviates from the measured
response by at most $3\%$ of the peak gain. The measured threshold lies below the leading-order EFT value $\Omega_{\rm b}$ because the simulated binary (${R_{\rm in}/R_{\rm b}=11/21\simeq0.52}$, ${v=1/2}$) is outside the nonrelativistic point-particle limit. On a finite translating sphere, points on the outer hemisphere (${r>R_{\rm b}}$, where the incident dipole field ${\psi^{\rm inc}\propto r}$ is larger) move with a lower effective angular velocity ${\Omega_{\rm eff}=v/r<\Omega_{\rm b}}$ than the orbital center, reducing the flux-weighted threshold.

The corotating bodies amplify across all resolved positive frequencies up to
${\omega=1.007\,\Omega_{\rm b}}$, with a
peak of ${Z=0.437\%}$ at ${\omega=0.75\,\Omega_{\rm b}}$.  As required by Eq.~\eqref{eq:helical-sideband-bound}, sideband scattering keeps the corotating threshold above $\Omega_{\rm b}$.  The same fit to the EFT model ${Z(\omega)=a\,\omega^3(\omega_{\rm th}-\omega)}$ gives
${\omega_{\rm th}=1.005\,\Omega_{\rm b}}$, within $2\%$ of the peak gain. The helical balance of Eq.~\eqref{eq:helical-class-balance} holds in every helical class
where it is significant, demonstrated in Fig.~\ref{fig:accuracy}(c). The nonspinning orbiting bodies in contrast gain helical charge for ${0.73\Omega_{\rm b}\lesssim\omega\lesssim0.95\Omega_{\rm b}}$,
the frequencies between their threshold and the edge of the superradiance band.

The static bodies absorb at every resolved frequency, and $Z(\omega)$ and
$Z(-\omega)$ agree to ${(1\times10^{-5})\%}$.  They absorb more than either
orbiting pair with ${\bar Z_\scri=-5.800\%}$. The absorption depends on the
orientation of the incident dipole, as the dipole oriented along the line of the bodies
loses $9.4\%$ of its energy and the one orthogonal to it only $2.2\%$.  The carrier
pulse, whose spectrum is centered on ${\omega=\Omega_{\rm b}}$ rather than
${\omega=0}$, gives the same $Z(\omega)$ as the carrier-free pulse wherever the measurement is
significant compared to the simulation errors, agreeing to a tolerance of at most
${(2.2\times10^{-4})\%}$, thus obtaining the same threshold and peak gain.
The total absorption, ${\bar Z_\scri=-12.08\%}$, differs from that of the carrier-free
pulse only because it weights the frequencies differently.

The static spinning bodies are absorbing nearly everywhere.  They gain only
weakly, by at most $0.0025\%$ at ${0.21\,\Omega_{\rm b}}$, in the band
${0.12\Omega_{\rm b}\lesssim\omega\lesssim0.28\Omega_{\rm b}}$, just above the unresolved
band.  The spin does make $Z(\omega)$ nonsymmetric in $\omega$ as corotating
waves are absorbed less than by the static bodies.  Over the whole pulse the total absorption is nearly the same as the static case,
${\bar Z_\scri=-5.803\%}$ against $-5.800\%$ for the static bodies, with the
same dependence on the orientation of the dipole.

With the four simulation types considered here, we can estimate the interaction of spin and orbit to the frequency response. Let $Z_{\rm co}$, $Z_{\rm orb}$, $Z_{\rm sp}$, and $Z_{\rm st}$ be the measured frequency responses of the corotating, nonspinning orbiting, static spinning, and static bodies. We can then separate the contributions into the part due to the orbit,
${Z_{\rm orb}-Z_{\rm st}}$, the part due to the spin, ${Z_{\rm sp}-Z_{\rm st}}$,
and the interaction between the two,
\begin{equation}
 I(\omega)=Z_{\rm co}-Z_{\rm orb}-Z_{\rm sp}+Z_{\rm st}\,.
 \label{eq:orbit-spin-interaction}
\end{equation}
For scalar waves, orbital motion is needed to cancel the static monopole absorption and produce net superradiance on its own, but the spin shift relative to the static baseline is also substantial. At the corotating peak (${\omega=0.75\,\Omega_{\rm b}}$, ${Z_{\rm co}=+0.437\%}$), the static response is ${Z_{\rm st}=-0.960\%}$, the orbital shift ${Z_{\rm orb}-Z_{\rm st}=+0.941\%}$ nearly cancels it (leaving ${Z_{\rm orb}=-0.019\%}$), the spin shift ${Z_{\rm sp}-Z_{\rm st}=+0.350\%}$ supplies most of the net gain above $Z_{\rm orb}$, and the interaction term contributes ${I=+0.106\%}$. The interaction term is positive on the corotating side,
up to $+0.13\%$ at ${0.92\,\Omega_{\rm b}}$ and $+0.12\%$ at ${\omega=\Omega_{\rm b}}$, so the
effects of orbit and spin do not simply add linearly, as shown in Fig.~\ref{fig:response}(c).

\subsection{Electromagnetic frequency response}
\label{sec:em-response}

\begin{figure*}[t]
  \centering
  \includegraphics[width=\textwidth]{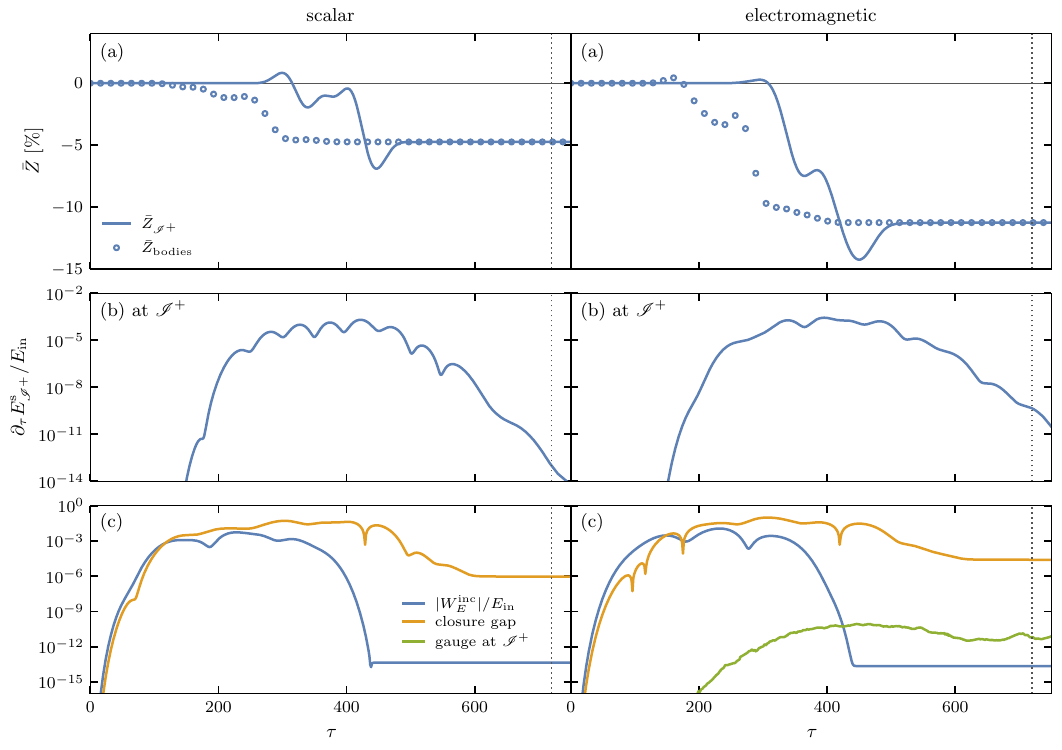}
  \caption{Energy accounting against time for the scalar (left) and EM (right) scattering on the orbiting, nonspinning absorbers for the $x$-orientation incident dipole.
  Dotted vertical lines mark the times that are used to bound the duration error term, ${\tau=720}$ and ${\tau=750}$.
  (a) The net energy change accumulated up to $\tau$, measured at $\scri$, $\bar Z_\scri$
  (curve), and on the bodies, $\bar Z_{\rm bodies}$ (open dots).
  (b) The energy flux of the scattered wave at $\scri$  ($\partial_\tau E^{\rm s}_\scri$) relative to $E_{\rm in}$.  Its decay before the
  simulation ends shows how much radiation is missed by the finite duration, which contributes to the finite duration error. (c) Various numerical quantities that indicate the health of the numerical approximation. The
  incident wave's relative surface work is $|W^{\rm inc}_E|/E_{\rm in}$, which must vanish once the pulse has passed. The closure gap is ${\bar Z_\scri-\bar Z_{\rm bodies}}$, which includes the scattered energy still in flight and equals the numerical residual $\mathcal R_E/E_{\rm in}$ once the pulse has passed. For the EM field, the gauge constraint at $\scri$, which vanishes when the field obeys the
  Lorenz gauge condition.}
  \label{fig:closure}
\end{figure*}

The EM simulations repeat the four motions of the scalar absorbers with an
electric-parity dipole (Eq.~\eqref{eq:hertz-dipoles}) as the incident EM waves. Shown in 
the right column of Fig.~\ref{fig:response}(a) is the measured EM frequency response, allowing for 
direct comparison of the scalar and EM frequency response curves.  The duality invariance of
the ${\kappa=0}$ absorber, Sec.~\ref{sec:absorbing-bodies}, requires the
magnetic parity to give the same $Z(\omega)$, and a magnetic-parity incident pulse on the
nonspinning orbiting bodies gives an agreement that acts as an independent check on the numerical methods (Fig.~\ref{fig:accuracy}(b), right).

In contrast to the scalar case, the nonspinning orbiting bodies absorb at every resolved frequency and in fact absorb slightly more than the static control across the gain band (${Z_{\rm orb}-Z_{\rm st}<0}$, e.g., ${-0.24\%}$ at ${0.83\,\Omega_{\rm b}}$; see also Table~\ref{tab:scattering-summary}). The corotating bodies amplify at every resolved positive frequency above the unresolved low-frequency band (${\omega\lesssim0.29\,\Omega_{\rm b}}$) up to ${\omega=1.122\,\Omega_{\rm b}}$, with a peak of $1.071\%$ at
${0.83\,\Omega_{\rm b}}$; by the helical bound of Eq.~\eqref{eq:helical-sideband-bound}, $Z_{\rm co}(\omega)\geq0$ holds down to ${\omega=0^+}$ and the sideband energy (predominantly in ${m'=+3,+5}$, Fig.~\ref{fig:sidebands}(a)) allows the threshold to exceed $\Omega_{\rm b}$ by $12.2\%$. The static spinning bodies likewise amplify across all resolved positive frequencies up to ${\omega=0.964\,\Omega_{\rm b}}$, with a peak of $0.409\%$ at
${0.73\,\Omega_{\rm b}}$. This is the reverse of the scalar case, where orbital motion alone produces net superradiance and static spin alone yields almost none.

The effects of orbit and spin again do not add linearly, as shown in Fig.~\ref{fig:response}(c), and the interaction is much stronger for EM waves than for scalar waves. Because ${Z_{\rm orb}-Z_{\rm st}<0}$, the additive curve ${Z_{\rm orb}+Z_{\rm sp}-Z_{\rm st}}$ peaks at only $+0.30\%$ (at ${0.64\,\Omega_{\rm b}}$) and falls to $+0.11\%$ at ${0.83\,\Omega_{\rm b}}$, so the positive spin--orbit interaction ${I(0.83\,\Omega_{\rm b})=+0.96\%}$ accounts for nearly $90\%$ of the peak corotating gain. The interaction term reaches $+1.25\%$ at ${\omega=\Omega_{\rm b}}$ and peaks at $+1.30\%$ at ${1.10\,\Omega_{\rm b}}$. Note also that at ${v=1/2}$ (with the outer edge of each corotating sphere moving at ${v_{\max}=32/42\simeq0.762}$, ${\gamma_{\max}\simeq1.544}$), the Lorentz-elongated proper geometry of the moving coordinate spheres relative to the static spheres (Sec.~\ref{sec:absorbing-bodies}) contributes to both the increased absorption of the nonspinning orbiting bodies and the nonadditive interaction $I(\omega)$.

This reversal between the scalar and EM responses follows from the near-zone structure of an ${(\ell,m)=(1,1)}$ dipole wave. For a scalar dipole, Eq.~\eqref{eq:regular-dipole}, the near-zone field (${\omega r\ll1}$) varies spatially as ${\psi_{\,\mathbb C}^{\rm inc}\propto(x+iy)e^{-i\omega t}}$, so its ${m=1}$ angular momentum is purely orbital. Expanded about the center $z_A^i$ of either body, the leading local field is a monopole (${\ell_A=0}$, ${m_A=0}$) whose amplitude is set by the body's position ${z_A^x+iz_A^y}$. A static spinning body cannot shift the frequency of this axisymmetric local monopole, which is purely absorbed and overwhelms the subleading local dipole contribution (suppressed by $R_{\rm in}/R_{\rm b}$), leaving almost no net gain. By contrast, a nonspinning body moving along the orbit traverses the spatial phase $e^{i\phi}$, shifting the local monopole frequency to ${\omega-\Omega_{\rm b}}$ and enabling orbital superradiance without spin. For an EM electric dipole, Eq.~\eqref{eq:hertz-dipoles}, Maxwell radiation has no radiative monopole mode and the leading near-zone field is instead a spatially uniform circularly polarized electric field, ${E^i\propto p^i e^{-i\omega t}}$, with $B^i$ smaller by $\mathcal O(\omega r)$ (and conversely for a magnetic dipole). Here the ${m=1}$ angular momentum is carried by the field's spin (polarization) rather than a spatial phase gradient. Translating a nonspinning body through this uniform field without rotating its local axes produces no leading-order frequency shift, so the orbit alone absorbs at every resolved frequency, whereas spinning a static body rotates its frame relative to the polarization vector and directly shifts the frequency to ${\omega-\Omega_{\rm b}}$, yielding strong spin superradiance. Because this mechanism relies on the near-zone structure of the ${(\ell,m)=(1,1)}$ dipole, higher EM multipoles such as a quadrupole (${\ell=2}$, ${m=2}$), which carry spatial phase variation in the near zone in addition to polarization, may couple more directly to orbital motion even without spin.

\subsection{Mode content and sidebands}
\label{sec:sidebands}

The measured frequency responses of each simulation can be decomposed into the outgoing mode numbers $(\ell',m')$ as well as an outgoing frequency $\omega'$. Since each incident frequency $\omega$ can be traced to an outgoing frequency by Eq.~\eqref{eq:response}, the sidebands $\omega\neq\omega'$ can be separated without ambiguity.
Eq.~\eqref{eq:sideband-rule} predicts measured energy only on the sideband lines
${\omega'=\omega+(m'-1)\Omega_{\rm b}}$ with even ${m'-1}$.  If energy is measured in any other band, that is an indication of numerical symmetry breaking.  Although the static bodies conserve $\omega$, they may still mix azimuthal numbers through their shape.
Fig.~\ref{fig:sidebands} shows the measured energy breakdown for different $(\ell',m')$ numbers for both scalar and EM simulations.

For scalar waves the sideband lines forbidden by Eq.~\eqref{eq:sideband-rule} or by the reflection symmetry about the orbital plane carry at most a fraction of ${1.3\times10^{-11}}$ of the measured frequency response.  Most of the scattered energy moves by ${\Delta m=\pm2}$, which is a reflection of the quadrupole corresponding to the leading non-axisymmetric part of the binary's shape.

The EM results follow the same pattern.  Their forbidden lines
carry at most a fraction of ${5\times10^{-8}}$ of the measured frequency response. The orbit also converts between the electric and magnetic fields, as
up to $70\%$ of the scattered energy of the nonspinning orbiting bodies is radiated in the magnetic family, against at most $1.4\%$ for the static spinning and static bodies. This follows directly from the orbital Lorentz boost, which mixes the uniform near-zone electric field into a rest-frame magnetic field on each moving body.

\subsection{Accuracy of the measured response}
\label{sec:validation}

The error bar on $Z(\omega)$ is the sum of two measured terms.  The error due to
finite accuracy is measured from the nonspinning orbiting bodies by comparing the results with the three operator pairs, $D^\pm_{5-2}$, $D^\pm_{7-3}$, and $D^\pm_{9-4}$, at
the same resolution. Their resulting errors fall steeply with their accuracy order, so the
difference between the solution obtained with $D^\pm_{9-4}$ and the lower order methods bounds the accuracy error of the results. The duration error term comes from the radiation that the simulation misses due to its finite duration.  We compute $Z(\omega)$ at times ${\tau=720}$,
$730$, $740$, and $750$ and measure how quickly the radiation decays. This care is
needed for the frequency response because at a single frequency the late tail interferes with the incident wave, so the duration error of the measured $Z(\omega)$ scales with the amplitude of the tail.  Both error terms are evaluated as the largest
difference within a frequency window of half-width $\pi/T$ around each
frequency, where ${T=750}$ is the total duration. Fig.~\ref{fig:accuracy}(a) shows the magnitudes of these estimated errors.
  
Some other numerical checks help to validate the numerical methods. The decay of the
scattered flux at $\scri$ before the run ends shows directly how much
radiation is missed by stopping at $\tau=T$, shown in Fig.~\ref{fig:closure}(b). The incident share of the
surface work, $W^{\rm inc}_E$, must vanish in the continuum by $\tau=T$.  The
closure gap Eq.~\eqref{eq:gain-closure} tests the agreement of the energy measurements at
$\scri$ with that on the bodies for both fields. The value of the gauge constraint at $\scri$ shows how much gauge error affects the measurements. These diagnostics are shown in Fig.~\ref{fig:closure}(c), with the initial and final agreement of $\bar Z_\scri$ and $\bar Z_{\rm bodies}$ shown in Fig.~\ref{fig:closure}(a).  For scalar waves, two separate incident pulses must give the same $Z(\omega)$ where their spectra overlap. For EM waves, the BC has a duality symmetry, so the frequency response should be independent of an electric or magnetic parity incident dipole. Fig.~\ref{fig:accuracy}(b) shows this agreement for both field types. The helical balance of the corotating bodies must hold due to the helical symmetry inherent in their setup, and this agreement is shown in Fig.~\ref{fig:accuracy}(c).

\section{Conclusion and Future Work}
\label{sec:discussion}

We develop a stable and high order convergent numerical evolution scheme for first order wave-like systems that allows for the evolution of time-dependent excision boundaries on hyperboloidal slices. This is made possible with the combination of several recently demonstrated numerical methods. The first is high-order upwind embedded boundary summation by parts operators, which enable arbitrarily shaped excision surfaces to be embedded on regular Cartesian grids. The second is a moving boundary method that enables these excision surfaces to move within the same static Cartesian grid. Finally, a hyperboloidal layer formulation allows the extraction of outgoing radiation at future null infinity. We show that the numerical scheme converges to exact solutions of relativistic orbiting scalar and electromagnetic binaries, both in the volume and at future null infinity, with observed convergence orders of up to five. 

We then study binary superradiance by measuring the frequency response of an orbiting pair of totally
absorbing bodies at orbital frequency $\Omega_{\rm b}$ to an incident dipole pulse. We find that for scalar waves, the orbital motion alone leads to a gain in energy in the superradiance band.  Bodies that orbit without spinning amplify corotating scalar dipole waves below a threshold of ${0.74\,\Omega_{\rm b}}$, by up to
${0.11\%}$, and absorb every resolved counter-rotating wave. A pair of corotating orbiting bodies have instead a superradiance threshold of ${1.007\,\Omega_{\rm b}}$ (exceeding $\Omega_{\rm b}$ as allowed by sideband scattering), and their peak
gain is four times larger.  In both cases the gain band is close to the predicted frequency dependence ${\omega^3(\omega_{\rm th}-\omega)}$ of \cite{Wong:2019binary}, with finite-size and relativistic effects lowering the nonspinning threshold below $\Omega_{\rm b}$ in some cases. Absorbing bodies held in place and spinning gain only at the lowest resolved frequencies, by at most
$0.0025\%$, because spin alone does not cancel the static monopole absorption. However, spin substantially reduces absorption in the superradiance band and supplies most of the increase in peak gain when combined with orbital motion.

We repeat this setup for electromagnetic dipole waves, and find that the roles are reversed. A pair of nonspinning orbiting bodies absorb at every resolved frequency (slightly more than the static control). A pair of static spinning bodies amplify
corotating waves up to a threshold of ${0.964\,\Omega_{\rm b}}$, with a peak of $0.41\%$.
The corotating bodies amplify up to
${1.122\,\Omega_{\rm b}}$ with a peak of $1.07\%$, with a positive spin--orbit interaction (reaching $+1.30\%$ near ${1.10\,\Omega_{\rm b}}$) accounting for most of the net corotating gain. In both scalar and electromagnetic fields, the interaction of orbit and spin is positive for corotating frequencies. The contrasting roles of orbit and spin reflect the near-zone angular momentum structure of the ${(\ell,m)=(1,1)}$ dipole fields, as the scalar dipole carries orbital angular momentum through a spatial phase $e^{i\phi}$ and presents a local monopole at each absorbing body. The electromagnetic dipole presents instead a spatially uniform circularly polarized field whose angular momentum resides in polarization rather than spatial phase. Higher electromagnetic multipoles carry spatial phase variation in the near zone and may therefore exhibit a different balance between orbital and spin superradiance.

The intended future work includes generalizing this numerical setup for the Einstein equations. The numerical methods we demonstrate are well adapted to the use case of binary black hole evolutions with singularity excision. The wave-like evolution equations we consider here are all directly analogous to the first order generalized harmonic formulation used in other excision based numerical relativity codes, such as SpEC. Having an excision based binary black hole code that works with finite differencing is a useful independent check on these codes, and is well adapted for deployment on many CPUs and GPUs. The ability to inject an exact solution into the computational domain from an excision surface allows for worldtube excision, a process where a perturbed exact solution is evolved coupled to the numerical domain \cite{Wittek_2023}, and this is another intended use case for these methods.

\begin{acknowledgments}
A.Z. is supported by the National Science Foundation under Grant
No.~2309084.
S.B. acknowledges funding from the EU Horizon under ERC Consolidator Grant No.~InspiReM-101043372
and from the Deutsche Forschungsgemeinschaft (DFG) project ``GROOVHY'' (BE 6301/5-1 Projektnummer: 523180871). Numerical implementation for this project was accomplished thanks to the Julia programming language \cite{Julia-2017} and the packages detailed in \cite{omlin2022highperformancexpustencilcomputations,NakamuraTensorial2024,besard2018juliagpu,RevelsLubinPapamarkou2016}. Computations were performed on local workstations and computing resources of
the Department of Mathematics at the University of Maryland and the Theoretical Physics Institute at the Friedrich Schiller University and on the HPC cluster Draco at the Friedrich Schiller University.
\end{acknowledgments}

\appendix

\section{Electromagnetic layer}
\label{app:em-layer}

The hyperboloidal layer formulation allows for two possibilities for evolution, treating the 4-potential with Cauchy components or hyperboloidal components. The main text uses the Cauchy components, and some of the infrastructure for calculating various quantities in these components is elaborated below. Also included for completeness is a discussion on the hyperboloidal component formulation.

\subsection{Cauchy components}

The Cauchy gauge constraint vanishes like $\Omega$ at $\scri$, so we can define a regular version as ${\sC=\Omega\,\hat\sC}$.  With
${\sH=0}$, in the variables ${\phi_\mu=\Omega^{-1}A_\mu}$ of Eq.~(\ref{Eq:Hyp3p1InertialRescale}) can be expressed as
\begin{align}
    \hat\sC={}&-\big(\partial_\tau\phi_t+\hat\rho^i\partial_\tau\phi_i\big)
    +\frac{\Omega^2}{\mathcal L}\,\hat\rho^i\partial_\tau\phi_i
    +\frac{\Omega\,\partial_\rho\Omega}{\mathcal L}\,\phi_\rho\nonumber\\
    &+\Big(\frac{\Omega^2}{\mathcal L}-\Omega\Big)\hat\rho^i\hat\rho^j\phi_{ij}
    +\Omega\,\delta^{ij}\phi_{ij}\,,\label{eq:inertial-gauge-regular}
\end{align}
where ${\partial_\tau\phi_\mu=\beta^i\phi_{i\mu}-\alpha\Phi_\mu}$ is evaluated from the state and
${\phi_\rho=\hat\rho^i\phi_i}$.  This constraint is regular at $\scri$, where it reduces to
${-(\partial_\tau\phi_t+\hat\rho^i\partial_\tau\phi_i)}$, and equals the Cauchy constraint of
Eq.~(\ref{Eq:GaugeConstraintState}) for ${\Omega=1}$.  The damping term of
Eqs.~(\ref{Eq:Hyp3p1InertialSystem}) is evaluated as
${\gamma_0\,\alpha\,\xi_\mu\,\hat\sC=-\gamma_0\,\alpha\,\delta\indices{^t_\mu}\,\hat\sC}$, which is finite and nonzero
on $\scri$ and equal to the Cauchy term inside the onset.

Various radiated flux metrics must be calculated at $\scri$. The Euclidean sum over $\mu$ of four energies of the form of Eq.~(\ref{Eq:Hyp3p1Energy}) is positive
in the layer and gives the stability estimate of Sec.~\ref{sec:hyperboloidal-scalar}.  The physical
flux is instead the $\eta$-weighted sum of their four $\scri$ terms, Eq.~(\ref{Eq:Hyp3p1Flux}).  For
outgoing components ${A_\mu\simeq f_\mu(t-r,\hat\rho^i)/r}$, with ${\dot f_\mu\equiv\partial_{(t-r)}f_\mu}$,
the Lorenz condition at leading order is ${\dot f_t=-\hat\rho^i\dot f_i}$, and
\begin{align}
    \eta^{\mu\nu}\dot f_\mu\dot f_\nu=\big|\dot f_\perp\big|^2-\big(\dot f_t+\hat\rho^i\dot f_i\big)\big(\dot f_t-\hat\rho^i\dot f_i\big)\,,\label{eq:inertial-scri-flux}
\end{align}
where $\dot f_\perp$ is the part of $\dot f_i$ transverse to $\hat\rho^i$.  The first term is the
EM radiated power.  The second is proportional to the gauge constraint on $\scri$, and
its flux, the integral of ${(\dot f_t+\hat\rho^i\dot f_i)^2}$, is the gauge diagnostic of
Fig.~\ref{fig:closure}(c).  The same boundary rows thus give both the stability bound and the
radiated EM energy, and exact solutions given in inertial Lorenz gauge, such as the
binary of Sec.~\ref{sec:charge-dipole-binary}, are layer data for this formulation without a gauge
transformation.

\subsection{Hyperboloidal components}
\label{app:em-layer-hyperboloidal}

The 4-potential $A_\mu$ can be evolved as a one-form on the conformal spacetime, stored in the components of the hyperboloidal coordinates $(\tau,X^i)$. Maxwell's equations are conformally invariant, and the one-form carries no conformal weight,
\begin{align}
    A_\mu=\tilde A_\mu\,,\qquad F_{\mu\nu}=\tilde F_{\mu\nu}\,,\qquad F^{\mu\nu}=\Omega^{-4}\tilde F^{\mu\nu}\,,\label{eq:maxwell-conformal-weights}
\end{align}
where tildes denote the quantities of the Minkowski metric $\eta_{\mu\nu}$ in the same compact coordinates. The gauge is a generalized Lorenz gauge with respect to $g_{\mu\nu}$, ${\sC=\nabla^\mu A_\mu-\sH}$, and differs from the inertial generalized Lorenz gauge,
\begin{align}
    \tilde\nabla_\mu\tilde A^\mu=\Omega^2\big[\nabla^\mu A_\mu-2\,\Omega^{-1}A^\mu\partial_\mu\Omega\big]\,,\label{eq:potential-gauge-transform}
\end{align}
since a Lorenz gauge is not conformally invariant \cite{Cote:2019conformal}. 

The evolution equations are then Eqs.~(\ref{Eq.EMStaticSystem1})--(\ref{Eq.EMStaticSystem3}) on the spacetime background $g_{\mu\nu}$ with $t\to\tau$, using the same tapered derivative constraint damping as in Eqs.~(\ref{Eq:Hyp3p1System}) and~(\ref{Eq:Hyp3p1InertialSystem}):
\begin{align}
    \partial_\tau A_\mu&=\beta^i\psi_{i\mu}-\alpha\Psi_\mu\,,\nonumber\\
    \partial_\tau\psi_{i\mu}+\partial_i(\alpha\Psi_\mu-\beta^j\psi_{j\mu})&=\gamma_2\,\frac{\Omega^2}{\gamma_{\rho\rho}}\,\sC_{i\mu}\,,\nonumber\\
    \partial_\tau\Psi_\mu+\bar\nabla_i(\alpha\psi\indices{^i_\mu}-\beta^i\Psi_\mu)&=\alpha\big(\partial_\mu \sH+\mathcal S_\mu\big)+\gamma_0\,\alpha\,\xi_\mu\,\sC\,.\label{eq:potential-layer-system}
\end{align}
No curvature term $V$ appears, unlike Eqs.~(\ref{Eq:Hyp3p1System}), and the 4-potential need not be rescaled as all components are regular at $\scri$. The connection source $\sS_\mu$, evaluated with the Christoffel symbols of $g_{\mu\nu}$, carries all of the geometry.

The connection source of Eq.~(\ref{Eq:EMConnectionSource}) needs the inverse metric and the
Christoffel symbols of the conformal metric, Eq.~(\ref{eq:maxwell-conformal-metric}), in the compact
Cartesian coordinates $(\tau,X^i)$.  With the transverse projector ${\Pi_{ij}\equiv\delta_{ij}-\hat\rho_i\hat\rho_j}$, the inverse metric is
\begin{align}
    g^{\tau\tau}&=-\frac{\gamma_{\rho\rho}}{\mathcal L^2}\,,\qquad
    g^{\tau i}=-\frac{\mathcal L-\Omega^2}{\mathcal L^2}\,\hat\rho^i\,,\nonumber\\
    g^{ij}&=\Pi^{ij}+\frac{\Omega^2}{\mathcal L^2}\,\hat\rho^i\hat\rho^j\,.\label{eq:conformal-inverse-metric}
\end{align}
With ${k\equiv\partial_\rho(\Omega^2)/\mathcal L^2}$ and ${h\equiv\partial_\rho\mathcal L/\mathcal L}$, the
nonzero symbols are,
\begin{align}
    \Gamma\indices{^\tau_{\tau\tau}}&=-\tfrac12(\mathcal L-\Omega^2)\,k\,,\qquad
    \Gamma\indices{^\tau_{\tau i}}=\tfrac12\gamma_{\rho\rho}\,k\,\hat\rho_i\,,\nonumber\\
    \Gamma\indices{^\tau_{ij}}&=\Big[h-\tfrac12\big(3\mathcal L-\Omega^2\big)k\Big]\hat\rho_i\hat\rho_j+\frac{\mathcal L-\Omega^2}{\rho\,\mathcal L^2}\,\Pi_{ij}\,,\nonumber\\
    \Gamma\indices{^m_{\tau\tau}}&=\tfrac12\Omega^2k\,\hat\rho^m\,,\qquad
    \Gamma\indices{^m_{\tau i}}=\tfrac12(\mathcal L-\Omega^2)\,k\,\hat\rho^m\hat\rho_i\,,\nonumber\\
    \Gamma\indices{^m_{ij}}&=\hat\rho^m\Big[\big(h-\tfrac12\gamma_{\rho\rho}k\big)\hat\rho_i\hat\rho_j+\Big(1-\frac{\Omega^2}{\mathcal L^2}\Big)\frac{\Pi_{ij}}{\rho}\Big]\,.\label{eq:conformal-connection}
\end{align}
Every $\Gamma\indices{^k_i_j}$ vanishes at the onset, where ${\Omega=\mathcal L=1}$ and ${k=h=0}$, and every
denominator stays nonzero up to and including $\scri$.

Any smooth $\sH$ on the conformal geometry is admissible, but ${\sH=0}$ is conformal Lorenz gauge, which differs from the inertial Lorenz gauge by Eq.~(\ref{eq:potential-gauge-transform}). With ${\sH=0}$, this system cannot carry an outgoing electric dipole to $\scri$ as in inertial Lorenz gauge the compact-basis Jacobian rescales the radial component of the dipole's potential by $\mathcal L/\Omega^2$, which diverges there, and a regular representation would need a conformal gauge source, forcing $\sH\neq 0$ in the hyperboloidal layer. This the main reason every EM result in this paper uses the Cauchy components.

The damping of Eqs.~(\ref{eq:potential-layer-system}) is along the same Killing vector
${\xi^\mu=\partial_\tau X^\mu}$ as in the Cauchy components (Sec.~\ref{sec:maxwell-layer}), which is also a Killing
vector of $g_{\mu\nu}$ since $\Omega$ is stationary.  Its covector in the hyperboloidal components is
\begin{align}
    \xi_\mu\,dX^\mu=g_{\tau\mu}\,dX^\mu=-\Omega^2\,d\tau-\big(\mathcal L-\Omega^2\big)\,d\rho\,.\label{eq:killing-covector}
\end{align}
It replaces the unit normal $n_\mu$ of Eq.~(\ref{Eq.EMStaticSystem3Damped}), and the two agree for
${\rho\leq\rho_0}$.  Taking the divergence of the damped equation in vacuum, with the reduction
constraints satisfied, a damping along a covector $t_\mu$ gives
${\Box_g\sC=\gamma_0\,t^\mu\partial_\mu\sC+\gamma_0(\nabla_\mu t^\mu)\sC}$.  A Killing vector is
divergence free, so for ${t_\mu=\xi_\mu}$
\begin{align}
    \Box_g\sC=\gamma_0\,\partial_\tau\sC\,,\label{eq:killing-damped-gauge}
\end{align}
a friction along the stationary time that dissipates the Killing energy of $\sC$, the energy on
which the layer's estimate rests.  For ${t_\mu=n_\mu}$ the divergence is the mean curvature of the
hyperboloidal slices, which leaves a zeroth-order term of no definite sign.  At $\scri$,
${\xi_\mu\to-(\rho^+/\Delta)\,d\rho}$ is null but nonzero, so the damping stays active there.

\section{Exact binaries at future null infinity}
\label{app:exact-scri}

The convergence tests of Sec.~\ref{sec:convergence} measure the error of the numerical solution on the whole grid, including the hyperboloidal layer and $\scri$ itself. They therefore need the exact solutions of Sec.~\ref{sec:charge-dipole-binary} in the rescaled hyperboloidal layer variables $(\phi,\phi_i,\Phi)$ and $(\phi_\mu,\phi_{i\mu},\Phi_\mu)$. Those solutions are written in the inertial coordinates $(t,x^i)$, and both $t$ and $r$ diverge at $\scri$. Evaluated directly in the hyperboloidal layer, the rescaled field would be the product of a field that vanishes like $\Omega$ and a factor $\Omega^{-1}$ that diverges, and the retarded time would be the difference of two diverging numbers. Near $\scri$ both operations lose all floating-point precision, and at $\scri$ they are undefined. This appendix rewrites the exact solutions in terms of quantities that stay finite up to and including $\scri$, so that one set of formulas holds on the whole hyperboloidal layer.

By Eq.~(\ref{eq:layer-map}), the coordinate point in the hyperboloidal layer with compact position ${X^i=\rho\,\hat\rho^i}$ has the Cauchy position ${x^i=X^i/\Omega}$. For a source on the worldline $z^i(t)$, we define the compact separation
\begin{align}
    a^i\equiv X^i-\Omega\,z^i(t^{\rm ret})\,,\qquad d\equiv|a^i|\,,\qquad \hat n^i\equiv a^i/d\,,
\end{align}
so that the Cauchy separation of Eq.~(\ref{eq:scalar-binary}) is ${R^i=x^i-z^i=a^i/\Omega}$. The compact separation is finite everywhere in the hyperboloidal layer and tends to $X^i$ at $\scri$. It also points in the same direction as $R^i$, so ${\hat R^i=\hat n^i}$ and ${R=d/\Omega}$. The divergence of the Cauchy distance is therefore carried entirely by the factor $\Omega^{-1}$, which can be canceled analytically.

The retarded time of Eq.~(\ref{eq:retarded-time}) is ${t^{\rm ret}=t-R}$. Substituting ${t=\tau+r-\rho}$ and ${r=\rho/\Omega}$ from Eq.~(\ref{eq:layer-map}) gives
\begin{align}
    t^{\rm ret}=\tau-\rho+\frac{\rho-d}{\Omega}\,.
\end{align}
The two diverging terms $t$ and $R$ are now combined, but the last term is still indeterminate at $\scri$, where ${d\to\rho}$ and ${\Omega\to0}$. Multiplying its numerator and denominator by ${\rho+d}$ and using ${\rho^2-d^2=2\Omega\,X_iz^i-\Omega^2z_iz^i}$, the factor $\Omega$ cancels exactly, which gives
\begin{align}
    t^{\rm ret}=\tau-\rho+\frac{2X_iz^i-\Omega\,z_iz^i}{\rho+d}\,.\label{eq:retarded-time-regular}
\end{align}
Every term of Eq.~(\ref{eq:retarded-time-regular}) is finite, and no two large terms are subtracted for any value of $\Omega$. At $\scri$ it reduces to ${t^{\rm ret}=\tau-\rho+\hat\rho_iz^i}$, the retarded time of an observer at infinity in the direction $\hat\rho^i$. Since $z^i$ is evaluated at $t^{\rm ret}$, Eq.~(\ref{eq:retarded-time-regular}) is an implicit equation for $t^{\rm ret}$, which we solve with a bracketed root finder. Its last term equals ${r-R}$, and the triangle inequality gives ${|r-R|\leq|z^i|=R_{\rm b}}$, so the root always lies in the interval ${|t^{\rm ret}-(\tau-\rho)|\leq R_{\rm b}}$, independently of the compactification.

With ${R=d/\Omega}$ and ${\hat R^i=\hat n^i}$, the scalar Li\'enard--Wiechert field of Eq.~(\ref{eq:scalar-binary}) is ${\psi=\Omega\,q/(d\,\kappa)}$, where ${\kappa=1-\hat n_iv^i}$ is the Doppler factor of the source. This factor $\Omega$ is exactly the one removed by the rescaling of Eq.~(\ref{Eq:Hyp3p1Conformal}), so the rescaled field of the binary is
\begin{align}
    \phi=\Omega^{-1}\psi=\sum_A\frac{q}{d_A\,\kappa_A}\,,\qquad \kappa_A=1-\hat n_{A\,i}v_A^i\,,\label{eq:scalar-binary-layer}
\end{align}
where $A$ labels the two sources. Throughout the hyperboloidal layer ${d_A\geq\rho-\Omega R_{\rm b}>0}$ and ${\kappa_A\geq1-v>0}$, so Eq.~(\ref{eq:scalar-binary-layer}) is regular everywhere and is evaluated as written at ${\Omega=0}$, where ${d_A=\rho}$ and ${\hat n_A^i=\hat\rho^i}$.

The evolved state also contains the spatial derivatives ${\phi_i=\partial_i\phi}$ with respect to $X^i$ and the time variable $\Phi$. In the hyperboloidal layer, $\phi$ depends on $X^i$ in three ways: explicitly through $a^i$, through the compactification factor $\Omega(\rho)$, and through the retarded time. We treat $\phi$ as a function of the five independent variables $(\tau,X^i,\Omega)$ and combine the derivatives at the end,
\begin{align}
    \phi_i=\frac{\partial\phi}{\partial X^i}\bigg|_{\Omega}+\partial_\rho\Omega\;\hat\rho_i\,\frac{\partial\phi}{\partial\Omega}\,.\label{eq:layer-chain-rule}
\end{align}
The second term must be kept regular at $\scri$, where $\Omega$ vanishes but $\partial_\rho\Omega$ does not, so the radial derivative of $\phi$ at $\scri$ depends on how the field changes as $\Omega$ increases from zero. The derivatives of $t^{\rm ret}$ with respect to $(\tau,X^i,\Omega)$ follow from implicit differentiation of Eq.~(\ref{eq:retarded-time-regular}). Each evaluation therefore needs one root solve per source and never differentiates through the root finder. Finally, $\Phi$ follows from the first line of Eq.~(\ref{Eq:Hyp3p1System}) as ${\Phi=(\beta^i\phi_i-\partial_\tau\phi)/\alpha}$, which is finite at $\scri$ because $\alpha$ is.

The Cauchy components of the 4-potential EM system are rescaled in the same way as the scalar ones, ${\phi_\mu=\Omega^{-1}A_\mu}$ by Eq.~(\ref{Eq:Hyp3p1InertialRescale}), and each component is treated like the scalar field above. The charge term of Eq.~(\ref{eq:charge-dipole-potential}) contributes ${q\,u_\mu/(\gamma\,d\,\kappa)}$ to $\phi_\mu$, which is Eq.~(\ref{eq:scalar-binary-layer}) multiplied by ${u_\mu/\gamma=(-1,v_i)}$. The dipole term contains first derivatives of ${1/(\gamma D)}$ and the source velocity $v^i$, where ${D=R\kappa}$ is the retarded distance. These derivatives contain two kinds of terms. Terms without the source acceleration $\dot v^i$ fall off like $1/R^2$. They form the near field of the dipole and contribute to $\phi_\mu$ terms proportional to $\Omega$, which vanish at $\scri$. Terms with the acceleration enter through the derivatives of the retarded time and fall off only like $1/R$. They are the radiation field of the orbiting dipole and stay finite at $\scri$. In the hyperboloidal layer variables, the derivative $\partial_\mu D$ contains the acceleration term ${-a_j\dot v^j\,\partial_\mu t^{\rm ret}/\Omega}$, which diverges at $\scri$. The factor ${D^{-2}=\Omega^2/(d\kappa)^2}$ in ${\partial_\mu D^{-1}=-D^{-2}\,\partial_\mu D}$ cancels this divergence and leaves one power of $\Omega$, which the rescaling removes. We carry out these cancellations analytically, so that every term of $\phi_\mu$ is a polynomial in $\Omega$ divided by powers of ${d\kappa}$, and evaluate the result as written on the whole hyperboloidal layer, ${\Omega=0}$ included. The hyperboloidal layer state $(\phi_\mu,\phi_{i\mu},\Phi_\mu)$ then follows component by component from Eq.~(\ref{eq:layer-chain-rule}) and the first line of Eq.~(\ref{Eq:Hyp3p1InertialSystem}). We compute the derivatives in $(\tau,X^i,\Omega)$ by forward-mode automatic differentiation, with the derivatives of $t^{\rm ret}$ again supplied by implicit differentiation of Eq.~(\ref{eq:retarded-time-regular}).

\bibliography{references}

\end{document}